\documentclass[14pt,a4paper]{article}
\usepackage[utf8x]{inputenc}
\usepackage{jheppub}
\usepackage{amssymb}   % for math
\usepackage{bm}        % for math
\usepackage{mathtools} % for coloneqq
\usepackage{dsfont}
\usepackage{cleveref}
\usepackage{tikz}
\usepackage[compat=1.1.0]{tikz-feynman}

\makeatletter
\AddToHook{cmd/appendix/before}{%
  \def\cref@section@alias{appendix}%
  \def\cref@subsection@alias{appendix}%
}
\makeatother

\DeclareMathOperator*{\SumInt}{%
	\mathchoice%
	{\ooalign{$\displaystyle\sum$\cr\hidewidth$\displaystyle\int$\hidewidth\cr}}
	{\ooalign{\raisebox{.14\height}{\scalebox{.7}{$\textstyle\sum$}}\cr\hidewidth$\textstyle\int$\hidewidth\cr}}
	{\ooalign{\raisebox{.2\height}{\scalebox{.6}{$\scriptstyle\sum$}}\cr$\scriptstyle\int$\cr}}
	{\ooalign{\raisebox{.2\height}{\scalebox{.6}{$\scriptstyle\sum$}}\cr$\scriptstyle\int$\cr}}
}

\def\be{\begin{equation}}
\def\ee{\end{equation}}
\def\beal{\begin{equation}\begin{aligned}}
\def\eeal{\end{aligned}\end{equation}}
\def\nn{\nonumber}
\newcommand{\nnl}{\nonumber \\}

\def\bra#1{\langle #1|}
\def\ket#1{|#1 \rangle}
\def\braket#1{\langle #1 \rangle}

\newcommand\identity{1\kern-0.25em\text{l}\kern+0.07em}

\def\ie{i.e. }
\def\eg{e.g. }

\def\cf{cf. }

\def\A{\ensuremath{\mathcal{A}}}
\def\O{\ensuremath{\mathcal{O}}}

\newcommand{\cA}{\mathcal{A}}

\newcommand{\rma}{{\rm a}}

\newcommand{\dd}{\mathrm{d}}

\newcommand{\q}{{\sf q}}

\preprint{DESY-26-184}

\title{Superradiance from Scattering Amplitudes}
\author[1]{Rafael Aoude,}
\emailAdd{rafael.aoude@desy.de}
\author[2]{Panagiotis Marinellis}
\author[2]{and Alexander Ochirov}
\emailAdd{\{pmarinellis,ochirov\}@shanghaitech.edu.cn}

\affiliation[1]{Deutsches Elektronen-Synchrotron DESY, Notkestr. 85, 22607 Hamburg, Germany}

\affiliation[2]{Center for Fundamental Physics, School of Physical Science and Technology, \\
ShanghaiTech University, 393 Middle Huaxia Road, Shanghai 201210, China}

\abstract{We present a quantum-field-theoretic description of charged and rotational superradiance using on-shell scattering amplitudes. We focus on dissipative massive-massless scattering and work in an effective theory valid at wavelengths much larger than the size of the compact object, encoding its internal-mode transitions through mass-changing amplitudes and spectral functions. We show how electrostatic and rotational energy shifts enter these transitions and determine the competition between absorption and stimulated emission. We first study a simple model of a massless charged scalar partial wave that scatters off a massive particle and match the leading net absorption cross section to the Reissner-Nordstr\"om black hole, demonstrating the main features of our approach. We then develop the corresponding description of rotational superradiance for electromagnetic and gravitational waves in general relativity, matching the net graviton absorption probability to the Kerr black hole. Furthermore, we compute the associated leading-order energy, charge and angular-momentum transfer within the Kosower-Maybee-O'Connell framework and check consistency with the black-hole area law. Our framework separates the kinematics responsible for superradiance from the internal response of the target, allowing its application to other dissipative systems that allow for a point-particle description within our approximations.
}

\begin{document}
\maketitle

%%%%%%%%%%%%%%%%%%%%%%%%%%%%%%%%%%%%%%%%%%%%%%%%%%
\section{Introduction}
\label{sec:Intro}
%%%%%%%%%%%%%%%%%%%%%%%%%%%%%%%%%%%%%%%%%%%%%%%%%%
Superradiance is the amplification of radiation incident on a system through the extraction of energy from it via accessible dissipative channels~\cite{Bekenstein:1998nt,Brito:2015oca}.
It occurs for various materials and compact bodies, as well as for black holes (BHs), and can draw on \eg rotational or electrostatic energy.
For the former case, given a stationary, axisymmetric rotating body, the \emph{superradiance condition} is 
\begin{equation}
   \omega - m\Omega < 0,
\end{equation}
where $\Omega$ is the angular velocity of the body, $\omega$ is the frequency of the incoming wave measured in the laboratory frame, and $m$ is its angular momentum projection along the rotation axis in units of~$\hbar$.
In this regime, the frequency $\omega-m\Omega$ measured in the corotating frame is negative. A dissipative response in that frame can therefore lead to amplification of the reflected wave, accompanied by a loss of energy and angular momentum of the body. The magnitude of the amplification depends on the coupling to the internal dissipative channels. In the case of Kerr BHs, $\Omega$ is identified with the horizon angular velocity $\Omega_\text{H}$~\cite{Starobinskii:1973vzb,Starobinskil:1974nkd,Page:1976df}. Rotational superradiance in this setting is the wave analogue of the Penrose process, in which a particle splits within the ergoregion and one fragment escapes with more energy than the original particle, at the expense of the BH's rotation~\cite{Penrose:1969pc,Brito:2015oca}.

An analogous mechanism operates for charged bosonic waves in an electrostatic background. In this case, amplification draws energy from the sources supporting a potential difference, rather than from rotation. This phenomenon is closely related to the bosonic Klein paradox, in which scattering across an electrostatic potential step can produce a reflected flux larger than the incident one~\cite{Klein:1929,Sauter:1931,1988AnPhy.181..261M,Brito:2015oca}. For an incident massless wave of charge $\q$ scattering off a potential barrier $A_0 = V$, the corresponding shifted frequency is $\omega-\q V$ and the superradiant regime is characterized by
\begin{equation}
   \omega - \q V < 0 ,
\end{equation}
given that the system admits the relevant dissipative channels.
Charged BHs provide a gravitational realization of this mechanism, as shown by Bekenstein~\cite{Bekenstein:1973mi}. For a Reissner--Nordstr\"om BH, $V $ corresponds to $ \Phi_{\rm H}$, which is defined as the electrostatic potential of the horizon relative to infinity, which supplies the absorbing boundary.

The gravitational-wave detection of the event GW231123~\cite{LIGOScientific:2025rsn}, consisting of the merger of two BHs of masses around 100 $M_\odot$ and dimensionless spins of $\chi_1 \sim 0.9$ and $\chi_2 \sim 0.8$, has also attracted attention in the particle-physics community. Superradiant generated boson clouds around BHs also offer a promising avenue for probing ultralight particles through their gravitational-wave signatures~\cite{Arvanitaki:2014wva,Boskovic:2018lkj,Siemonsen:2019ebd,Baumann:2021fkf,Baumann:2022pkl,Takahashi:2023flk,Tomaselli:2023ysb,Boskovic:2024fga,Boskovic:2025ixx,Boskovic:2026eth,Tomaselli:2024bdd,Fu:2025ztk,Caputo:2025oap, Aswathi:2025nxa, Khalaf:2026jap, Cheng:2026dsq,Boskovic:2026boh} and dark matter models~\cite{Hui:2022sri,Siemonsen:2022ivj,Buoninfante:2024oxl}.

Traditional calculations describe superradiance through wave equations with appropriate scattering boundary conditions.
A more modern perspective was studied by Endlich and Penco~\cite{Endlich:2016jgc}, based on worldline methods applied to absorptive effects~\cite{Goldberger:2005cd,Porto:2007qi} (See \cite{Porto:2016pyg,Goldberger:2020fot,Goldberger:2020wbx,Chia:2020yla,Saketh:2022xjb,Saketh:2023bul,Saketh:2024juq,Kobayashi:2025vgl,Huang:2026klp,Cipriani:2026myb,Cove:2026cyh} for further absorption works using worldline EFT methods). Such effective descriptions instead encode the unresolved internal dynamics in response functions. This separation is particularly useful in the long-wavelength regime, where the incident radiation does not resolve the spatial structure of the compact object. The kinematics can then be treated explicitly, while the microscopic information enters through effective couplings and spectral functions. This procedure is also tailored for perturbative computations by the addition of more complicated operators and interactions that can probe unresolved dynamics of the full theory.

Inspired by modern amplitude approaches applied to gravitational-wave physics~\cite{Falkowski:2024bgb,Aoude:2024jxd,Falkowski:2024yuy,Aoude:2024sve,Kim:2025gis,Brandhuber:2025igz,Bern:2025wyd,Driesse:2026qiz,Bern:2026oqp,Brunello:2026lzf,Ochirov:2026ixx,Brandhuber:2026dkd,DeAngelis:2026kew,Bjerrum-Bohr:2026low,Bautista:2026ozj,Khalaf:2026jaz,Brunello:2026gii,Bern:2026ygf}, in this work, we take a different approach and describe using mass-changing amplitudes, form factors and spectral-density functions, using a quantum-field-theoretic (QFT) beyond-point-particle description of the compact object developed in~\cite{Aoude:2023fdm}. In this approach, a full QFT description of the mass-changing dynamics is used to evaluate absorption probabilities, which are then matched in the classical limit. Here, we use the same ideas for emission and take into account the gauge/frame dependence. Even though this computation is valid in the quantum regime, our focus here is to describe classical effects in general relativity (GR) dynamics. Hence, we perform a matching in the classical limit.     
(See\,\cite{Jones:2023ugm,Chen:2023qzo,Aoude:2024jxd,Bautista:2024emt,Gatica:2025uhx,Bjerrum-Bohr:2026low,Bautista:2026iji} for recent classical absorption effects from amplitudes). Specifically, we show how the shifted transition energies enter scattering amplitudes and how the competition between absorption and stimulated emission produces amplification. We draw inspiration from ultraviolet cavity models and worldline methods.

This paper is organized as follows: we first consider charged scalar scattering in a simple electrostatic background in \cref{sec:ElectrostaticSuperr}, in order to illustrate our setup and show how the superradiance condition enters the spectral-density function.
We then construct the corresponding description for rotational superradiance in \cref{sec:RotationalSuperr}, including the angular-momentum selection rules associated with incident partial waves.
Both calculations use modern on-shell amplitude techniques to streamline the computations and build on \cref{app:QFTElRot}, where we derive the Hamiltonians inside a cavity with a constant electrostatic background and a rotating frame. These hamiltonians, $H_0+VQ$ and $H_0+\Omega J_z$, are the ones that enter the free time evolution of fields defined in this system. All this makes explicit how amplification is accompanied by changes in the target's energy, charge and angular momentum, and permits a leading-order consistency in the classical regime after matching to the black-hole response. Finally, in \cref{sec:Observables} we connect these transition probabilities to inclusive observables in the Kosower--Maybee--O'Connell (KMOC) framework~\cite{Kosower:2018adc,Maybee:2019jus,delaCruz:2020bbn,Cristofoli:2021vyo,Aoude:2021oqj,Cristofoli:2021jas}. In particular, we compute the energy shift of the massless wave and derive from that computation the mass shift of the BH in its rest frame and connect it to the absorption and emission probabilities computed in \cref{sec:ElectrostaticSuperr} and \cref{sec:RotationalSuperr}. Furthermore, given these results, we can compute the change in charge and angular momentum of the BH and explicitly check the area law for generic BHs for our leading-order computation. We conclude and discuss several future directions in \cref{sec:Outro}.

\paragraph{Conventions:} We use the mostly minus signature throughout the paper and hide powers of $(2\pi)$ in measures and delta functions as in \cite{Kosower:2018adc}.
The spinor-helicity conventions follow~\cite{Ochirov:2018uyq,Aoude:2023fdm}.
We also use the compact notation for the on-shell integration measure
\be
    \int_p \coloneqq \int\!\hat\dd^4p\,\theta(p^0)\hat\delta(p^2-M_p^2) \eqqcolon \int\!\hat\dd^4 p\,\hat\delta^+(p^2-M_p^2) .
\label{eq:OnshellMeasureDef}
\ee

%%%%%%%%%%%%%%%%%%%%%%%%%%%%%%%%%%%%%%%%%%%%%%%%%%
\section{Charge superradiance from amplitudes}
\label{sec:ElectrostaticSuperr}
%%%%%%%%%%%%%%%%%%%%%%%%%%%%%%%%%%%%%%%%%%%%%%%%%%

In this section, we use an electrostatic version of superradiance as a warm-up before tackling the rotating case.
We consider the scattering of a charged massless scalar wave off an electrostatic cavity with internal degrees of freedom (DOFs) that may be excited or de-excited by the wave.

%%%%%%%%%%%%%%%%%%%%%%%%%%%%%%%%%%%%%%%%%%%%%%%%%%
\subsection{Scattering setup}
\label{sec:ScattSetupEl}
%%%%%%%%%%%%%%%%%%%%%%%%%%%%%%%%%%%%%%%%%%%%%%%%%%

\begin{figure}
\centering
    \includegraphics[width=0.5\linewidth]{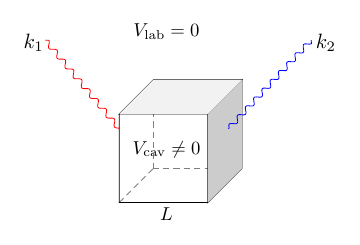}
\vspace{-10pt}
\caption{The scattering of a massless wave off a cubic cavity can change the frequency of the wave~$\omega$.
The figure is not to scale, since we work in the regime where $L \ll 2\pi/\omega_\text{cl}$.}
\label{fig:Cavity}
\end{figure}

We wish to build an effective-field-theory (EFT) description of a macroscopic compact object of mass $M_1$ with internal DOFs that allow for absorption and emission of massless waves with charge $\q$.
A crude model of such an object is a cubic electrostatic cavity with potential $V_\text{cav} \eqqcolon V$ as measured against the laboratory's potential $V_\text{lab}=0$ chosen as the electrostatic reference, see \cref{fig:Cavity}.
In \cref{app:QFTEl}, we discuss the quantization of the internal DOFs described by a field $\tilde\Psi$.
What will be crucial for us from that discussion is the simple transformation
\be
\tilde\Psi(x) = e^{iVQx^0} \Psi(x) e^{-iVQx^0} ,
\label{eq:CavityGaugeTransform}
\ee
which relates $\tilde\Psi$ to its counterpart $\Psi$ defined in the absence of the electromagnetic (EM) background via the charge operator~$Q$. In isolation, this would constitute a trivial gauge transformation from the zero EM background to a pure-gauge constant~$V$. It is not trivial, however, if we let these DOFs inside the cavity interact with fields outside of it, for which the EM background vanishes.

\paragraph{Approximations.}
In practice, we describe the compact object as a point particle of mass $M_1$ that is a quantum of a massive field $\tilde\Phi(x)$, where the tilde notation bears the same meaning as in \cref{eq:CavityGaugeTransform}.
This point-like approximation means that we work in the long-wavelength regime, in which the incident wave of frequency $\omega$ does not resolve the spatial extent $L$ of the compact object:
\be
    \omega L \ll 1 .
\label{eq:FrequencyApprox}
\ee
The information about the internal DOFs that allow for mass- and charge-changing transitions of the compact object is encoded by the spectral densities, which naturally appear~\cite{Aoude:2023fdm,Jones:2023ugm} in such an effective treatment on par with the effective coupling constants.
Moreover, we neglect the EM background's depletion and back-reaction, treating the background parameter $V$ as constant before and after the scattering takes place.

In these approximations, the relevant leading-order interaction of the massive field $\tilde{\Phi}$ and an external complex massless field $\phi$ of charge~$\q$ takes the following form:
\be
\mathcal{L}_\text{int}
= M_1 \big[ g_0\,\tilde{O}^\dagger(x) \tilde\Phi(x) \phi(x)
+ g_0^*\,\phi^\dagger(x) \tilde\Phi(x) \tilde{O}(x) \big] + \mathcal{L}_\text{EFT} .
\label{eq:LagrIntEM}
\ee
Here $\tilde{O}$ is a massive field of mass~$M_2$ that creates a different state of the same compact object, \ie it probes its internal DOFs.
Both $\tilde\Phi$ and $\tilde{O}$ may be regarded as scalar fields as long as we ignore spin effects.
In the minimal scenario described above, $\tilde{\Phi}$ is a real field,\footnote{The modeled compact body itself does not have to really be neutral: its charge may be represented by its effective potential $V$, as is evident from the matching~\eqref{eq:MatchingSuperrRN} to the case of a Reissner--Nordstr\"om BH below.
}
while $O$ has charge $\q$ for the interaction~\eqref{eq:LagrIntEM} to be charge-conserving.
The prefactor $M_1$ supplies the required mass dimension rendering the coupling constant~$g_0$ dimensionless.
Lastly, $\mathcal{L}_\text{EFT}$ represents the higher-derivative terms in the low-frequency expansion suppressed by powers of $\omega/M_1$ and/or~$\omega L$.

The processes described by the Lagrangian~\ref{eq:LagrIntEM} correspond to the three-point charge-changing, mass-changing three-scalar amplitudes, for which the on-shell bootstrap trivializes to
\begin{subequations} \begin{align}
   \A_\text{abs} & \coloneqq \A(p_2,+\q|p_1,0;k,+\q) = M_1 g(w) , \\
   \A_\text{em} & \coloneqq \A(p_2,-\q;k,+\q|p_1,0) = M_1 g^*(w) .
\end{align} \label{eq:AmpsCharged}%
\end{subequations}
Here the charge labels distinguish the external states explicitly. 
At leading order, the form factor may be identified with the Wilson coefficient in \cref{eq:LagrIntEM}, $g(w)=g_0+\mathcal{O}(w)$, and more generally depends on the dimensionless kinematic parameter
\be
   w \coloneqq \frac{M_2^2-M_1^2}{M_1^2} = \pm \frac{2 p_1\!\cdot k}{M_1^2} ,
\label{eq:KinematicParameter}
\ee
which becomes $\pm 2\omega/M_1$ in the rest frame of $p_1$.
Here we focus on the charge-$\q$ waves; the amplitudes for the oppositely charged case differ from \cref{eq:AmpsCharged} by $g(w) \leftrightarrow g^*(w)$. 

Throughout this work, we restrict ourselves to the minimal interaction operators and retain only the leading contribution to the corresponding Wilson coefficients in the $w$ expansion. Within this approximation, the nontrivial energy dependence of the internal dynamics of the compact object is encoded in the spectral functions introduced below. We leave the inclusion of higher-derivative interactions and radiative corrections to future work.\footnote{We emphasize that, although higher-derivative interactions are classically suppressed in the individual absorption and emission amplitudes, their contributions need not be subleading in the difference of the corresponding probabilities, owing to the cancellation of the leading terms --- this will be shown explictly in the matching calcualtions in \cref{sec:Emission,sec:LOgravSuperRad}. Our matching conditions should therefore be understood within the minimal interaction models considered here.}

\paragraph{Scattering states.}
To model the compact object at the origin, we use a wavepacket for the incoming massive state:
\be
   \ket{\psi} \coloneqq \int_{p_1}\!\psi_\xi(p_1) \ket{p_1},  \qquad \quad \braket{\psi|\psi} = 1 ,
\label{eq:InitialState_CompactObject}   
\ee
where the integration is the on-shell integral defined in~\cref{eq:OnshellMeasureDef}.
The momentum-space wavefunction is peaked around the classical value of the four-velocity~$u_1$ of the compact object and may be chosen as $\psi_\xi(p_1) \propto \exp \big({-}\frac{p_1 \cdot u_1}{\xi M_1} \big)$, with the dimensionless parameter $\xi = \ell_\text{C}^2/\ell_\text{WP}^2$ controlling the ratio of the Compton wavelength to the wavepacket spread in position space~\cite{Kosower:2018adc}.
We work in the regime where $\ell_\text{C} \ll \ell_\text{WP} \ll \hbar/\omega$, which is relevant for the classical scattering of a wave off a point particle.

For the massless scalar, we pick a partial-wave coherent state~$\ket{\gamma_{j,m}}$, \ie an eigenstate of the annihilation operator
\be
a_{j'\!,m'}(\omega) \ket{\gamma_{j,m}} = \delta_{j'}^j \delta_{m'}^m \gamma(\omega) \ket{\gamma_{j,m}} .
\label{eq:SphericalCoherentState}
\ee
Spherical-state annihilation operators and their momentum-eigenstate counterparts are related by
\begin{align}
\label{eq:Momentum2Spherical}
   a_h(k) & = 4\pi\!\sum_{j=|h|}^\infty\,\sum_{m=-j}^j
      \int_0^\infty\!\!\frac{\hat\dd\omega}{\!\sqrt{2\omega}}
      \hat\delta(k \cdot u-\omega)\,{}_{-h}Y_{j,m}(k;u,n)\,a_{j,m,h}(\omega) .
\end{align}
For generality, this relation is quoted for an arbitrary helicity~$h$ and therefore involves spin-weighted spherical harmonics (SWSH) ${}_{-h}Y_{j,m}(k)$~\cite{Newman:1966ub,Goldberg:1966uu}.
The notation of the harmonics ${}_{-h}Y_{j,m}(k;u,n)$ emphasizes their covariance with respect to choosing an arbitrary timelike unit vector~$u$ (which selects the three-dimensional space orthogonal to it) and quantizing angular momentum along any spacelike unit vector~$n$ (such that $n \cdot u = 0$), see \cite{Aoude:2023fdm} for more details.
It is natural to choose $u=u_1$ as the classical four-velocity of the compact object, and in this section we simply have $h=0$.
Moreover, we assume that the energy wave-shape function~$\gamma(\omega)$ is peaked around a chosen frequency~$\omega_\text{cl}$.

\paragraph{Scattering probabilities.}
In general, the interaction of the partial wave with the compact object leads to the conservative and nonconservative parts of the scattering probability
$P^\text{(c)}_{\gamma\to\gamma'} + P^\text{(nc)}_{\gamma\to\gamma'}$,
where $\gamma$ and $\gamma'$ are the initial and final coherent states (with suppressed quantum numbers), respectively.
In the conservative case, the relevant subspace of the Fock space is given by single massive particle states plus possible radiation (\cf eq. (6.3) of~\cite{Aoude:2023fdm}).
We focus on nonconservative processes, in which the object's mass changes; the relevant part of the resolution of the final-state identity is
\be
   \identity \supset \smash{\SumInt_X} \bigg( \ket{X} \bra{X} + \sum_{X_\text{rad}} \ket{X;X_\text{rad}} \bra{X;X_\text{rad}} \bigg) .
\ee
Here and below, $\ket{X}$ denotes a (normalized) one-particle state with a variable mass~$M_2$ in the EFT spectrum, and the additional massless-field radiative modes are represented symbolically by $X_\text{rad}$.
Expanding (the relevant projection of) the $S$-matrix in the EFT creation/annihilation operators~\cite{Weinberg:1995mt}
\beal
S \simeq
   \smash{\SumInt_{X,n,n'}\!\frac{1}{n!\,n'!}\int_{\!\substack{k_1',\dots,k_{n'}'\\p_1,k_1,\dots,k_n}\!\!}}\!\!
   \braket{X;k_1';\dots;k_{n'}'|S|p_1;k_1;\dots;k_n} 
   a^\dagger(X) a^\dagger(k_1') \cdots a^\dagger(k_{n'\!}') & \\ \times\,
   a(p_1)  a(k_1) \cdots a(k_n) & + \dots ,
\label{eq:SmatrixExpansion}
\eeal
we compute the leading-order scattering matrix element as
\begin{align}
\label{eq:SmatrixSph}\!\!\!
\braket{X;\gamma'|S|\psi;\gamma} \simeq 4\pi
   \braket{\gamma'|\gamma}\!\smash{ \int_{p_1}\!\!\psi_\xi(p_1)\!
   \int_0^\infty\!\!\frac{\hat\dd\omega}{\!\sqrt{2\omega}}\!
   \int_k \hat\delta(k \cdot u_1-\omega)
   \Big(} & \gamma(\omega)\,Y_{j,m}(k;u_1,n) \braket{X|S|p_1;k} \\ &\!\!
         + \gamma'^*(\omega)\,Y^*_{j,m}(k;u_1,n) \braket{X;k|S|p_1} \Big) . \nn
\end{align}
Here we have used the orthogonality in the partial-wave quantum numbers, $\braket{\gamma_{j'\!,m'}'|\gamma_{j,m}} \propto \delta_{j'}^j \delta_{m'}^m$ --- see \cref{foot:CoherentStates}.
The two contributions above correspond to the absorption of the partial wave~$\gamma$ and emission of~$\gamma'$:\footnote{Note that the first and second lines of \cref{eq:SmatrixSph} without the coherent-state overlap $\braket{\gamma'|\gamma}$ correspond to independent matrix elements for, respectively, absorption and emission of a \emph{single massless quantum}.
In particular, $\gamma(\omega)$~and $\gamma'^*(\omega)$ then play the role of energy wavepackets for the single-particle spherical states, as set up in eq. (2.8) of~\cite{Aoude:2023fdm}.\label{foot:Overlaps}}
\be
\braket{X;\gamma'|S|\psi;\gamma} \simeq \frac{\braket{\gamma'|\gamma}}{\braket{0|\gamma}} \braket{X|S|\psi;\gamma}
 + \frac{\braket{\gamma'|\gamma}}{\braket{\gamma'|0}} \braket{X;\gamma'|S|\psi} .
\label{eq:SmatrixDecomposition}
\ee

At this order, we may then focus on two separate processes: of complete absorption $\psi + \gamma \to X +\emptyset$ and spontaneous emission $\psi +\emptyset \to X +\gamma$, having set $\gamma'(\omega)=\gamma(\omega)$ without loss of generality. The probabilities of these processes are given by
\begin{subequations} \begin{align}
\label{eq:AbsorptionProb}
   P_\text{abs} = \SumInt_X \frac{|\braket{X|S|\psi;\gamma}|^2}{\braket{X|X} \braket{\gamma|\gamma} \braket{\psi|\psi}}
    = \SumInt_X \braket{\psi;\gamma|S^\dagger|X} \braket{X|S|\psi;\gamma} , \\
\label{eq:EmissionProb}
   P_\text{em} = \smash{\SumInt_X} \frac{|\braket{X;\gamma|S|\psi}|^2}{\braket{X|X} \braket{\gamma|\gamma} \braket{\psi|\psi}}
    = \smash{\SumInt_X} \braket{\psi|S^\dagger|X;\gamma} \braket{X;\gamma|S|\psi} ,
\end{align} \label{eq:AbsEmProb}%
\end{subequations}
where we have used the state normalizations $\braket{\psi|\psi}=1$, $\braket{\gamma|\gamma}=1$ and $\braket{X|X}=1$.
Diagrammatically, these nonconservative contributions are represented as
\be
P_\text{abs} = 
\centering
\Bigg|\,
\begin{tikzpicture}[scale=1.0, baseline={([yshift=-\the\dimexpr\fontdimen22\textfont2\relax] current bounding box.center)}]
	\usetikzlibrary{decorations.pathmorphing}
	\tikzset{snake it/.style={decorate, decoration=snake}}
	\path [draw=black, thick] (3.25,0.0) -- (5.0,0.0);
    \path [draw=black, thick] (5.0,0.05) -- (6.5,0.05);
    \path [draw=black, thick] (5.0,-0.05) -- (6.5,-0.05);
	\path [draw=black, dashed, thick] (3.5,+1.0) -- (5.0,0.0);
    \filldraw[fill=blue!25,very thick] (5,0.0) circle (4.0pt);
    \node at (6.0,0.3) (f) {\scalebox{0.8}{$X$}};
\end{tikzpicture}\,
\Bigg|^2 + \cdots ,
\qquad \quad
P_\text{em} = 
\centering
\Bigg|\,
\begin{tikzpicture}[scale=1.0, baseline={([yshift=-\the\dimexpr\fontdimen22\textfont2\relax] current bounding box.center)}]
	\usetikzlibrary{decorations.pathmorphing}
	\tikzset{snake it/.style={decorate, decoration=snake}}
	\path [draw=black, thick] (3.25,0.0) -- (5.0,0.0);
    \path [draw=black, thick] (5.0,0.05) -- (6.5,0.05);
    \path [draw=black, thick] (5.0,-0.05) -- (6.5,-0.05);
	\path [draw=black, dashed, thick] (5.0,0.0) -- (6.5,1.0);
    \filldraw[fill=blue!25,very thick] (5,0.0) circle (4.0pt);
    \node at (6.0,0.3) (f) {\scalebox{0.8}{$X$}};
\end{tikzpicture}\,
\Bigg|^2 + \cdots ,
\ee
where the massless incoming wave is denoted by the dashed line, the incoming massive compact object is the single line and the $X$ states are represented the double line.

%%%%%%%%%%%%%%%%%%%%%%%%%%%%%%%%%%%%%%%%%%%%%%%%%%
\subsection{Absorption probability}
\label{sec:Absorption}
%%%%%%%%%%%%%%%%%%%%%%%%%%%%%%%%%%%%%%%%%%%%%%%%%%

We proceed to computing explicitly the leading-order matrix elements in \cref{eq:AbsEmProb} by inserting the Lagrangian~\eqref{eq:LagrIntEM} into $S = \identity + i\!\int\!\dd^4x \mathcal{L}_\text{int}(x) + \dots$.
Importantly, the connection with the target's DOFs defined with respect to its own effective potential~$V$ enters via the evolution~\eqref{eq:CavityGaugeTransform} applied to the initial- and final-state target operators $\tilde\Phi(x)$ and $\tilde O^\dagger(x)$, respectively.
In the chosen gauge, this evolution is generated by $H_V=H_0+V Q$, whereas the incident frequency is defined relative to the laboratory time at infinity.
In other words, the coupling~\eqref{eq:LagrIntEM} probes transitions in which the intrinsic-energy differences are shifted relative to the energy carried by the incident wave.
Therefore, the momentum-space absorption matrix element takes the form
\begin{align}
 & \braket{X|S|p_1;k}
    = ig_0 M_1\!\int\!\dd^4x \bra{X} e^{i\hat{Q}V x^0} O^\dagger(x) e^{-i\hat{Q}V x^0}
      e^{i\hat{Q}V x^0} \Phi(x) e^{-i\hat{Q}V x^0} \phi(x) \ket{p_1;k} \\ & \quad
    = ig_0 M_1\!\int\!\dd^4x\!\int_{p'\!,k'}\!\bra{X} e^{i\hat{Q}V x^0} e^{iP \cdot x} O^\dagger(0)
      [a_\Phi(p')+a_\Phi^\dagger(p')] e^{-i\hat{Q}V x^0}
      [a(k')+b^\dagger(k')] e^{-iP \cdot x} \ket{p_1;k} . \nn
\end{align}
Here the hat in $\hat Q$ emphasizes that it is an operator at this stage, albeit commuting with momentum~$P$.
The leftmost exponential naturally gives $e^{-i(p_1+k) \cdot x}$, Wick-contracting $a(k')\ket{k}$ removes all charge from the incoming state, so $e^{-i\hat{Q}V x^0}$ collapses down to 1.
Finally, Wick-contracting $a_\Phi(p')\ket{p_1}$ and restoring the wavefunctions as in \cref{eq:SmatrixSph}, we obtain
\beal
\label{eq:ChargedSMatrix}
   \braket{X|S|\psi;\gamma} & \simeq
      4\pi i g_0 M_1 \braket{0|\gamma}\!\int\!\dd^4x\!\int_{p_1}\!\!\psi_\xi(p_1)\!
      \int_0^\infty\!\!\frac{\hat\dd\omega}{\!\sqrt{2\omega}} \gamma(\omega)\!
      \int_k\!\hat\delta(k \cdot u_1 - \omega)
      Y_{j,m}(k;u_1,n) \\ & \qquad \qquad \qquad \qquad \qquad \qquad \qquad~\,\quad \times
      e^{-i(p_1+k) \cdot x} \braket{X|e^{i\hat{Q}V x^0} e^{iP \cdot x} O^\dagger(0)|0} \\ & \eqqcolon
      i g_0 M_1\!\int\!\dd^4x\!\int_{\psi(p_1),\gamma(\omega),Y(k)}\!
      e^{-i(p_1+k) \cdot x} \braket{X|e^{i\hat{Q}V x^0} e^{iP \cdot x} O^\dagger(0)|0} .
\eeal
In the second equality here, we have introduced the further shortened notation for the integrations
\be
\label{eq:ShortIntegralMeasures}\!\!
   \int_{\psi(p_1)}\!\!\coloneqq\!\int_{p_1}\!\!\psi_\xi(p_1) , \qquad
   \int_{\gamma(\omega)}\!\!\coloneqq \braket{0|\gamma}\!\!\int_0^\infty\!\!\frac{\hat\dd\omega}{\!\sqrt{2\omega}} \gamma(\omega) , \qquad
   \int_{Y(k)}\!\!\coloneqq\!4\pi\!\!\int_k\!\hat\delta(k{\cdot}u_1{-}\omega) Y_{j,m}(k;u_1,n) .
\ee

We can now go back to the probability~\eqref{eq:AbsorptionProb} and resolve the $X$ state sum in terms of massive charged scalar particles,
$\smash{\SumInt_X \ket{X} \bra{X} = \sum_{X,\q_X} \int_{p_X}  \ket{p_X,\q_X} \bra{p_X,\q_X}}$,
with the remaining summation over $X$ standing for all other species and possible quantum numbers.
Thus we find
\begin{align}\!\!\!
   P^\text{LO}_\text{abs} & = \SumInt_X |\braket{X|S|\psi;\gamma}|^2
 = |g_0|^2 M_1^2\!\int\!\dd^4x\,\dd^4y\!
   \int_{\psi(p_1),\gamma(\omega),Y(k)}\!\!e^{-i(p_1+k) \cdot x}\!
   \int_{\psi^*(p_1'),\gamma^*(\omega'),Y^*(k')}\!\!e^{i(p_1'+k') \cdot y} \nn \\ & \times\!\!
   \int\!\hat\dd^4p_2 e^{ip_2 \cdot (x-y)}\!\sum_{X,\q_X}\!\int_{p_X}\!\!\hat\delta^{(4)}(p_2 - p_X)
   \braket{0|O(0) e^{-i\hat{Q}V y^0}|p_X,\q_X} \braket{p_X,\q_X|e^{i\hat{Q}V x^0} O^\dagger(0)|0} .
\label{eq:Pabs1}
\end{align}
Note that the exposed sum over the states' charges necessarily reduces to $\q_X=\q$, which we assigned to the effective field~$O(x)$ and which is measured by $\hat{Q}$ leading to the additional exponential $e^{i\q V(x^0-y^0)}$.
The inserted unity $\int\!\hat\dd^4p_2\,\hat\delta^{(4)}(p_2 - p_X)$ in the last line helps us identify the spectral function $\rho(p_2^2)$, which is defined in the standard way~\cite{Weinberg:1995mt,Peskin:1995ev}:
\be
   2\pi\theta(p^0) \rho(p^2) \coloneqq \sum_X \int_{p_X}\!\!\hat\delta^{(4)}(p-p_X) \braket{0|O(0)|p_X} \braket{p_X|O^\dagger(0)|0} .
\label{eq:SpectralFunctionDef}
\ee
Introducing an additional unity $\int\!\hat\dd M_2^2\,\hat\delta(p_2^2{-}M_2^2)$ and combining $\int\!\hat\dd^4p_2\,\theta(p_2^0)\,\hat\delta(p_2^2{-}M_2^2)$ into the on-shell measure $\int_{p_2}$ with the variable mass $M_2$ gives
\begin{align}
   P^\text{LO}_\text{abs} & = |g_0|^2 M_1^2\!\!\int\!\!\dd^4x\,\dd^4y\!\int_0^\infty\!\!\!\!\!\dd M_2^2
    \rho(M_2^2)\!\int_{p_2}\!\int_{\substack{\psi(p_1),\gamma(\omega),Y(k)\\\!\psi^*(p_1'),\gamma^*(\omega'),Y^*(k')\!}}\!\!\!
      e^{-i(p_1+k-p_2) \cdot x + iqVx^0} e^{i(p_1'+k'-p_2) \cdot y - iqVy^0} \nn \\ & \label{eq:FinalQuantumAbsProb}
    = |g_0|^2 M_1^2\!\!\int_0^\infty\!\!\!\!\!\dd M_2^2\rho(M_2^2)\!
      \int_{p_2}\!\int_{\substack{\psi(p_1),\gamma(\omega),Y(k)\\\!\psi^*(p_1'),\gamma^*(\omega'),Y^*(k')\!}}\!\!\!
      \hat\delta^{(3)}(\bm{p}_1 + \bm{k} - \bm{p}_2)\,
      \hat\delta^{(3)}(\bm{p}_1' + \bm{k}' - \bm{p}_2) \\ & \qquad \qquad \qquad \qquad \qquad \qquad \qquad \qquad  \qquad \times 
      \hat\delta(p_1^0+k^0-p_2^0 -\q V)\,\hat\delta(p_1'^0+k'^0-p_2^0 -\q V) . \nn
\end{align}

Note that the last equation demonstrates how the energy shift, which is going lead to superradiance in the next section, arises from the four-momentum conservation in this modified scattering setup.
We perform first the integration over $p_2$ using the delta functions that set it to $p_2=(p_1^0{+}k^0{-}\q V,\bm{p}_1{+}\bm{k})$, so that its on-shell constraint becomes $\hat\delta\big(M_1^2 + 2 p_1 \cdot k - M_2^2 - 2 \q V (p_1^0 + k^0) + \q^2 V^2\big)$.
Next we change the initial massive momenta to (see \cite{Aoude:2023fdm} for more details)
\be\!
   p_\rma^\mu \coloneqq \frac{p_1^\mu + p_1'^\mu}{2} , \qquad q^\mu \coloneqq p_1'^\mu - p_1^\mu
   \quad~\Rightarrow~\quad
   \int_{p_1,p_1'}\!=\!\int\!\hat\dd^4p_\rma \hat\dd^4q\,\hat\delta^+(p_\rma^2-M_1^2+q^2/4) \hat\delta(2p_\rma\!\cdot q) ,
\label{eq:ChangeOfMomenta}
\ee
and for the wavefunction choice $\psi_\xi(p_1) \propto \exp \big({-}\frac{p_1 \cdot u_1}{\xi M_1} \big)$~\cite{Kosower:2018adc} we have $\psi_\xi^*(p_1') \psi_\xi(p_1)=|\psi_\xi (p_\rma)|^2$.
Then the integration over $q$ using the other two exposed delta functions in \cref{eq:FinalQuantumAbsProb} simply sets it to $q^\mu = k^\mu - k'^\mu$, so we obtain
\begin{align}
   P^\text{LO}_\text{abs} = |g_0|^2 M_1^2\!\!\int_0^\infty\!\!\!\!\!\dd M_2^2\rho(M_2^2)\!
      \int_{\substack{\gamma(\omega),Y(k)\\\!\gamma^*(\omega'),Y^*(k')\!}}
      \int\!\hat\dd^4p_\rma |\psi_\xi(p_\rma)|^2 \hat\delta^+(p_\rma^2{-}M_1^2{-}k{\cdot}k'/2) &\,
      \hat\delta(2p_\rma\!\cdot k - 2p_\rma\!\cdot k') \nn \\
      \times\,\hat\delta^+\big(M_1^2 + 2 p_\rma\!\cdot k+ k \cdot k' - M_2^2 - \q V (2p_\rma^0+ k^0+k'^0) + \q^2 V^2\big) & .
\end{align}

\paragraph{Classical limit.}
We now evaluate this expression in the classical limit $\xi \to 0$, in which the integration over $p_\rma$ together with the sharply peaked squared wavefunction $|\psi_\xi(p_\rma)|^2$ effectively acts~\cite{Kosower:2018adc} as a delta function setting $p_\rma$ to its classical value $\sqrt{M_1^2 + k \cdot k'/2} u_1^\mu \eqqcolon M_\rma u_1^\mu$.\footnote{Note that $\theta(k^0)$, $\theta(k'^0)$, $\theta\big(M_\rma u_1^0-(k^0{-}k'^0)/2\big)$, $\theta\big(M_\rma u_1^0+(k^0{-}k'^0)/2\big)$ and $\theta\big(M_\rma u_1^0 + (k^0{+}k'^0)/2 - \q V\big)$, which respectively come from the on-shell constraints for $k$, $k'$, $p_1$, $p_1'$ and $p_2$, may be safely ignored (as is most obvious in the rest frame of $u_1$) --- assuming that $\q V$ is of the same order as $k^0$ and is thus $\mathcal{O}(\hbar)$ in the classical limit~\cite{Kosower:2018adc}.
}
On the support of the implicit delta functions $\hat\delta(k{\cdot}u_1{-}\omega)\hat\delta(k'{\cdot}u_1{-}\omega')$, we then have $\hat\delta(2p_\rma\!\cdot k - 2p_\rma\!\cdot k') \to \hat\delta(\omega-\omega')/(2M_\rma)$, which eliminates the integration over $\omega'$ and gives
\begin{align}
\label{eq:ClassicalAbs0}
   P^\text{LO}_\text{abs} \xrightarrow[\xi \to 0]{} |g_0|^2 M_1^2\!\!\int_0^\infty\!\!\!\!\!\dd M_2^2\rho(M_2^2)\!
      \smash{\int_{\substack{Y(k)\\\!Y^*(k')\!}}}\!\!\frac{|\braket{0|\gamma}|^2\!}{2M_\rma}\!
      \int_0^\infty\!\frac{\hat\dd\omega}{2\omega} |\gamma(\omega)|^2\, &
      \hat\delta\big\{M_1^2 + 2M_\rma\omega + k \cdot k' - M_2^2 \\ &
       - \q V (2M_\rma u_1^0{+}k^0{+}k'^0) + \q^2 V^2 \big\} . \nn
\end{align}

Finally, let us discuss how the classical limit affects massless wave shapes.
Since we them set up to have definite angular quantum numbers, their coherent-state overlap is given simply by
\be
|\braket{\gamma'|\gamma}|^2 = \exp\bigg({-}\!\int_0^\infty\!\hat\dd\omega\,|\gamma'(\omega)-\gamma(\omega)|^2 \bigg) .
\label{eq:CoherentStateOverlap2}
\ee
Classically meaningful wave shapes tend to be large \cite{Cristofoli:2021vyo},\footnote{One may always convert a given coherent-state wave shape between the plane- and partial-wave bases:
\begin{equation*}
    \gamma_{j,m,h}(\omega) = \frac{4\pi}{\sqrt{2\omega}} \int_k\!\hat\delta(u \cdot k - \omega)\,{}_{-h}Y_{j,m}^*(k,u,n)\,\gamma_h(k) , \qquad
    a_{j,m,h}(\omega) \ket{\gamma} = \gamma_{j,m,h}(\omega) \ket{\gamma} , \qquad 
    a_h(k) \ket{\gamma} = \gamma_h(k) \ket{\gamma} ,
\end{equation*}
as follows from the operator relationship~\eqref{eq:Momentum2Spherical}.
In this section, we use $\gamma_{j'\!,m'\!,h=0}(\omega) = \delta^j_{j'} \delta^m_{m'} \gamma(\omega)$ for fixed $j$ and $m$.
\label{foot:CoherentStates}
}
$\gamma(\omega)=\mathcal{O}(1/\hbar)$,
so even taking into account that they are peaked around small energy $\omega_\text{cl} = \mathcal{O}(\hbar)$, which corresponds to a finite frequency of the classical wave, the overlap tends to zero unless $\gamma'(\omega) \approx \gamma(\omega)$.
In particular, the prefactor $|\braket{0|\gamma}|^2$ in \cref{eq:ClassicalAbs0} signifies that the probability for a large wave to be entirely absorbed by the compact object is, expectedly, exponentially suppressed; and the same is true for the spontaneous emission of a large wave.
The more realistic process is the partial absorption/emission considered in \cref{eq:SmatrixDecomposition}, for which the suppressed $\braket{0|\gamma}$ and $\braket{\gamma'|0}$ prefactors are replaced by the unsuppressed $\braket{\gamma'|\gamma} = \mathcal{O}(1)$.
With this in mind, we choose to consider the approximately monochromatic spherical wave with energy $\omega_\text{cl} = \mathcal{O}(\hbar)$, for which we may heuristically replace $|\gamma(\omega)|^2 \to \hat\delta(\omega-\omega_\text{cl})$.
The remaining measures $\int_{Y(k),Y^*(k')}$ then impose $k,k'=\mathcal{O}(\hbar)$, or in other words
\begin{equation}
   |k|,|k'|\sim \omega_\text{cl} \sim |\q V| \ll M_1 .
\label{eq:HeavyMassLimitEl}
\end{equation}
In particular, this means $M_\rma = M_1 + \mathcal{O}(\hbar)$, and the classical absorption probability becomes
\begin{equation}
   P^\text{LO}_\text{abs,cl} = \frac{|g_0|^2 M_1 |\braket{0|\gamma}|^2\!}{4\omega_\text{cl}}
      \!\!\int_0^\infty\!\!\!\!\!\dd M_2^2\rho(M_2^2) \hat\delta\big(M_1^2 + 2M_1(\omega_\text{cl}{-}\q V u_1^0) - M_2^2\big)
      \int_{Y(k)}\!\int_{Y^*(k')} \bigg|_{\omega=\omega'=\omega_\text{cl}}\!.
\label{eq:ClassicalAbs1}
\end{equation}
The $k$ and $k'$ integrals trivially follow from the spherical-harmonic orthogonality relation~\cite{Aoude:2023fdm}
\begin{equation}
     4\pi\!\int\!\frac{\hat\dd^3k}{2|\bm{k}|}  \hat\delta(k \cdot u_1 - \omega_\text{cl})  Y_{j,m}(k;u_1,n) = \frac{\omega_\text{cl}}{ \sqrt{\pi}} \delta^j_0 \delta^m_0 ,
\end{equation}
which fixes $j=m=0$.
Aligning the partial-wave reference frame with the rest frame of the compact object, $u_1^0=1$, we finally obtain
\begin{equation}
   P^\text{LO}_\text{abs,cl} = \frac{1}{2} M_1 \omega_\text{cl} |\braket{0|\gamma}|^2 \delta^j_0 \delta^m_0 |g_0|^2
      \rho\big(M_1^2 + 2 M_1 (\omega_\text{cl} - \q V)\big) .
\label{eq:ProbAbsClFinal}
\end{equation}

%%%%%%%%%%%%%%%%%%%%%%%%%%%%%%%%%%%%%%%%%%%%%%%%%%
\subsection{Emission probability}
\label{sec:Emission}
%%%%%%%%%%%%%%%%%%%%%%%%%%%%%%%%%%%%%%%%%%%%%%%%%%

We can perform a similar computation for the emission probability of the compact object to emit a charged massless partial wave.
Importantly, it is now the second term $M_1 g_0^* \phi^\dagger \tilde\Phi \tilde{O}$ of the effective Lagrangian~\eqref{eq:LagrIntEM} that enters the calculation.
Taking the definition in \cref{eq:EmissionProb} and repeating the same steps as in the absorption case, we can write the emission probability as
\begin{align}\!\!\!
   P^\text{LO}_\text{em} & = \SumInt_X |\braket{X;\gamma|S|\psi}|^2
 = |g_0|^2 M_1^2\!\int\!\dd^4x\,\dd^4y\!
   \int_{\psi(p_1),\gamma^*(\omega),Y^*(k)}\!\!e^{-i(p_1-k) \cdot x}\!
   \int_{\psi^*(p_1'),\gamma(\omega'),Y(k')}\!\!e^{i(p_1'-k') \cdot y} \nn \\ & \times\!\!
   \int\!\hat\dd^4p_2 e^{ip_2 \cdot (x-y)}\!\sum_{X,\q_X}\!\int_{p_X}\!\!\hat\delta^{(4)}(p_2 - p_X)
   \braket{0|O^\dagger(0) e^{-i\hat{Q}V y^0}|p_X,\q_X} \braket{p_X,\q_X|e^{i\hat{Q}V x^0} O(0)|0} .
\label{eq:Pem1}
\end{align}
Unlike \cref{eq:Pabs1}, charge conservation now sets $\q_X = -\q$, so we extract the conjugated exponential $e^{-i\q V(x^0-y^0)}$ from the expectation values.
According to the definition~\eqref{eq:SpectralFunctionDef}, the second line above corresponds to the spectral function of operator~$O^\dagger$ as opposed to $O$.
In other words, we should write the complex-conjugated $\bar\rho(p_2^2)$ instead of $\rho(p_2^2)$.
However, as recalled in \cref{sec:Kallen_Lehmann_rep}, spectral functions are real, which can be easily seen using CPT invariance~\cite{Weinberg:1995mt}.
Integrating out the position variables $x$ and $y$, we obtain
\beal
   P^\text{LO}_\text{em} = |g_0|^2 M_1^2\!\!\int_0^\infty\!\!\!\!\!\dd M_2^2\rho(M_2^2)\!
      \int_{p_2}\!\int_{\substack{\psi(p_1),\gamma^*(\omega),Y^*(k)\\\psi^*(p_1'),\gamma(\omega'),Y(k')}}\!
      \hat\delta^{(3)}(\bm{p}_1 - \bm{k} - \bm{p}_2)\,
      \hat\delta^{(3)}(\bm{p}_1' - \bm{k}' - \bm{p}_2) & \\ \times\,
      \hat\delta(p_1^0-k^0-p_2^0 +\q V)\,\hat\delta(p_1'^0-k'^0-p_2^0 +\q V) & ,
\label{eq:FinalQuantumEmProb}
\eeal
where the crucial difference from the absorption case~\eqref{eq:FinalQuantumAbsProb} lies in the signs of the massless energies and their shifts by $\q V$.
Using the same frame choice and classical-limit assumptions as above, one may observe how these signs propagate into the classical emission probability
\begin{equation}
   P^\text{LO}_\text{em,cl} = \frac{1}{2} M_1 \omega_\text{cl} |\braket{\gamma|0}|^2 \delta_j^0 \delta_m^0 |g_0|^2
      \rho\big(M_1^2 + 2 M_1 (\q V - \omega_\text{cl})\big) .
\label{eq:ProbEmClFinal}
\end{equation}

\paragraph{Particle flux change.}
Let us henceforth switch to the single-quantum picture (outlined in \cref{foot:Overlaps}), which amounts to stripping off the coherent-state overlap factors $|\braket{0|\gamma}|^2$ in \cref{eq:ProbAbsClFinal,eq:ProbEmClFinal}, as may be observed from \cref{eq:SmatrixSph}.
We can also follow \eg \cite{Endlich:2016jgc} and consider an incoming flux $\Phi_\text{in}$ of the massless charged particles that may independently be absorbed or emitted by the macroscopic compact object with the probabilities $P_\text{abs}^1$ or $P_\text{em}^1$, respectively.
The outgoing particle flux is then
\be
\Phi_\text{out} = \Phi_\text{in}(1 + P_\text{em}^1 - P_\text{abs}^1) .
\label{eq:OutFlux}
\ee
With the above results, the leading-order relative change in the particle flux is therefore
\beal
\frac{\Phi_\text{out} - \Phi_\text{in}}{\Phi_\text{in}}\bigg|_\text{LO}\!&
 = P_\text{em}^1 - P_\text{abs}^1 \big|_\text{LO}\!
 = \frac{P^\text{LO}_\text{em,cl} - P^\text{LO}_\text{abs,cl}}{|\braket{0|\gamma}|^2} \\ &
 = \frac{1}{2}  M_1 \omega_\text{cl} \delta_j^0 \delta_m^0 |g_0|^2 \Big[ \rho\big(M_1^2 + 2M_1(\q V -\omega_\text{cl})\big) - \rho\big(M_1^2 + 2M_1(\omega_\text{cl} - \q V)\big) \Big] .
\label{eq:FluxReplaced}
\eeal
In the following sections, we will use the above formula directly in the single-quantum picture without explicitly removing $|\braket{0|\gamma}|^2$.

At this point, we should discuss what we expect from the spectral function.
Although the electromagnetic cavity, which we consider as the toy model for the compact object, has discreet energy modes, we wish to describe its internal excitations by an effective continuum in the classical limit --- understood either as a genuinely continuous spectrum of the UV theory or as a coarse-grained description of sufficiently densely spaced levels.
For the low-energy response considered here, we further assume that the relevant spectral densities can be Taylor-expanded, with the slope $\rho'(M_1^2)$ at the linear level.
We also expect the state density to be positive, $\rho(M_1^2 \pm \delta M^2) \geq 0$.
Of course, this description is valid only up to the threshold value.
Applying this to our case gives 
\begin{equation}
   \rho\big(M_1^2 \pm 2 M_1 (\omega_\text{cl} - \q V)\big) \approx \rho(M_1^2) \pm \gamma (\omega_\text{cl} - \q V) , \qquad \quad
   \gamma \coloneqq 2M_1 \rho'(M_1^2) .
\end{equation}
Therefore, the relative charged-particle flux change takes the form
\begin{equation}
    \frac{\Phi_\text{out} - \Phi_\text{in}}{\Phi_\text{in}} \approx M_1 \delta_j^0 \delta_m^0 |g_0|^2 \gamma\,\omega_\text{cl}  (\q V -\omega_\text{cl}) .
\label{eq:FluxSuperr}
\end{equation}
This means that, assuming a positive spectral-density slope $\gamma>0$, we have \emph{superradiance} for frequencies $0 < \omega_\text{cl} < \q V$, as the outgoing flux is amplified with respect to the ingoing flux.

\paragraph{Matching to Reissner--Nordstr\"om BHs.}
Let us now use the results of \cite{Benone:2015bst} to perform a matching computation with a Reissner--Nordstr\"om BH of charge $Q$.
Within the low-frequency approximation considered there, the leading contribution is the monopole, $j=0$, which corresponds uniquely to our $(j,m)=(0,0)$ channel.
With the factor $2j+1=1$ and the mass identification $M=M_1$, the partial-wave cross-section reads~\cite{Benone:2015bst}
\begin{equation}
    \sigma^\text{RN}_\text{abs}(\omega_\text{cl}) \big|_{j=m=0} = \frac{A_\text{RN}}{\omega_\text{cl}} \bigg( \omega_\text{cl} -\frac{\q Q}{r_+} \bigg) , \qquad \quad
    \begin{aligned}
    A_\text{RN} & = 4 \pi r_+^2 , \\
    r_+ & = GM_1+\smash{\sqrt{G^2M_1^2-GQ^2}} ,
    \end{aligned}
\label{eq:RN}
\end{equation}
where $A_\text{RN}$ and $r_+$ are the area and the outer horizon of the charged BH, respectively.
Comparing this result to the total absorption/emission cross section
\begin{equation}
   \sigma^\text{LO}_\text{cl.}(\omega_\text{cl}) \big|_{j=m=0}
    = \frac{\pi}{\omega_\text{cl}^2} \big[ P^\text{LO}_\text{abs}(\omega_\text{cl}) - P^\text{LO}_\text{em}(\omega_\text{cl}) \big]_{j=m=0}
    = \frac{ \pi M_1 |g_0|^2 \gamma  }{\omega_\text{cl}}    (\omega_\text{cl} - \q V) ,
\end{equation}
we obtain the following matching conditions:
\be
   \pi M_1  |g_0|^2 \gamma_{\rm RN} = A_\text{RN} , \qquad \quad V = \frac{Q}{r_+} ,
\label{eq:MatchingSuperrRN}
\ee
where we have introduced the subscript $\rm RN$ to $\gamma$ to emphasize that the spectral-density slope $\gamma_{\rm RN}$ corresponds to the specific case of a Reissner--Nordstr\"om BH. For a generic dissipative compact object, this quantity depends on its internal dynamics and must be determined by an independent matching computation. From this matching, it becomes obvious that $V$ plays the role of the Coulomb potential on the outer horizon of the BH, as expected~\cite{Bekenstein:1973mi}.
Note that the matching conditions~\eqref{eq:MatchingSuperrRN} are partially nonperturbative in the weak-field expansion of the gravitational field.
The first higher-order contribution is the tail effect~\cite{Saketh:2023bul}, which enters as a one-loop absorption amplitude. Such effects were resummed using renormalization-group equations in~\cite{Saketh:2023bul}, and a closed-form expression were obtained in~\cite{Solon:2026ubm}, see \cref{sec:Higher_Order_Contributions} for an extended discussion.

%%%%%%%%%%%%%%%%%%%%%%%%%%%%%%%%%%%%%%%%%%%%%%%%%%
\section{Rotational superradiance from amplitudes}
\label{sec:RotationalSuperr}
%%%%%%%%%%%%%%%%%%%%%%%%%%%%%%%%%%%%%%%%%%%%%%%%%%

Rotational superradiance from a worldline EFT perspective was explored in~\cite{Endlich:2016jgc}.
Here we take a different approach, starting from a purely on-shell point of view.
We consider a massless wave incident from infinity on a compact body rotating with angular velocity $\Omega>0$ around the $z$-axis, without loss of generality.
Instead of the cubic cavity of \cref{sec:ElectrostaticSuperr}, one may now think of the compact body as a rotating cylinder of radius $L$, which satisfies $\Omega L < 1$ --- a necessary condition to define a QFT for the rotating body.
As in the electrostatic example, our aim is to describe absorption and emission through transitions between the internal states of the body.
The lab frame defines an inertial reference frame in which the incoming frequency and outgoing flux are measured, while the transition to an excited state of the body is conveniently described relative to a frame corotating with the body.
This mismatch of frames plays a similar role here to the one that the potential difference played in \cref{sec:ElectrostaticSuperr}.

%%%%%%%%%%%%%%%%%%%%%%%%%%%%%%%%%%%%%%%%%%%%%%%%%%
\subsection{Inertial and corotating frames}
\label{sec:Frame}
%%%%%%%%%%%%%%%%%%%%%%%%%%%%%%%%%%%%%%%%%%%%%%%%%%

\begin{figure}[t]
\centering
\begin{tikzpicture}
\begin{feynman}
        \vertex at (0.0,-0.25) (a);
        \vertex at (-2.0,+1.25) (b) {$k_1$};
        \vertex at (0.25,-0.25) (c);
        \vertex at (2.0,+1.25) (d) {$k_2$};
        \vertex at (-0.5,-0.8) (f) {};
        \vertex at (0.30,1.5) (f) {\small $\Omega$};
        \vertex at (0.0,-0.9) (f) {\small $L$};
        \diagram*{
            (a) -- [photon, color=red, thick] (b),
            (c) -- [photon, color=blue, thick] (d)
        };
        \vertex at (-2.45,-0.4) (f) {\small $(j,m)$};
        \vertex at (2.45,-0.4) (f) {\small $(j'\!,m')$};
    \end{feynman}%
    \draw[color=red, thick] (-2.45,0.06) arc (280:350:2cm);
    \draw[color=red, thick] (-2.4,0.16) arc (280:350:1.8cm);
    \draw[color=blue, thick] (2.0,0.00) arc (280+90:350+75:1.8cm);
    \draw[color=blue, thick] (1.95,-0.1) arc (280+90:350+80:1.8cm);
  \node[cylinder, 
        draw = black, 
        text = purple, 
        cylinder uses custom fill, 
        cylinder body fill = gray!10, 
        cylinder end fill = gray!40, 
        shape border rotate = 90,
        minimum width = 1cm, 
        minimum height = 1.5cm] (c) at (0,0) {};
\draw[->] (0,0.7) -- (0,1.5);
\draw[->, semithick]
    (0,1.1) ++(150:0.28cm and 0.10cm)
    arc[start angle=150, end angle=330,
        x radius=0.28cm, y radius=0.10cm];
\end{tikzpicture}
\vspace{-10pt}
\caption{Scattering of a massless partial wave off a rotating cylindrical cavity that can change the wave's energy.}
\label{fig:RotatingCavity}
\end{figure}
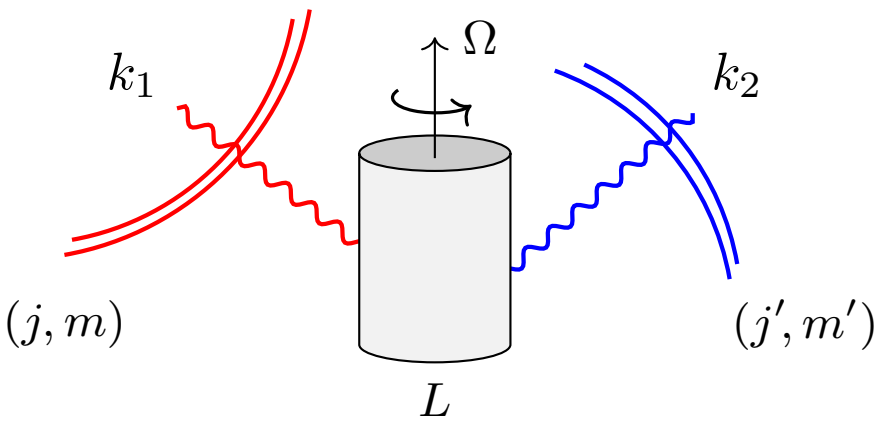%

The relation between a QFT in inertial and corotating coordinates is established in \cref{app:QFTRot}, following earlier works that go back to the 1970s~\cite{Denardo:1978dj,Letaw:1979wy,Letaw:1980ik,Vilenkin:1980zv,Iyer:1982ah,Manogue:1987ea}.
To illustrate the main results, we working in cylindrical coordinates and let $\varphi$ and $\varphi_\text{rot}$ denote the inertial and corotating azimuthal coordinates, respectively, related by
\be
   \varphi_\text{rot} = \varphi - \Omega t,
\label{eq:CoordTransfRot}
\ee
where $\Omega$ represents the angular velocity of the non-inertial reference frame as seen by the laboratory.
In a scattering scenario, such as the one represented in \cref{fig:RotatingCavity}, the incident massless field is defined in the inertial lab frame, while the rotation of the confined massive DOFs is encoded in the operator transformation derived in~\cref{app:QFTRot}.
Therefore, the incoming wave retains its laboratory frequency $\omega$ in the long-wavelength approximation that we are using here.
The rotational phases of the target operators enter the interaction and shift the energy-conservation constraint.
For the absorption of a partial wave with the azimuthal quantum number $m$, angular momentum conservation fixes the change in the target’s angular momentum, giving
\be
    p_\text{f}^0-p_\text{i}^0=\omega-m\Omega.
\ee
Here $p_\text{i}^0$ and $p_\text{f}^0$ are the reference energies of the massive states in the initial and final states, assuming complete absorption, with the rotational contributions treated separately.
The combination $\omega-m\Omega$ consequently enters the internal response, even though the incident field itself undergoes no rotating-frame evolution.

More generally, the time evolution of the internal DOFs of a stationary, axially symmetric rotating body as expressed in the lab frame is generated by
\be
    H_\text{rot}=H_0+\Omega J_z ,
\label{eq:RotHamiltonianMain}
\ee
where $H_0$ is the reference Hamiltonian in the corotating frame and $J_z$ is the total angular momentum around the rotation axis.
This parallels the electrostatic relation $H_V=H_0+VQ$, with angular momentum replacing charge operator, $Q \to J_z$, and $V \to  \Omega$.
In both cases, the response of the internal sector depends on an energy difference shifted relative to the energy carried by the incoming wave in the lab frame.
The corresponding (Heisenberg/interaction-picture) operators\footnote{Recall that a Heisenberg-picture operator evolving with the Hamiltonian $H$ is $O(x^0,\bm{x}) \coloneqq e^{i H x^0} O(0,\bm{x}) e^{-i H x^0}$.
}
evolve with the Hamiltonian~\eqref{eq:RotHamiltonianMain}, giving them an additional rotation relative to the reference operators evolving under $H_0$,
\be
    \tilde O_A(x) = e^{i\Omega J_z x^0}O_{A}(x)e^{- i\Omega J_z x^0} ,
\label{eq:RotOperatorMain}
\ee
where $A$ collectively denotes possible operator indices.
For scalar operators, this can be amounts to a coordinate shift~\eqref{eq:CoordTransfRot}.
For fields with spin, the Lorentz indices are also affected by the transformation.
Indeed, a more general transformation of the operator is given by
\be
   U_\Omega(x^0) = \exp\!\bigg(\frac{i}{2} \phi_{\mu\nu} J^{\mu\nu}\!\bigg) ,
\ee
where $\phi_{\mu\nu}=2\Omega x^0 \delta_{[\mu}^1 \delta_{\nu]}^2$ in the rest frame of $u_1$ but would include boosts to and from that frame if written in another frame.
In the case of scalar, vector and tensor operators, we have
\begin{subequations} \begin{align}
\label{eq:OperatorFrameChange0}
\tilde{O}(x) & \coloneqq U_\Omega(x^0) O(x) U_\Omega^\dagger(x^0)
 = O\big(R_\Omega^{-1}(x^0)x\big) , \\
\label{eq:OperatorFrameChange1}
\tilde{O}^\mu(x) & \coloneqq U_\Omega(x^0) O^\mu(x) U_\Omega^\dagger(x^0)
 = R_\Omega{}^\mu{}_\nu(x^0) O^\nu\big(R_\Omega^{-1}(x^0)x\big) , \\
\label{eq:OperatorFrameChange2}
\tilde{O}^{\mu_1 \dots \mu_r}(x) & \coloneqq U_\Omega(x^0) O^{\mu_1 \dots \mu_r}(x) U_\Omega^\dagger(x^0)
 = R_\Omega{}^{\mu_1}{}_{\nu_1}(x^0) \cdots R_\Omega{}^{\mu_r}{}_{\nu_r}(x^0)\,O^{\nu_1 \dots \nu_r}\big(R_\Omega^{-1}(x^0)x\big) .
\end{align} \label{eq:OperatorFrameChange}%
\end{subequations}
Note that these properties hold for \emph{time-dependent} rotations which are not part of global Lorentz transformations (routinely assumed in relativistic QFT) despite looking analogously.
In view of this subtlety, we justify them further in \cref{app:QFTRot} for a scalar operator, see \cref{eq:ScalarRotTransform}, and in \cref{app:VectorOperatorRotTime} for operators with indices.

These relations allow to express different interacting operators in a common frame.
Equivalently, one may transform the incident field into the body's rotating frame or express the body's operators in the lab frame --- this follows simply from the diffeomorphism invariance of the action.
These are equivalent descriptions of the same interaction; either way the rotation is included only once.
Either way, in the rest of this section, we will only rely on the weaker assumption 
$U(\theta) O^\mu(0) U^\dagger(\theta) = R^\mu{}_\nu(\theta) O^\nu(0)$ for vector (and tensor) operators \emph{at the origin}, where the time-dependent angle substitution $\theta=\Omega t$ is harmless.

We should stress the fact that a change of coordinates alone leaves physical observables unchanged.
The physical ingredient in the present problem is the rotation of the body relative to the lab frame, together with the internal channels through which it can exchange energy and angular momentum with the wave.
The cylindrical-cavity construction in \cref{app:QFTRot} establishes the relation between the generators and the associated operator transformations.
It does not, by itself, supply the dissipative dynamics responsible for superradiance~\cite{Endlich:2016jgc}. These will be eventually described by the internal DOFs, encoded here by the Wilson coefficients inside scattering amplitudes, along with the spectral function, similarly to \cref{sec:ElectrostaticSuperr}.
We still work in the long-wavelength regime~\eqref{eq:FrequencyApprox}.\footnote{The infinite cylinder used in \cref{app:QFTRot} serves to illustrate the rotating-frame quantization and motivate the form of the Hamiltonian relation~\eqref{eq:RotHamiltonianMain}.
The scattering approximation used here instead concerns a compact target whose relevant spatial dimensions are small compared with the incident wavelength.
}
Its translational motion can then be described by a localized massive wavepacket, while its internal dynamics are encoded in transition amplitudes and inclusive sums over final states. Furthermore, we work at leading order in the scattering interaction, neglecting its back-reaction on the body's angular velocity, treating $\Omega$ as fixed.
Finally, at the end of the calculation we will also invoke the classical limit that puts us in the heavy-particle regime (\cf \cref{eq:HeavyMassLimitEl})
\be
   \omega \sim |m\Omega| \ll M_1.
\ee

\subsection{Rotational scattering setup}
The scattering setup for the rotational superradiance closely follows that of the charged case discussed in \cref{sec:ScattSetupEl}.
We are also going to compute the change in particl flux~\cite{Endlich:2016jgc}.
The initial state is a rotating BH and a massless wave in a partial-wave basis.
We compute the leading-order absorption and emission probabilities as described in~\cref{eq:AbsEmProb}.

\begin{figure}
    \centering
    \includegraphics[width=0.8\linewidth]{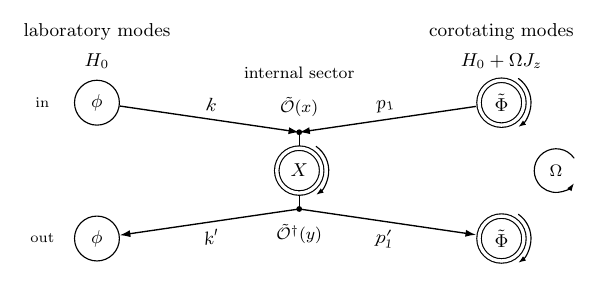}
    \caption{Diagrammatic representation of the scattering process}
\label{fig:Power-scalar}
\end{figure}

For a rotating body, which will be later matched to a Kerr BH in the classical limit, there are many different ways to represent it using QFT methods.
Here we will describe the spinning massive compact object as a \emph{scalar particle in a rotating frame}.
Henceforth, it will be centered at the origin, and represented as a wavepacket in the incoming massive state~\eqref{eq:InitialState_CompactObject}.
In principle, we could have included an impact parameter in this state but we set it to zero, $b^\mu=0$, to avoid an initial non-zero value for the classical orbital angular momentum as explained in \cref{app:OrbitalAngularMomentum}.\footnote{Note that the mass $M_1$ of this state, as identified by the lab observer is not the same as the mass parameter of the field as defined inside the action in the corotating frame in \cref{app:QFTRot}.
}
For the massless particle, we pick a partial-wave coherent state
\be
a_{j'\!,m',h'}(\omega) \ket{\gamma_{j,m,h}} = \delta_{j'}^j \delta_{m'}^m \delta_{h'}^h \gamma(\omega) \ket{\gamma_{j,m,h}} .
\label{eq:SphericalCoherentState2}
\ee
describing a classical wave of chosen helicity $h$ and angular-momentum quantum numbers $j,m$, which for brevity we will again suppress inside the states $\ket{\gamma}$.

As in \cref{sec:ElectrostaticSuperr}, our main goal will be again to compute the probabilities of complete absorption and spontaneous emission during a scattering event of the massive compact object with the massless coherent state.
The formulas that we will use for the computation of the probability were already derived in \cref{eq:AbsEmProb}.
In~\cite{Aoude:2023fdm}, two of the current authors considered $P_\text{abs}$ for non-rotating BHs.
In the following, we will perform a similar probability computation but taking into account the change of frame discussed in~\cref{sec:Frame}.
We will start with the leading-order EM case and follow with the gravitational case.
In both cases, we will include one coupling-constant power inside the definition of the respective EM field strength $F_{\mu\nu}$ and the linearized Weyl tensor $C_{\mu\nu\rho\sigma}$.
In both EM and gravity cases, we will conveniently absorb $1/\sqrt{\hbar}$ into the coupling constants~\cite{Kosower:2018adc}
\be
    \sqrt{\alpha_e} = e/\sqrt{4\pi \hbar}, 
    \qquad \quad
    \kappa = \sqrt{32\pi G/\hbar}.
\ee

%%%%%%%%%%%%%%%%%%%%%%%%%%%%%%%%%%%%%%%%%%%%%%%%%%
\subsection{Electromagnetic superradiance}
%%%%%%%%%%%%%%%%%%%%%%%%%%%%%%%%%%%%%%%%%%%%%%%%%%

To understand the rotational effects from an amplitudes perspective, we can start with the case where an EM wave impinges on a massive scalar particle (in the rotating reference frame).
The effective interaction can be represented by
\be
\label{eq:ToyModelSuperRad_Lagrangian}
    \mathcal{L}_\text{int}(x) = M_1^{-1}\Big[g^\text{EM}_0 \tilde{O}^\dagger_\nu(x) F^{\mu\nu}(x) \partial_\mu {\tilde \Phi}(x) + \text{h.c.} \Big] + \mathcal{L}_\text{NLO},
\ee
where $F^{\mu\nu} \coloneqq e\,(\partial^\mu A^\nu - \partial^\nu A^\mu)$ is the photon field strength, and $e$ is the overall EM coupling parametrizing the strength of the interaction.
Higher orders in the EFT expansion are represented by $\mathcal{L}_\text{NLO}$.
Possible nonperturbative effects are captured by the operator and later by the spectral function.
The three-point amplitude generated by this interaction can be improved perturbatively by photon loops, as discussed in \cref{sec:Higher_Order_Contributions}.

\paragraph{Building blocks.}
From a purely on-shell perspective, we can bootstrap the same type of interaction using the massless and massive little groups~\cite{Arkani-Hamed:2017jhn}.
Let us for simplicity start with \emph{non-corotated} operators $O^\dagger_\nu(x)$ or its tensor counterparts.
Taking the spinning states $X_\text{plw}$ in the plane-wave (``plw'') basis,
we may represent the spinning effective-field operators of this type on shell by
\be
   \bra{X} O^\dagger_{\nu_1\dots\nu_{s_X}\!}(x) \ket{0} \quad \Rightarrow \quad 
   \bra{X_\text{plw}} O^\dagger_{\nu_1\dots\nu_{s_X}\!}(x) \ket{0}
    ~\sim~ e^{ip_X\cdot x}\varepsilon^{*\{b\}}_{\nu_1\dots\nu_{s_X}\!}(p_X) ,
\ee
where $\{b\}$ are a symmetrized collection of $2s_X$ little-group ${\rm SU}(2)$ indices.
Given this interpretation, we can bootstrap  the three-point interaction for this type of processes using spin-changing, mass-changing three-point amplitudes for the most general case~\cite{Aoude:2023fdm} 
\be
{\bm \A}_\text{abs}(p_2,s_2|p_1,0;k,h)
= g^{h}_{0,0,s_2}(w)M_1^{1-2s_2}
\braket{\bar{\bm{2}}k}^{s_2-h}[\bar{\bm{2}}k]^{s_2+h} .
\label{eq:AmpsGeneral}
\ee
For $s_2=|h|=1$, this is what one easily obtains from the \emph{non-corotated} version of the Lagrangian~\eqref{eq:ToyModelSuperRad_Lagrangian} with the identification $g^{\pm1}_{0,0,1}(w) = \pm i e g_0^\text{EM}/2 + \mathcal{O}(w)$.
We have also contracted the ${\rm SU}(2)$ little-group indices with auxiliary variables~\cite{Chiodaroli:2021eug,Aoude:2021oqj}, \ie $\bra{\bar{\bm{2}}} \coloneqq \bra{2_a} \bar\beta^a$.
This, of course, assumes that these states are plane-wave states. Interactions between a scalar, a photon and a massive spin-1 field are of higher mass dimension by construction and naturally appear in the Standard Model EFT~\cite{Grzadkowski:2010es}.
However, we will need to construct a massive partial-wave basis $\ket{X_\text{prw}}$ to account for the \emph{corotated} operator.

Once the interaction~\cref{eq:ToyModelSuperRad_Lagrangian} is contracted with a massless on-shell state, it will involve the plane-wave one-point function
\be
\label{eq:FmunuDef}
f_{k,h}^{\mu\nu} \coloneqq e\left[k^\mu \varepsilon_h^\nu(k) -k^\nu  \varepsilon_h^\mu(k)\right]
\qquad \Rightarrow \qquad
\bra{0}F^{\mu\nu}(x) \ket{k,h} = -i e^{-ik\cdot x}\,f_{k,h}^{\mu\nu} ,
\ee
or its partial-wave version
\be
    \bra{0}F^{\mu\nu}(x) \ket{\gamma}
    = \braket{0|\gamma}\!\int_0^\infty\!\hat\dd\omega\,\gamma(\omega)
    \frac{4\pi }{\sqrt{2\omega}}\!\int_k\!\hat\delta(k \cdot u_1-\omega)\,{}_{-h}Y_{j,m}(k;u_1,n)
    \underbrace{\bra{0}F^{\mu\nu}(x)\ket{k,h}}_{-ie^{-ik\cdot x}\,f_{k,h}^{\mu\nu}} ,
\ee
where we have used the basis-change relation~\eqref{eq:Momentum2Spherical}.
Here and below, we use the obvious contraction $(p_1\cdot f_{k,h})^\nu \coloneqq p_{1\mu} f_{k,h}^{\mu\nu}$.
Similarly to the charged case in  \cref{eq:ChargedSMatrix}, the absorptive $S$-matrix element derived from \cref{eq:ToyModelSuperRad_Lagrangian} is then given by
\be
\label{eq:EMSMatrix}
\bra{X} S \ket{\psi;\gamma} = -i g_0^\text{EM}M_1^{-1}  
     \!\int\!\dd^4x\!\int_{\psi(p_1),\gamma(\omega),Y(k)}\!e^{-i (p_1 + k) \cdot x} 
     (p_1 \cdot f_{k,h})^\nu \bra{X} \tilde{O}^\dagger_\nu(x) \ket{0},
\ee
where $\int_{Y(k)}$ is henceforth understood to take into account the helicity of the \emph{spin-weighted} spherical harmonics~\cite{Aoude:2023fdm}.
In this formula, we have used the fact that the initial scalar wavepacket carries no angular momentum as long as it is centered around $\bm{x}=0$ and $u_{1x} = u_{1y} = 0$ initially, see \cref{app:OrbitalAngularMomentum} for further details.

\paragraph{Corotation.}
Together with its complex conjugate, the amplitude~\eqref{eq:EMSMatrix} gives the probability
\begin{align}\!\!\!
   P^\text{LO}_\text{abs} = \SumInt_X |\braket{X|S|\psi;\gamma}|^2
 = \frac{|g_0^\text{EM}|^2}{M_1^2}\!&\int\!\dd^4x\,\dd^4y\!
   \int_{\psi(p_1),\gamma(\omega),Y(k)}\!\!e^{-i(p_1+k) \cdot x}\!
   \int_{\psi^*(p_1'),\gamma^*(\omega'),Y^*(k')}\!\!e^{i(p_1'+k') \cdot y} \nn \\ & \times
   (p_1 \cdot f_{k,h})^\nu (p_1' \cdot f_{k'\!,h}^*)^\mu 
   \smash{\SumInt_X} \bra{0}{\tilde O}_\mu(y)\ket{X} \bra{X}{\tilde O}^\dagger_\nu(x)\ket{0} .
\label{eq:PabsEM1}
\end{align}
Let us focus for a moment on the central building block
\be
\label{eq:2ptFunctionCorotated}
\smash{\SumInt_X} \bra{0}{\tilde O}_\mu(y)\ket{X} \bra{X}{\tilde O}^\dagger_\nu(x)\ket{0}
 = \bra{0}{\tilde O}_\mu(y) {\tilde O}^\dagger_\nu(x)\ket{0} ,
\ee
namely, the corotated two-point function with both operators evolving according to \cref{eq:RotOperatorMain}.
This object was introduced and extensively discussed for two scalar operators, \ie $\bra{0}\tilde{O} (y)\tilde{O}^\dagger(x)\ket{0}$ in \cref{sec:Kallen_Lehmann_rep}, where the operators were shifted by a charge transformation, whereas now they are corotated.
This discussion is similar to the worldline transformations in~\cite{Endlich:2016jgc}.
In the case of two scalar operators, the transformation is given by \cref{eq:OperatorFrameChange0}, so that the unrotated and rotated two-point functions are related by
$\bra{0}{\tilde O}(y){\tilde O}^\dagger(x)\ket{0} = \bra{0}O\big(R_\Omega^{-1}(y^0)y\big) O^\dagger\big(R_\Omega^{-1}(x^0)x\big) \ket{0}$,
(with the frame choice~\eqref{eq:RotHamiltonianMain} and the assumption that the vacuum is isotropic).
The new elements here compared to~\cref{sec:ElectrostaticSuperr} are that the $X$ states transform under rotation and that we have vector operators.

A non-rotated Wightman two-point function of a spin-1 operator may be represented as~\cite{Karateev:2019ymz,Karateev:2020axc,Loparco:2023rug}
\be
   \bra{0}O_\mu(y)O^\dagger_\nu(x)\ket{0}  = \int\!\hat\dd^4p \int_0^\infty\!\!\dd\mu^2\,e^{ip\cdot (x-y)}\rho_{\mu\nu}(p)\hat\delta^+(p^2-\mu^2) ,
\ee
using a density tensor
\begin{subequations}
\be
   2\pi\theta(p^0) \rho_{\mu\nu}(p) \coloneqq \smash{\sum_X} \int_{p_X}\!\!\hat\delta^{(4)}(p-p_X) \braket{0|O_\mu(0)|p_X} \braket{p_X|O_\nu^\dagger(0)|0} ,
\label{eq:SpectralFunctionDef2}
\ee
where we have used the resolution of unity $\smash{\SumInt_X \ket{X} \bra{X} = \sum_X \int_{p_X}  \ket{p_X} \bra{p_X}}$ in terms of definite-momentum states.
In the definition~\eqref{eq:SpectralFunctionDef2}, $X$ stands for all remaining quantum numbers that may represent the internal DOFs.
We can decompose this spectral function using the projectors~\cite{Karateev:2020axc}:
\be
\label{eq:RhoTensorDecomp}
   \rho_{\mu\nu}(p)
    = \rho_0(p^2) \Pi^0_{\mu\nu}(p) - \rho_1(p^2) \Pi^1_{\mu\nu}(p) , \qquad 
   \Pi^0_{\mu\nu}(p) \coloneqq \frac{p_\mu p_\nu}{p^2} ,  \qquad
   \Pi^1_{\mu\nu}(p) \coloneqq  \eta_{\mu\nu}-\frac{p_\mu p_\nu}{p^2} ,
\ee
\label{eq:RhoTensor}%
\end{subequations}
so that the superscripts of the spectral-function coefficients on the right-hand side may be understood as the spin magnitudes of the internal modes of the compact object.

We now account for the co-rotation of the operators $\tilde{O}_\mu(x) = e^{i\Omega J_z x^0} O_\mu(x) e^{-i\Omega J_z x^0}$.
Unlike \cref{eq:Pabs1}, where the charge $\hat{Q}$ could be measured directly on definite-momentum states, we cannot do this with $\hat{J}_z$ and are therefore forced to switch basis to partial-wave states.
These states diagonalize the total angular momentum operator squared ${\bm J}^2$, its projection $J_z$ on the $z$-axis, the intrinsic spin squared ${\bm S}^2$ and the helicity ${\bm S}\cdot \bm{P}/|{\bm P}|$, as well as the Hamiltonian $P^0$.
The difference from the partial-wave states in \cref{eq:Momentum2Spherical} is their massive nature (see \eg \cite{Endlich:2016jgc}):
\be
\label{eq:Momentum2SphericalMassive}
   a_h(p) = \frac{4\pi}{\!\sqrt{2|\bm{p}|}}\!\sum_{j=|h|}^\infty\,\sum_{m=-j}^j\!\!{}_{-h}Y_{j,m}(\hat{\bm{p}})\,a_{j,m,s,h}(p^0) , \qquad
   a_{j,m,s,h}(E) = \frac{4\pi}{\sqrt{2K}}\!\int_p\!\hat\delta(p^0{-}E)\,{}_{-h}Y_{j,m}^*(\hat{\bm{p}}) a_h(p) ,
\ee
where $K \coloneqq \sqrt{E^2-M^2}$.
In order to unclutter the notation, we will label such \emph{massive} states as $\ket{X_\text{prw}}$ (as opposed to the plane-wave realization $\ket{X_\text{plw}}$)
\be
   \ket{X_\text{prw}} \coloneqq \ket{E_X,j_X,m_X,s_X,h_X}
   \qquad \Rightarrow \qquad
   J_z \ket{X_\text{prw}} = \hbar m_X \ket{X_\text{prw}} ,
\label{eq:Xprw}
\ee
with mass $M_X$ and, as elsewhere in the paper, we set $\hbar=1$, unless otherwise stated.
The resolution of unity is then\footnote{In the following, we will neglect further effects of the rotation on the initial massive particle, besides the frame rotation.
Assuming that it stays fixed at the origin, it carries no angular momentum, which is verified in \cref{app:OrbitalAngularMomentum} for completeness.
This will be further justified by the fact the computation below is done in the rest frame of the massive particle, $p_\rma^\mu \approx M_1 u_1^\mu = M_1 (1,\bm{0})$.
}
\be
\label{eq:PartialWaveXsummation}
   \smash{\SumInt_{X_\text{prw}}} \ket{X_\text{prw}}\bra{X_\text{prw}}
     =\!\!\!\sum_{\{s,h,j,m\}_X} \int_{M_X}^\infty \hat\dd E_X \ket{E_X,j_X,m_X,s_X,h_X} \bra{E_X,j_X,m_X,s_X,h_X} ,
\ee
where $\{s,h,j,m\}_X \coloneqq \{s_X,h_X,j_X,m_X\}$ and the sum over different species is implicit.
The also implicit summation limits are $s_X \geq 0$, $|h_X| \leq s_X$, $j_X \geq |h_X|$ and $|m_X| \leq j_X$.
With this resolution of unity plugged inside the two-point function~\eqref{eq:2ptFunctionCorotated}, the corotation amounts to the exponential $e^{im_X\Omega(x^0-y^0)}$.

\paragraph{Unraveling basis change.}
We still wish, however, to relate the two-point function to the spectral function~\eqref{eq:RhoTensor}.
To achieve this, we consider the remaining partial-wave matrix element $\bra{X_\text{prw}} O^\dagger_\nu(x) \ket{0}$, after the $e^{im_X\Omega x^0}$ factored out of it, and plug in the definite-momentum states:
\begin{align}
\label{eq:PartialWave_1ptFunction}
   \bra{X_\text{prw}} O^\dagger_\nu(x) \ket{0} &
 = \smash{\sum_{s,h}}\!\int_{p_X}\!\braket{E_X,j_X,m_X,s_X,h_X|p_X,s,h}
   \bra{p_X,s,h} e^{ip_X\cdot x} O^\dagger_\nu(0) \ket{0} \\ &
 = \frac{4\pi}{\sqrt{2K_X}}\int_{p_X}\!\!
   \hat\delta(p_X^0-E_X)\,{}_{-h_X\!}Y^*_{j_X,m_X}(\hat{\bm{p}}_X)\,e^{ip_X \cdot x}\,
   \bra{p_X,s_X,h_X} O^\dagger_\nu(0) \ket{0}, \nn
\end{align}
where we have used the basis-state relationship~\eqref{eq:Momentum2SphericalMassive}.
Writing the same relation for the second matrix element $\bra{0}{\tilde O}_\mu(y)\ket{X_\text{prw}}$, we can write the corotated two-point function~\eqref{eq:2ptFunctionCorotated} as
\begin{align}
 & \bra{0}{\tilde O}_\mu(y) {\tilde O}^\dagger_\nu(x)\ket{0}
 = \SumInt_{X_\text{prw}} e^{im_X\Omega(x^0-y^0)} \bra{0} O_\mu(y) \ket{X_\text{prw}} \bra{X_\text{prw}} O^\dagger_\nu(x)\ket{0} \\ &
 = \smash{\SumInt_{X_\text{prw}}} \frac{1}{2K_X} e^{i m_X \Omega (x^0 {-} y^0)}\!\int_{Y^*(p_X),Y(p_X')}\!
   e^{i(p_X\cdot x - p_X'\cdot y)} \braket{0|O_\mu(0)|p_X',s_X,h_X} \braket{p_X,s_X,h_X|O_\nu^\dagger(0)|0} , \nn
\end{align}
where we have used the massive analogue of the shortened measure~\eqref{eq:ShortIntegralMeasures}, namely
\be
\label{eq:ShortIntegralMeasure2}
\int_{Y^*(p_X)}\!\!\coloneqq\!4\pi\!\!\int_{p_X}\!\!\hat\delta(p_X^0-E_X)\,{}_{-h_X\!}Y^*_{j_X,m_X}(\hat{\bm{p}}_X) .
\ee

\paragraph{Variable change.}
In order to evaluate the above summation, we come back to the absorption probability~\eqref{eq:PabsEM1} and make use of the momentum conservation in it.
We can perform the three-dimensional spatial integral to write it as
\begin{align}
\label{eq:AbsEMSuperrMaster}
    P_{\rm abs}^{\rm LO}&= \frac{|g_0^\text{EM}|^2\!}{M_1^2}\!\! \int_{\substack{\psi(p_1),\gamma(\omega),Y(k)\\\psi^*(p_1'),\gamma^*(\omega'),Y^*(k')}}\!\!\!
      (p_1 \cdot f_{k,h})^\nu  (p_1' \cdot f^*_{k'\!,h})^\mu\!
      \int\!\dd x^0 \dd y^0\,e^{-i (p_1^0 + k^0) x^0} e^{i (p_1'^0 + k'^0) y^0} \\
      & \times \smash{\SumInt_{X_\text{prw}}} \frac{1}{2K_X} e^{i m_X \Omega (x^0 {-} y^0)}\!
      \int_{Y^*(p_X),Y(p_X')}\!e^{i(p_X^0 x^0 - p_X'^0 y^0)} \hat\delta^{(3)}(\bm{p}_1 + \bm{k} - \bm{p}_X) \hat\delta^{(3)}(\bm{p}_1' + \bm{k}' - \bm{p}'_X) \nn \\
      & \qquad  \qquad \qquad \qquad \qquad \qquad \qquad \qquad \qquad \quad \times \braket{0|O_\mu(0)|p_X',s_X,h_X} \braket{p_X,s_X,h_X|O_\nu^\dagger(0)|0} . \nn
\end{align}
Recall that for simplicity work in the rest frame of the classical four-velocity, $u_1^\mu =(1, \bm{0})$ and choose the same $z$-axis for the quantum numbers of all four spherical harmonics involved in \cref{eq:AbsEMSuperrMaster}.
To simplify the rest of the computation, we perform a change of variables that rotates the unprimed momenta $(p_1,k,p_X) \to (R\,p_1, R\,k, R\,p_X)$ around the $z$-axis with the matrix $R_\Omega{}^\mu{}_\nu(x^0-y^0)$.
In other words, each four-momentum $\ell^\mu$ is swapped for
\be
   \ell^\mu \to (R\,\ell)^\mu \coloneqq R_\Omega{}^\mu{}_\nu(x^0\!-y^0) \ell^\nu, \qquad \quad
   R_\Omega{}^\mu{}_\nu(t) \coloneqq \left(
   \begin{smallmatrix}
      1 & 0 & 0 & 0 \\
      0 &\,\cos(\Omega t) & {-}\sin(\Omega t)\,& 0 \\
      0 &\,\sin(\Omega t) & \cos(\Omega t)\,& 0 \\
      0 & 0 & 0 & 1
   \end{smallmatrix} \right)\!.
\label{eq:VariableRotation}
\ee
Under this change of variables, the integrals $\int_{p_1},\int_k, \int_{p_X}$ and the delta function $\hat\delta^{(3)}(\bm{p}_1 + \bm{k} - \bm{p}_X)$ are all invariant.
Moreover, all functions that depend on the energies of the particles, like the exponentials or the wavefunctions,\footnote{In the rest frame of $u_1$, we have $\psi(p_1) \propto \smash{\exp\!\big({-}\tfrac{p_1^0}{\xi M_1}\big)}$, so $\psi(Rp_1) = \psi (p_1)$ trivially.
} also do remain the same.
However, the field-strength contractions transform as
\be
(p_1 \cdot f_{k,h})^\nu \to (Rp_1 \cdot f_{Rk,h})^\nu
 = e^{ih\phi_k\Omega(x^0-y^0)} R_\Omega{}^\nu{}_\rho(x^0\!-y^0)\,(p_1 \cdot f_{k,h})^\rho ,
\ee
where $e^{ih\phi_k\Omega(x^0-y^0)}$ gives a ${\rm U}(1)$ little-group factor with a constant but convention- and $k$-dependent phase~$\phi_k$.
The effective-operator matrix element also transforms with its own helicity phase factor:
\beal
   e^{-ih_X\phi_{p_X}\Omega(x^0-y^0)} \braket{Rp_X,s_X, h_X| O_\nu^\dagger(0) |0}
    = \braket{p_X, s_X, h_X| U_\Omega(x^0\!-y^0) O_\nu^\dagger(0) |0} & \\
    = \braket{p_X, s_X, h_X| U_\Omega(x^0\!-y^0) O_\nu^\dagger(0) U^\dagger_\Omega(x^0\!-y^0) |0} & \\
    = R_{\Omega\,\nu}{}^\sigma(x^0\!-y^0) \braket{p_X, s_X, h_X| O_\sigma^\dagger(0) |0} & ,
\eeal
where we have used the isotropy of the vacuum state and the fact that $U_\Omega(x^0\!-y^0)$ is the unitary Hilbert-space representation of this rotation.
Note that we are merely using this rotation at the spatial origin, which is (classical) location of the compact object, so we are not performing this local spacetime-coordinate transformation to the whole field operator $O^\dagger_\nu(x)$.
The contraction of the above terms transforms as
\begin{align}
   (Rp_1 \cdot f_{Rk,h})^\nu \braket{Rp_X, s_X, h_X| O_\nu^\dagger(0) |0} &
    = e^{ih\phi_k\Omega(x^0-y^0)} (p_1 \cdot f_{k,h})^\rho R_\Omega{}^\nu{}_\rho R_{\Omega\,\nu}{}^\sigma \braket{p_X, s_X, h_X| O_\sigma^\dagger(0) |0} \nn \\ &
    = e^{ih\phi_k\Omega(x^0-y^0)} (p_1\cdot f_{k,h})^\nu \braket{p_X, s_X, h_X| O_\nu^\dagger(0) |0} ,
\end{align}
where we have used $R_\Omega{}^\nu{}_\rho R_{\Omega\,\nu}{}^\sigma = \delta_\rho^\sigma$ and in the end renamed the remaining dummy index.
This shows that this matrix element is actually invariant under this rotation up to the little-group transformation.
The only other place where the rotation enters is in the argument of spherical harmonics.
In the rest frame of with respect to $u_1$, we carefully pick the angular-momentum quantization axis to be the $z$-axis, \ie $n = (0,0,0,1)$, both for the massless- and massive-momentum harmonics.
With this choice, their transformation properties are
\begin{subequations} \begin{align}
    {}_{-h}Y_{j,m}(Rk;u_1,n) & ={}_{-h}Y_{j,m}(k;u_1,n) e^{im\Omega(x^0-y^0)} e^{-ih\phi_k\Omega(x^0-y^0)},  \\
    {}_{-h_X\!}Y^*_{j_X,m_X}(R\hat{\bm{p}}_X) & =  {}_{-h_X\!}Y^*_{j_X,m_X}(\hat{\bm{p}}_X) e^{-im_X\Omega(x^0-y^0)} e^{ih_X\phi_{p_X}\Omega(x^0-y^0)} ,
\end{align} \end{subequations}
where we have separated the phases due to the magnetic quantum numbers and those due to the helicity weights.

\paragraph{Absorption.}
Putting all of this back in the absorption probability~\eqref{eq:AbsEMSuperrMaster}, one observes that the massless and massive little-group factors all cancel each other, as do the $m_X$-dependent phases, so only the exponential $e^{im\Omega(x^0-y^0)}$ survives and let us perform the time integrals
\begin{align}\!\!\!
   P_{\rm abs}^{\rm LO} = &\,\frac{|g_0^\text{EM}|^2\!}{M_1^2}\!\!
      \int_{\!\substack{\psi(p_1),\gamma(\omega),Y(k)\\\psi^*(p_1'),\gamma^*(\omega'),Y^*(k')}\!}\!\!\!\!
      (p_1{\cdot}f_{k,h})^\nu  (p_1'{\cdot}f^*_{k'\!,h})^\mu\!
      \smash{\SumInt_{X_\text{prw}}}\!\frac{1}{2K_X}
      \smash{\int_{\substack{Y(p_X')\\Y^*(p_X)}}}\!\!
      \hat\delta^{(3)}(\bm{p}_1{+}\bm{k}{-}\bm{p}_X)
      \hat\delta^{(3)}(\bm{p}_1'{+}\bm{k}'{-}\bm{p}'_X) \nn \\ &\!\times
      \hat\delta(p_1^0{+}k^0{-}p_X^0{-}m\Omega)\,
      \hat\delta(p_1'^0{+}k'^0{-}p_X'^0{-}m\Omega)
      \braket{0|O_\mu(0)|p_X',s_X,h_X}
      \braket{p_X,s_X,h_X|O_\nu^\dagger(0)|0} .\!
\label{eq:AbsProbRotIntermediate}
\end{align}
We now perform the $X_\text{prw}$ summations as per \cref{eq:PartialWaveXsummation} using the completeness relations~\cite{Goldberg:1966uu}
\begin{subequations} \begin{align}
   \sum_{j_X,m_X}\!{}_{-h_X\!}Y^*_{j_X,m_X}(\hat{\bm{p}}_X)\,{}_{-h_X\!}Y_{j_X,m_X}(\hat{\bm{p}}'_X) & = \delta(\cos\theta_X {-} \cos\theta_X')  \delta(\varphi_X {-} \varphi'_X),
\label{eq:SphericalCompletion} \\
    \smash{\int_{M_X}^\infty} \hat\dd E_X \hat\delta(p_X^0 - E_X) \hat\delta(p_X'^0 - E_X) & = \hat\delta( p_X^0 - p_X'^0) ,    
\label{eq:EnergyDeltaFunctions}
\end{align} \label{eq:SphericalEnergyDeltaFunctions}%
\end{subequations}
as well as the $\int_{p_X'}$ expressed in spherical coordinates
\be
   \int_{p_X'} = \frac{2K_X}{(4\pi)^2}\!\int_{M_X}^\infty\!\hat\dd p_X'^0 \int\!\dd\Omega_{\hat{\bm{p}}_X'} ,
\ee
so that the integral over the solid angle and over $p_X'^0$ can be readily performed using \cref{eq:SphericalEnergyDeltaFunctions}:
\beal\!\!\!\!
   P_{\rm abs}^{\rm LO} = \frac{|g_0^\text{EM}|^2\!}{M_1^2}\!\!
      \int_{\!\substack{\psi(p_1),\gamma(\omega),Y(k)\\\psi^*(p_1'),\gamma^*(\omega'),Y^*(k')}\!}\!\!\!\!
      (p_1{\cdot}f_{k,h})^\nu  (p_1'{\cdot}f^*_{k'\!,h})^\mu\!
      \sum_{S_X, h_X}\!\int_{p_X}\!
      \hat\delta^{(3)}(\bm{p}_1{+}\bm{k}{-}\bm{p}_X)\,
      \hat\delta^{(3)}(\bm{p}_1'{+}\bm{k}'{-}\bm{p}_X) &\!\!\\ \times\,
      \hat\delta(p_1^0{+}k^0{-}p_X^0{-}m\Omega)\,
      \hat\delta(p_1'^0{+}k'^0{-}p_X^0{-}m\Omega)
      \braket{0|O_\mu(0)|p_X,s_X,h_X}
      \braket{p_X,s_X,h_X|O_\nu^\dagger(0)|0} & ,\!\!\!
\label{eq:AbsProbRotIntermediate2}
\eeal
and the integral over the $X$-species remains implicit.
The formula~\eqref{eq:AbsProbRotIntermediate2} is finally amenable to inserting the tensorial spectral function defined in~\cref{eq:SpectralFunctionDef2}, which leads to
\begin{align}
   P_\text{abs}^\text{LO} & = \frac{|g_0^\text{EM}|^2}{M_1^2}
\int_{\!\substack{\gamma(\omega),Y(k)\\\gamma^*(\omega'),Y^*(k')}\!}
\int\!\hat\dd ^4p_\rma |\psi_\xi(p_\rma)|^2 \int_0^\infty\!\dd M_2^2 \rho_{\mu\nu}(p_2)
    \\
    &\quad\times \hat\delta^+(p_\rma^2{-}M_1^2{-}k{\cdot}k'/2)\,
    \hat\delta(2p_\rma\!\cdot k - 2p_\rma\!\cdot k')
    \big[\big(p_\rma-\tfrac{k-k'}{2}\big)\cdot f_{k,h}\big]^\nu
    \big[\big(p_\rma+\tfrac{k-k'}{2}\big)\cdot f^*_{k'\!,h}\big]^\mu
    \nnl
    &\qquad \qquad \qquad \qquad\,\times
    \hat\delta^+\big(M_1^2 + 2 p_\rma\!\cdot k+ k \cdot k' - M_2^2 - m \Omega (2p_\rma^0+ k^0+k'^0) + m^2 \Omega^2 \big), \nn
\end{align}
where we used the change of variables in \cref{eq:ChangeOfMomenta} and did the $q$ and $p_2$ integrals with the help of the delta functions.
The spectral function we inserted is the one defined in \cref{eq:RhoTensor} and it has two contributions. The spin-0 term of $\rho_{\mu\nu}$ vanishes after using $4$-momentum conservation because $F^{\mu\nu}$ is antisymmetric,\footnote{To be precise, the energy component $p_2^0$ has support on the shifted delta-function, $p_2^0= p_1^0 + k^0 - m \Omega$, contrary to the spatial part. In the rest frame this can be rewritten as $p_2^0= (M_1 - m \Omega )u_1^0  + k^0$. In this form is clear to see that the spin-0 term vanishes even for the shifted kinematics.
}
and we are left with the spin-1 projector. We simplify further by taking the classical limit, performing the integrals over $\omega, \omega'$ and $p_\rma$, as we did in \cref{sec:ElectrostaticSuperr}. This allows us to approximate $p_\rma \pm \frac{q}{2} \simeq p_\rma$ and express the result in terms of two three-point amplitudes by using that
\be
   \frac{|g_0^\text{EM}|^2\!}{M_1^2} \rho_{\mu\nu}(p_2) (p_1\cdot f_{k,h})^\nu (p_1'\cdot f^*_{k'\!,h})^\mu \simeq \rho_1(M_2^2) \cA^{*\{b\}}(p_2,s_2=1|p_1',k',h) \cA_{\{b\}}(p_2,s_2 = 1|p_1,k,h),
\label{eq:InsertingAmpsEq}
\ee
which holds at leading order in the classical limit. 
Consequently, the leading-order classical absorption probability becomes
\be
   P_{\text{abs,cl}}^\text{LO} = \frac{\pi}{2 M_1 \omega_\text{cl}} \rho_1\big(M_1^2 + 2M_1 (\omega_\text{cl}{-}m \Omega)\big) \int_{\substack{Y(k)\\Y^*(k')}} \! \cA^{*\{b\}}(p_2,s_2=1|p_\rma,k',h) \cA_{\{b\}}(p_2,s_2 = 1|p_\rma,k,h),
\label{eq:ClassicalAbsEMPrelim}
\ee
where the remaining integrations over $k$ and $k'$ are evaluated at fixed frequency $\omega_\text{cl}$. The dependence on the angular velocity is now entirely encoded in the argument of the spectral function after performing the $M_2^2$ integration and neglecting higher order terms in the heavy-particle expansion. 

The remaining angular integrations are readily performed by expressing the three-point amplitudes in terms of SWSH~\cite{Aoude:2023fdm}. This can, of course, be generalized using a bootstrap approach for the amplitudes, and one can see that we would just obtain higher orders in $s_2$. Diagrammatically, the absorption probability is given by
\begin{figure}[!htb]
\centering
$P_\text{abs}^\text{LO } \quad \propto \qquad $
\begin{tikzpicture}[scale=0.9, baseline={([yshift=-\the\dimexpr\fontdimen22\textfont2\relax] current bounding box.center)}]
    \usetikzlibrary{decorations.pathmorphing}
	\tikzset{snake it/.style={decorate, decoration=snake}}
	\path [draw=black, thick] (3.5,0.0) -- (5.0,0.0);
    \path [draw=black, thick] (5.0,0.05) -- (7.0,0.05);
    \path [draw=black, thick] (5.0,-0.05) -- (7.0,-0.05);
    \path [draw=black, thick] (7.0,0.00) -- (8.5,0.00);
    \path [draw=black, snake it, thick] (3.75,1.0) -- (5.0,0.0);
	\path [draw=black, snake it, thick] (7.0,0.0) -- (8.25,1.0);
    \filldraw[fill=blue!25,very thick] (5,0.0) circle (4.0pt);
    \filldraw[fill=blue!25,very thick] (7,0.0) circle (4.0pt);
    \node at (5.5,0.3) (f) {\scalebox{0.8}{$s_2$}};
    \node at (6.5,0.3) (f) {\scalebox{0.8}{$s_2$}};
    \path [draw=red, dashed, very thick] (6.0,0.25) -- (6.0,-0.25);
\end{tikzpicture}
\end{figure}

These three-point mass-changing amplitudes can themselves be written in terms of SWSH~\cite{Aoude:2023fdm}, which greatly facilitates the integrations over $Y(k), Y^*(k')$, since we can use again the orthogonality of the SWSH.  We can then follow the same steps as in \cref{sec:Absorption} and take the classical limit
\be
   \int_{Y(k),Y^*(k')}\!\cA^{*\{b\}}(p_2,s_2=1|p_\rma,k',h) \cA_{\{b\}}(p_2,s_2 = 1|p_\rma,k,h)
    =\frac{e^2|g_0^\text{EM}|^2 \omega_\text{cl}^4}{3\pi }\delta_j^1.
\ee
Finally, we arrive at
\be
    P_{\text{abs,cl}}^\text{LO} (\omega_\text{cl},j=1,m,|h|=1) = \frac{e^2 |g_0^\text{EM}|^2}{6 M_1 } \omega_\text{cl}^3 \rho_1\big(M_1^2 + 2M_1 (\omega_\text{cl}-m \Omega)\big) \delta^j_1 .
\label{eq:ClassicalAbsEM}
\ee
A general-$j$ formula can be computed from \cref{eq:AmpsGeneral} given the results of \cite{Aoude:2023fdm} --- see \eg eq.(4.21) in that reference --- which would be valid for all allowed values of $s_2$. Although here we are using directly the two-point functions as the building blocks, going to higher orders will be cumbersome; that is where the mass-changing amplitudes will streamline the computation.
As mentioned in~\cref{eq:RhoTensor}, the spectral tensor has a decomposition in terms of projectors, and this will continue to hold when probing higher spin transitions. We hope to return to this question in future work.

\paragraph{Emission.}
For spontaneous emission, the computation proceeds analogously
to the absorption case. The difference is that the massless
state now appears in the final state, so that the relevant
one-point function is
\begin{align}
    \bra{k,h} F^{\mu\nu}(x) \ket{0}
    = +i e^{ik\cdot x} f_{k,h}^{*\mu\nu}.
\end{align}
Following the same steps as before, we obtain
\begin{align}
   P^\text{LO}_\text{em} = \SumInt_X |\braket{X;\gamma|S|\psi}|^2 = \frac{|g_0^\text{EM}|^2}{M_1^2}&\!\int_{\substack{\psi(p_1),\gamma^*(\omega),Y^*(k)\\\psi^*(p_1'),\gamma(\omega'),Y(k')}}(p_1 \cdot f_{k,h}^*)^\nu (p_1' \cdot f_{k'\!,h})^\mu \nnl
   \times &\!\int\!\dd^4x\,\dd^4y\,e^{-i(p_1-k)\cdot x} e^{i(p_1'-k')\cdot y} \bra{0}\tilde{O}_\mu(y) \tilde{O}^\dagger_\nu(x)\ket{0}.
\end{align}
Compared to absorption, the massless momenta enter the
exponentials with opposite signs, while the corresponding
field strengths, wavefunctions and SWSH are complex
conjugated. The corotated two-point function of the internal
operators remains unchanged.

Repeating the same change of variables as in the absorption case, the complex conjugation of the incident SWSH leads to the opposite rotational phase, $e^{-im\Omega(x^0-y^0)}$. Consequently, the shifted momentum-conservation condition becomes $p_2=p_1-k+m\Omega u_1$. Following the remaining steps of the absorption computation, we obtain
\begin{align}
    P_{\text{em,cl}}^\text{LO} (\omega_\text{cl},j=1,m,|h|=1)
    &=\frac{e^2|g_0^\text{EM}|^2}{6M_1}
    \omega_\text{cl}^3
    \rho_1\big(M_1^2-2M_1
    (\omega_\text{cl}-m\Omega)\big)\delta_j^1 .
\end{align}

\paragraph{Superradiant flux.}
Combining the absorption and emission probabilities, we obtain
the leading-order fractional change in the incident flux
\begin{align}
    \frac{\Phi_\text{out}-\Phi_\text{in}}{\Phi_\text{in}}
    &\simeq P_\text{em,cl}^\text{LO}
    - P_\text{abs,cl}^\text{LO} \\
    &= \frac{e^2|g_0^\text{EM}|^2 }{6 M_1}
    \omega_\text{cl}^3
    \bigg[
    \rho_1\big(M_1^2-2M_1(\omega_\text{cl}-m\Omega)\big)
    -\rho_1\big(M_1^2+2M_1(\omega_\text{cl}-m\Omega)\big)
    \bigg] \delta_j^1.
    \nn
\end{align}
Here, the emission probability determines the contribution from stimulated emission, as discussed in \cref{sec:ElectrostaticSuperr}. Assuming that the spectral function is increasing in the vicinity of $M_1^2$, amplification occurs whenever $(\omega_\text{cl}-m\Omega)<0$, recovering the familiar condition for rotational superradiance. Having established the main ingredients of our computation
in the electromagnetic case, we now turn to gravitational
superradiance.

%%%%%%%%%%%%%%%%%%%%%%%%%%%%%%%%%%%%%%%%%%%%%%%%%%
\subsection{Gravitational superradiance and Kerr matching}
\label{sec:LOgravSuperRad}
%%%%%%%%%%%%%%%%%%%%%%%%%%%%%%%%%%%%%%%%%%%%%%%%%%
Here we consider operators constructed from the linearized Weyl tensor $C_{\mu\nu\rho\sigma}$.
In momentum space, this is represented by
\beal
   \bra{0}C_{\mu\nu\rho\sigma}(x)\ket{k,h} &
    = \frac{\kappa}{2}e^{-ik\cdot x}\Big[
   k_\mu k_\rho \varepsilon^h_{\nu\sigma}(k)- 
   k_\nu k_\rho \varepsilon^h_{\mu\sigma}(k)-
   k_\mu k_\sigma \varepsilon^h_{\nu\rho}(k)+
   k_\nu k_\sigma \varepsilon^h_{\mu\rho}(k)
   \big] \\ &
    = \frac{\kappa}{2} e^{-ik\cdot x}
(e^{-1}f_{k,h/2})_{\mu\nu}(e^{-1}f_{k,h/2})_{\rho\sigma}
\eqqcolon e^{-ik\cdot x}(\mathcal{C}_{k,h})_{\mu\nu\rho\sigma} ,
\eeal
where in the last step we have used that 
$\varepsilon^h_{\mu\nu}(k) = \varepsilon^h_\mu(k) \varepsilon^h_\nu(k)$ and $f_{k,h}$ as defined in \cref{eq:FmunuDef}, which is already linearized given that this is a field strength of an abelian field.
This is a simple realization of the double-copy relation at the linearized level~\cite{Kawai:1985xq,Bern:2008qj,Bern:2010ue,Bern:2019prr}.

As a leading-order operator, we can start considering the double-copy version of \cref{eq:ToyModelSuperRad_Lagrangian} with the linearized Weyl tensor
\be
\label{eq:GravSuperRadLO_Lagrangian}
    \mathcal{L}_\text{int}(x) = M_1^{-2}\Big[g_0^\text{GR} \tilde{O}^\dagger_{\mu\nu}(x) C^{\mu\rho\nu\sigma}(x) \partial_\rho \partial_\sigma \tilde{\Phi}(x) + \text{h.c.}\Big] + \mathcal{L}_\text{NLO} ,
\ee
where the leading-order coupling constant may be matched to the effective couplings in the general amplitude formula~\eqref{eq:AmpsGeneral}, namely $g_{0,0,2}^{\pm 2}(w) = \kappa M_1 g_0^{\rm GR}/8 + \mathcal{O}(\hbar)$.

\paragraph{Absorption.}
Similarly to \cref{eq:EMSMatrix}, the absorption matrix element at leading order reads
\be
\label{eq:GravSMatrix}
     \bra{X} S \ket{\psi;\gamma} = 
     -i g_0^\text{GR} M_1^{-2}\!\int\!\dd^4x \int_{\psi(p_1),\gamma(\omega),Y(k)}\! e^{-i(p_1 + k) \cdot x} 
     (p_{1\rho}p_{1\sigma} \mathcal{C}_{k,h}^{\mu\rho\nu\sigma})\bra{X} \tilde{O}^\dagger_{\mu\nu}(x) \ket{0}.
\ee
The next steps follow similarly to the EM case, however now we have the contraction of $p_{1\alpha}p_{1\beta} \mathcal{C}_{k,h}^{\mu\alpha\nu\beta}$ with a two-index operator.
In particular, the combination appearing in \cref{eq:GravSMatrix} selects this electric component of the Weyl tensor with respect to the four-velocity $p_1^\mu/M_1$. The electric and magnetic components are defined covariantly as
\be
    (E^{k,h}_{p_1})_{\mu\nu} \coloneqq \frac{1}{M_1^2}\mathcal{C}_{\mu\alpha\nu\beta}\; p_1^{\alpha}  p_1^{\beta} , \qquad \quad
    (B^{k,h}_{p_1})_{\mu\nu} \coloneqq \frac{1}{2M_1^2} \epsilon_{\alpha\beta\gamma\mu} \mathcal{C}^{\alpha\beta}{}_{\delta\nu}\; p_1^{\gamma}  p_1^{\delta},
\ee
and we emphasize again that only the first term contributes in \cref{eq:GravSMatrix}.

We can now follow the same steps as in the EM case. In particular, under the change of variables performed following \cref{eq:AbsEMSuperrMaster}, the two rotation matrices acting on the electric component of the Weyl tensor cancel against those acting on the indices of the rank-two operator. Consequently, the only nontrivial rotational dependence arises from the transformation of the SWSH, leaving again the overall exponential $e^{im\Omega(x^0-y^0)}$. Performing the spacetime integrations and inserting the spectral representation of the two-point function, we obtain
\begin{align}
    P_\text{abs}^\text{LO}
    =|g_0^\text{GR}|^2&\!\int_{\substack{\psi(p_1),\gamma(\omega),Y(k)\\\psi^*(p_1'),\gamma^*(\omega'),Y^*(k')}}\!\hat\delta(p_1^0+k^0-p_1'^0-k'^0)\hat\delta^{(3)}(\bm{p}_1+\bm{k}-\bm{p}'_1-\bm{k}') \\ \times
    &\int_0^\infty\!\dd M_2^2\!\int_{p_2}\hat\delta(p_1^0+k^0-m\Omega-p_2^0)\hat\delta^{(3)}(\bm{p}_1+\bm{k}-\bm{p}_2) (E^{k'\!,h}_{p_1'})^{*\mu\nu} \rho_{\mu\nu;\rho\sigma}(p_2)(E^{k,h}_{p_1})^{\rho\sigma}. \nn
\label{eq:GRspectral}
\end{align}

Following the normalization convention adopted in \cref{eq:RhoTensor} and the spectral decomposition of symmetric traceless rank-two operators in~\cite{Karateev:2020axc}, we write the spin-2 contribution to the spectral function as~\cite{Karateev:2020axc}
\be
    \rho_{\mu\nu;\rho\sigma}(p_2)\big|_{s_2=2} = \rho_2(M_2^2) \Pi^2_{\mu\nu;\rho\sigma}(p_2) ,
\ee
where the massive spin-2 projector is given by
\be
    \Pi^2_{\mu\nu;\rho\sigma}
    = \frac{1}{2}
    \Big(
    \Pi^1_{\mu\rho}\Pi^1_{\nu\sigma}
    +\Pi^1_{\mu\sigma}\Pi^1_{\nu\rho}
    \Big)
    -\frac{1}{3}
    \Pi^1_{\mu\nu}\Pi^1_{\rho\sigma}.
\ee
Although the spectral function can receive contributions from spin-0, spin-1 and spin-2 intermediate states~\cite{Karateev:2020axc}, the former two necessarily involve contractions of the electric component of the Weyl tensor with either $\eta_{\mu\nu}$ or $p_2^\mu$. Since this tensor is traceless and, at leading order in the classical limit, transverse to $p_2^\mu$, only the spin-2 contribution survives.

Using the completeness relation for the massive spin-2 polarization tensors, we can again express the contraction of the spectral function in terms of two three-point mass-changing amplitudes
\be
    |g_0^\text{GR}|^2
    (E^{k'\!,h}_{p_1'})^{*\mu\nu}
    \rho_{\mu\nu;\rho\sigma}(p_2)
    (E^{k,h}_{p_1})^{\rho\sigma}
    \simeq
    \rho_2(M_2^2)
    \cA^{*\{b\}}(p_2,s_2=2|p_1',k',h)
    \cA_{\{b\}}(p_2,s_2=2|p_1,k,h).
\label{eq:Prob_onshellAmp_GR}
\ee
We can now perform the remaining integrations following the same steps as in \cref{eq:ClassicalAbsEMPrelim}. In particular, using the change of variables in \cref{eq:ChangeOfMomenta} and taking the classical limit, the leading-order absorption probability becomes
\be
    P_{\text{abs,cl}}^\text{LO}
    \simeq \frac{\pi}{2M_1\omega_\text{cl}}
    \rho_2\big(
    M_1^2+2M_1(\omega_\text{cl}-m\Omega)\big)
    \smash{\int_{\substack{Y(k)\\Y^*(k')}}}\!
    \cA^{*\{b\}}(p_2,s_2=2|p_\rma,k',h)
    \cA_{\{b\}}(p_2,s_2=2|p_\rma,k,h),
\label{eq:ClassicalAbsGRPrelim}
\ee
where the remaining angular integrations are evaluated at fixed frequency $\omega_\text{cl}$. As in the EM case, the remaining angular integrations can be performed by expressing the three-point mass-changing amplitudes in terms of SWSH~\cite{Aoude:2023fdm}. In the rest frame of $u_1$, using the orthogonality of the SWSH, we obtain
\begin{align}
    \int_{\substack{Y(k)\\Y^*(k')}}\!\cA^{*\{b\}}(p_2,s_2=2|p_\rma,k',h)\cA_{\{b\}}(p_2,s_2=2|p_\rma,k,h)=\frac{\kappa^2|g_0^\text{GR}|^2\omega_\text{cl}^6}{20\pi}\delta_j^2 .
\end{align}
Finally, the leading-order classical absorption
probability for $|h|=2$ reads
\begin{align}
    P_{\text{abs,cl}}^\text{LO}
    (\omega_\text{cl},j=2,m,|h|=2)
    &\simeq
    \frac{\kappa^2|g_0^\text{GR}|^2}{40M_1}
    \omega_\text{cl}^5
    \rho_2\big(
    M_1^2+2M_1(\omega_\text{cl}-m\Omega)
    \big)\delta_j^2 .
    \label{eq:ProbAbsAmpGR}
\end{align}

\paragraph{Emission.}
Similarly to the EM case, for the emission process we use the complex-conjugated matrix elements, with the complex conjugation of the SWSH leading again to the opposite rotational phase, $e^{-im\Omega(x^0-y^0)}$ while the two point function of the internal operators remains unchanged. Consequently, the shifted momentum-conservation condition becomes $p_2^0=p_1^0-k^0+m\Omega $ in the rest frame of particle 1. Following the remaining steps of the absorption computation, we obtain
\begin{align}
    P_{\rm em,cl}^\text{LO}
    (\omega_\text{cl},j,m,|h|=2)
    &=\frac{\kappa^2|g_0^\text{GR}|^2}{40 M_1}
    \omega_\text{cl}^5
    \rho_2\big(
    M_1^2-2M_1(\omega_\text{cl}-m\Omega)
    \big)\delta_j^2 .
    \label{eq:ProbEmAmpGR}
\end{align}

\paragraph{Matching to Kerr BHs.} At this point, \cref{eq:ProbAbsAmpGR} can be compared to the worldline results (\cf eq. (3.26) in~\cite{Goldberger:2020fot}, see also ~\cite{Porto:2016pyg}) or directly to the microscopic results for the leading-order probability~\cite{Page:1976df}
\be
    \frac{16}{225\pi}A_\text{H} (GM_1)^4 \omega_\text{cl}^5 \left[1+(m^2-1)\chi^2\right]\left[1+(m^2/4-1)\chi^2\right]\theta(\omega_\text{cl}-m\Omega_\text{H})(\omega_\text{cl}-m\Omega_\text{H}) ,
\ee
where the microscopic parameters are given by $A_\text{H} = 4\pi(r_+^2+\mathfrak{a}^2)$ as the area of the horizon, $\chi = \mathfrak{a}/(GM_1)$ as the Kerr BH rotation variable, $\mathfrak{a}$ as the ring radius and $\Omega_\text{H} = 4\pi \mathfrak{a}/A_H $ as the angular velocity of the horizon.

In~\cite{Aoude:2023fdm}, two of the present authors performed a matching of these two quantities in the nonspinning case, in which, taking all instances of $\mathfrak{a}\to 0$, we have obtained, for $j=|h|=2$, a dependence on the combination $\rho_2(M_1^2)|g_0^\text{GR}(\omega)|^2$, \ie the spectral function evaluated around $M_1^2$. In our case here, the spectral functions are not evaluated exactly around $M_1^2$, but they are shifted by the numerator of the superradiant factor $P_+ = (m\Omega_\text{H}-\omega_\text{cl})/4T_{\rm H}$.

In our framework it is convenient to perform the matching for the net absorption cross section
\begin{align}
   P^\text{LO}_{\rm abs,cl} -P^\text{LO}_{\rm em,cl} &= (32\pi G)|g^\text{GR}_0|^2\frac{\omega_\text{cl}^5}{40 M_1}\Big[ \rho_2\big(M_1^2+2M_1(\omega \text{cl}-m\Omega)\big)
    -\rho_2\big(M_1^2-2M_1(\omega_\text{cl}-m\Omega)\big) \Big] \nn \\ & \simeq (32\pi G)|g^\text{GR}_0|^2 \frac{\gamma\omega_\text{cl}^5}{20 M_1}(\omega_\text{cl}-m\Omega) ,
\end{align}
with $\gamma \coloneqq 2M_1\rho'_2(M_1^2)$.
Comparing this with the GR result
\begin{align}
    P^\text{LO}_\text{abs,GR} - P_\text{em,GR}^\text{LO} = \frac{16}{225\pi}A_\text{H} (GM_1)^4 \omega_\text{cl}^5 \left[1+(m^2{-}1)\chi^2\right]\left[1+(m^2/4\,{-}1)\chi^2\right] (\omega_\text{cl}-m\Omega_\text{H}). \label{eq:NetProbGR}
\end{align}

To properly do the matching within our framework, we neglect all $\O(m^2\chi^2)$ terms appearing explicitly in \cref{eq:NetProbGR}, essentially ignoring spin-dependent contributions in the quadrupolar response. We interpret them as deformations of our rotating cylinder model that can be neglected at leading order. With this convention
\be
|g_0^\text{GR}|^2\gamma_{\rm Kerr}  = \frac{2A_\text{H}G^3M_1^5}{45\pi^2}, \qquad \quad
\Omega = \Omega_\text{H}= \frac{\mathfrak{a}}{\mathfrak{a}^2+r_+^2},
\label{eq:MatchingSuperrKerr}
\ee
and we use the notation $\gamma_{\rm Kerr}$ to stress again the fact that this matching of the slope is for the Kerr BH.
Note that one could insist to absorb $\chi$-dependent factors inside the definition of the spectral function.
In this case, the matching would impose
$|g_0^\text{GR}|^2 \gamma = \frac{2A_\text{H} G^3 M_1^5}{45 \pi^2}\left[1{+}(m^2{-}1)\chi^2\right]\left[1{+}(m^2/4{-}1)\chi^2\right]$.
However, this implies that the spectral function implicitly depends both on $\chi$ and $m$, which has not been taken into account in our analysis. We leave this intriguing direction for future work.

\paragraph{Gravitational Superradiant Flux.}
Finally, combining the absorption and emission probabilities as in \cref{eq:FluxReplaced}, we obtain the leading-order relative change in the flux for $j=|h|=2$
\beal
    \frac{\Phi_\text{out}-\Phi_\text{in}}
    {\Phi_\text{in}}\bigg|_\text{LO}
    = P_\text{em}^1-P_\text{abs}^1 \bigg|_{\rm LO} &
    \simeq (32\pi G)|g_0^\text{GR}|^2
    \frac{\gamma_{\rm Kerr}\omega_\text{cl}^5}{20M_1}
    (m\Omega-\omega_\text{cl}) \\ &
    \simeq \frac{16}{225\pi}A_\text{H}(GM_1)^4
    \omega_\text{cl}^5
    (m\Omega_\text{H}-\omega_\text{cl}),
\label{eq:FluxSuperrGR}
\eeal
where in the last step we have used the matching in \cref{eq:MatchingSuperrKerr}.
We thus recover the familiar condition for rotational superradiance
\be
    0<\omega_\text{cl}<m\Omega_\text{H},
\ee
for which stimulated emission dominates over absorption, leading to an amplification of the incident gravitational wave at the expense of the rotational energy of the BH.

%%%%%%%%%%%%%%%%%%%%%%%%%%%%%%%%%%%%%%%%%%%%%%%%%%
\subsection{Higher-order contributions}
\label{sec:Higher_Order_Contributions}
%%%%%%%%%%%%%%%%%%%%%%%%%%%%%%%%%%%%%%%%%%%%%%%%%%
At leading order, we have seen that the absorption and emission probabilities are given by three-point amplitudes squared. These can be related to the cut of the four-point amplitude via the generalized optical theorem. Diagrammatically, we have~\cref{eq:Absorption_diag} for absorption and the crossed for emission\\
\be
\begin{tikzpicture}[scale=0.9, baseline={([yshift=-\the\dimexpr\fontdimen22\textfont2\relax] current bounding box.center)}]
	\usetikzlibrary{decorations.pathmorphing}
	\tikzset{snake it/.style={decorate, decoration=snake}}
	\path [draw=black, thick] (3.5,0.0) -- (5.0,0.0);
    \path [draw=black, thick] (5.0,0.05) -- (7.0,0.05);
    \path [draw=black, thick] (5.0,-0.05) -- (7.0,-0.05);
    \path [draw=black, thick] (7.0,0.00) -- (8.5,0.00);
    \path [draw=black, snake it, thick] (3.75,1.0) -- (5.0,0.0);
	\path [draw=black, snake it, thick] (7.0,0.0) -- (8.25,1.0);
    \filldraw[fill=blue!25,very thick] (5,0.0) circle (4.0pt);
    \filldraw[fill=blue!25,very thick] (7,0.0) circle (4.0pt);
    \node at (5.5,0.3) (f) {\scalebox{0.8}{$X$}};
    \node at (6.5,0.3) (f) {\scalebox{0.8}{$X$}};
    \path [draw=red, dashed, very thick] (6.0,0.25) -- (6.0,-0.25);
\end{tikzpicture}
~\sim~|g_\text{LO}(\omega)|^2 .
\label{eq:Absorption_diag}
\ee

Moving to higher orders, we will have higher-spin contributions to~\cref{eq:Prob_onshellAmp_GR}, which are higher-orders in $j$ for the probabilities. We also have the loop contributions to~\cref{eq:Absorption_diag}, which are tail effect correction to this leading-order diagram and were studied in~\cite{Saketh:2023bul}
\be
\begin{tikzpicture}[scale=0.9, baseline={([yshift=-\the\dimexpr\fontdimen22\textfont2\relax] current bounding box.center)}]
	\usetikzlibrary{decorations.pathmorphing}
	\tikzset{snake it/.style={decorate, decoration=snake}}
	\path [draw=black, thick] (3.5,0.0) -- (5.0,0.0);
    \path [draw=black, thick] (5.0,0.05) -- (7.0,0.05);
    \path [draw=black, thick] (5.0,-0.05) -- (7.0,-0.05);
    \path [draw=black, thick] (7.0,0.0) -- (8.5,0.0);
    \path [draw=black, snake it, thick] (3.75,1.0) -- (5.0,0.0);
	\path [draw=black, snake it, thick] (7.0,0.0) -- (8.25,1.0);
    \path [draw=black, snake it, thick] (4.25,+0.65) -- (4.25,0.0);
    \filldraw[fill=blue!25,very thick] (5,0.0) circle (4.0pt);
    \filldraw[fill=blue!25,very thick] (7,0.0) circle (4.0pt);
    \node at (5.5,0.3) (f) {\scalebox{0.8}{$X$}};
    \node at (6.5,0.3) (f) {\scalebox{0.8}{$X$}};
    \path [draw=red, dashed, very thick] (6.0,0.25) -- (6.0,-0.25);
\end{tikzpicture}
~+~
\begin{tikzpicture}[scale=0.9, baseline={([yshift=-\the\dimexpr\fontdimen22\textfont2\relax] current bounding box.center)}]
	\usetikzlibrary{decorations.pathmorphing}
	\tikzset{snake it/.style={decorate, decoration=snake}}
	\path [draw=black, thick] (3.5,0.0) -- (5.0,0.0);
    \path [draw=black, thick] (5.0,0.05) -- (7.0,0.05);
    \path [draw=black, thick] (5.0,-0.05) -- (7.0,-0.05);
    \path [draw=black, thick] (7.0,0.0) -- (8.5,0.0);
    \path [draw=black, snake it, thick] (3.75,1.0) -- (5.0,0.0);
	\path [draw=black, snake it, thick] (7.0,0.0) -- (8.25,1.0);
    \path [draw=black, snake it, thick] (7.8,+0.65) -- (7.8,0.0);
    \filldraw[fill=blue!25,very thick] (5,0.0) circle (4.0pt);
    \filldraw[fill=blue!25,very thick] (7,0.0) circle (4.0pt);
    \node at (5.5,0.3) (f) {\scalebox{0.8}{$X$}};
    \node at (6.5,0.3) (f) {\scalebox{0.8}{$X$}};
    \path [draw=red, dashed, very thick] (6.0,0.25) -- (6.0,-0.25);
\end{tikzpicture}
~\sim~\kappa^2|g_\text{LO}(\omega)|^2 ,
\ee
where the $\kappa^2$ comes from the three-graviton interaction and from the graviton-matter coupling.
This requires the knowledge of the three-point one-loop absorption amplitude.

Another contribution is to consider the NLO in emission, in $\ket{X_\text{rad}} \bra{X_\text{rad}}$,
namely
\be
   \ket{X_\text{rad}} \bra{X_\text{rad}} = \sum_{n=1}^\infty \frac{1}{n!}
      \sum_{h_1,\cdots,h_n} \int_{k_1,\cdots,k_n} \ket{k_1,h_1;\dots;k_n,h_n} \bra{k_1,h_1;\cdots; k_n,h_n} .
\label{eq:IdentityRadiation}
\ee
At next-to-leading order (in emissions), we have to include an extra radiation and we will obtain
\be
    P_\text{abs}^\text{NLO} = \SumInt_X \sum_h\int_k|\langle X;k^h| S | \psi;\gamma\rangle|^2= 
    \SumInt_X \sum_h\int_k\langle \psi;\gamma| S^\dagger |X;k^h\rangle \langle X;k^h| S |\psi;\gamma\rangle ,
\ee
where the relevant terms in the interaction Lagrangian will still be linear in $\varphi$ but now can be bilinear in the massless particle.Therefore, a inelastic Compton amplitude will appear in each matrix element here and we will have the cut of a one-loop amplitude
\be
\begin{tikzpicture}[scale=0.9, baseline={([yshift=-\the\dimexpr\fontdimen22\textfont2\relax] current bounding box.center)}]
	\usetikzlibrary{decorations.pathmorphing}
	\tikzset{snake it/.style={decorate, decoration=snake}}
	\path [draw=black, thick] (3.5,0.0) -- (5.0,0.0);
    \path [draw=black, thick] (5.0,0.05) -- (7.0,0.05);
    \path [draw=black, thick] (5.0,-0.05) -- (7.0,-0.05);
    \path [draw=black, thick] (7.0,0.0) -- (8.5,0.0);
    \path [draw=black, snake it, thick] (3.75,1.0) -- (5.0,0.0);
	\path [draw=black, snake it, thick] (7.0,0.0) -- (8.25,1.0);
    \path [draw=black, snake it, thick] (5.0,0.0) to [out=85, in=35] (7.0,0.0) ;
    \filldraw[fill=red!25,very thick] (5,0.0) circle (4.0pt);
    \filldraw[fill=red!25,very thick] (7,0.0) circle (4.0pt);
    \node at (5.5,-0.3) (f) {\scalebox{0.8}{$X$}};
    \node at (6.5,-0.3) (f) {\scalebox{0.8}{$X$}};
    \path [draw=red, dashed, very thick] (6.0,-0.25) -- (6.0,0.8);
\end{tikzpicture}
~\sim~\kappa^2|g_\text{LO}(\omega)|^2 ,
\ee
where we have assumed that the inelastic Compton amplitude scales as $\kappa\,g_\text{LO}(\omega)$ due to the following factorization
\be
\begin{tikzpicture}[scale=0.9, baseline={([yshift=-\the\dimexpr\fontdimen22\textfont2\relax] current bounding box.center)}]
	\usetikzlibrary{decorations.pathmorphing}
	\tikzset{snake it/.style={decorate, decoration=snake}}
	\path [draw=black, thick] (3.5,0.0) -- (5.0,0.0);
    \path [draw=black, thick] (5.0,0.05) -- (6.5,0.05);
    \path [draw=black, thick] (5.0,-0.05) -- (6.5,-0.05);
    \path [draw=black, snake it, thick] (3.75,1.0) -- (5.0,0.0);
	\path [draw=black, snake it, thick] (5.0,0.0) -- (6.25,1.0);
    \filldraw[fill=red!25,very thick] (5,0.0) circle (4.0pt);
    \node at (6.25,0.3) (f) {\scalebox{0.8}{$X$}};
    \node at (5.0,-0.35) (f) {\scalebox{0.8}{$\kappa\, g_\text{LO}(\omega)$}};
\end{tikzpicture}
\,=\,
\begin{tikzpicture}[scale=0.9, baseline={([yshift=-\the\dimexpr\fontdimen22\textfont2\relax] current bounding box.center)}]
	\usetikzlibrary{decorations.pathmorphing}
	\tikzset{snake it/.style={decorate, decoration=snake}}
	\path [draw=black, thick] (3.5,0.0) -- (5.0,0.0);
    \path [draw=black, thick] (5.0,0.0) -- (6.5,0.0);
    \path [draw=black, thick] (6.5,0.05) -- (8.0,0.05);
    \path [draw=black, thick] (6.5,-0.05) -- (8.0,-0.05);
    \path [draw=black, snake it, thick] (3.75,1.0) -- (5.0,0.0);
	\path [draw=black, snake it, thick] (6.5,0.0) -- (7.55,1.0);
    \filldraw[fill=blue!25,very thick] (6.5,0.0) circle (4.0pt);
    \node at (7.75,0.3) (f) {\scalebox{0.8}{$X$}};
    \node at (5.0,-0.35) (f) {\scalebox{0.8}{$\kappa$}};
    \node at (6.5,-0.35) (f) {\scalebox{0.8}{$g_\text{LO}(\omega)$}};
\end{tikzpicture}
\,+\,
\begin{tikzpicture}[scale=0.9, baseline={([yshift=-\the\dimexpr\fontdimen22\textfont2\relax] current bounding box.center)}]
	\usetikzlibrary{decorations.pathmorphing}
	\tikzset{snake it/.style={decorate, decoration=snake}}
	\path [draw=black, thick] (3.5,0.0) -- (5.0,0.0);
    \path [draw=black, thick] (5.0,0.05) -- (8.0,0.05);
    \path [draw=black, thick] (5.0,-0.05) -- (8.0,-0.05);
    \path [draw=black, snake it, thick] (3.75,1.0) -- (5.0,0.0);
	\path [draw=black, snake it, thick] (6.5,0.0) -- (7.55,1.0);
    \filldraw[fill=blue!25,very thick] (5,0.0) circle (4.0pt);
    \node at (7.75,0.3) (f) {\scalebox{0.8}{$X$}};
    \node at (6.5,-0.35) (f) {\scalebox{0.8}{$\kappa$}};
    \node at (5.0,-0.35) (f) {\scalebox{0.8}{$g_\text{LO}(\omega)$}};
\end{tikzpicture}
\,+\,\text{contact} .
\ee
All of these corrections deserve detailed study, and we leave it for future work.

%%%%%%%%%%%%%%%%%%%%%%%%%%%%%%%%%%%%%%%%%%%%%%%%%%
\section{KMOC formalism and scattering observables}
\label{sec:Observables}
%%%%%%%%%%%%%%%%%%%%%%%%%%%%%%%%%%%%%%%%%%%%%%%%%%

In the KMOC in-in framework~\cite{Kosower:2018adc,Maybee:2019jus,delaCruz:2020bbn,Cristofoli:2021vyo,Aoude:2021oqj,Cristofoli:2021jas}, an observable for a hermitian operator $O$ is computed evolving the $|\text{in}\rangle$ state by the $S$-matrix:
\begin{align}
\label{eq:ObservableKMOCMaster}
    \braket{\Delta O} &= \braket{\text{out}|O|\text{out}} - \braket{\text{in}|O|\text{in}} 
    = i \braket{\text{in}|OT-T^\dagger O|\text{in}} +
    \braket{\text{in}|T^\dagger O T|\text{in}} \nnl
    &= \frac{i}{2} \braket{\text{in}|[O,T+T^\dagger]|\text{in}} + \text{Re} \Big\{  \braket{\text{in}|T^\dagger [ O, T]|\text{in}}  \Big\}.
\end{align}
To get to the last line, we used the unitarity of the $S$-matrix, $T-T^\dagger =i T^\dagger T$, and the hermiticity of the operator $O$.
We use the same $\ket{\rm in}$ state as in the main text, where we model a compact object as a massive one-particle state with proper localized wavefunctions $\psi(p_1)$ and a coherent state of massless fields, described by $\ket{\gamma}$, \ie $ \ket{\rm in } = \ket{\psi;\gamma}$.
To simplify the calculation, we can further simplify the second term in the last line above.
In particular, we insert an identity in terms of coherent-state dispacement operators (see \eg \cite{Cristofoli:2021vyo}) but defined with respect to partial-wave coherent states~\cite{Aoude:2023fdm}.
In particular, the displacement operator has the following property 
\be
    \mathds{D}[\gamma'] \ket{0} \eqcolon \ket{\gamma'},  \qquad \quad
    \mathds{D}^{-1}[\gamma'] = \mathds{D}^\dagger[\gamma'] = \mathds{D}[-\gamma'],
\ee
where $\ket{\gamma'}$ is a coherent state expressed in partial waves, as was described in \cref{sec:ScattSetupEl}.
We can therefore insert the identity operation in the following order
\be
    \identity = \mathds{D}[\gamma'] \mathds{D}^\dagger[\gamma'] = \SumInt_{X, X_{\rm rad}} \mathds{D}[\gamma'] \ket{X, X_\text{rad}} \bra{X, X_{\rm rad}}\mathds{D}^\dagger[\gamma']  . \label{eq:IdentityCoherent}
\ee
We added $X$ for completeness, but the displacement acts only on the Fock space for the massless particle.
The quadratic-in-$T$ contribution of~\cref{eq:ObservableKMOCMaster} is given by
\be
    \text{Re} \Big\{ \braket{\text{in}|T^\dagger [ O, T]|\text{in}} \Big\} = \text{Re} \Big\{ \SumInt_{X, X_{\rm rad}}  \braket{{\rm \psi;\gamma}| T^\dagger|X, X_{\rm rad}; \gamma' } \braket{X, X_{\rm rad};\gamma '| [O,T] | {\rm \psi ; \gamma}} \Big\} .
\label{eq:SecondTermKMOCMaster}
\ee

At this point, it is useful to distinguish between spontaneous and stimulated emission. As discussed in \cref{sec:ScattSetupEl}, the elementary emission amplitude can be extracted by considering the emission of radiation in the absence of an incident wave. The same amplitude also governs stimulated emission in the presence of an incoming coherent state. In the displaced Fock basis, these two contributions are naturally separated by the action of the creation operator on the incident coherent state,
\begin{align}
    a^\dagger_{j,m,h}(\omega)\ket{\gamma} = \gamma^*(\omega)\ket{\gamma}+\mathds{D}[\gamma]\ket{\omega,j,m,h}. \label{eq:CoherentEmissionFactors}
\end{align}
The first term gives rise to stimulated emission and carries the same waveshape dependence as the emission contribution in \cref{eq:SmatrixSph}. The second term accounts for radiation that can be emitted independently of the presence of the incident wave. Since we are interested in the change of the observables induced by the incident radiation, we subtract the second term in \cref{eq:CoherentEmissionFactors}. At the order considered here, this amounts to retaining only $X_{\rm rad}=\emptyset$ in the displaced resolution of the identity in \cref{eq:IdentityCoherent}.

With this simplification, one can make use of \cref{eq:SmatrixExpansion} to the operators appearing in \cref{eq:SecondTermKMOCMaster} to relate the matrix elements to the usual flat space scattering amplitudes already computed in this paper. In the following we will choose specific operators related to the momentum, charge and angular momentum of the massless wave and we will compute \cref{eq:ObservableKMOCMaster} explicitly for the process considered here; a classical massless coherent state scattering off a classical massive compact object.

\subsection{Leading-order observables}

\paragraph{Impulse.} At first, we want to focus on the impulse on the massless wave. The momentum operator for its individual quanta is $\mathds{K}^\mu$, and it acts on a plane-wave state as $\mathds{K}^\mu \ket{k}= k^\mu \ket{k}$. Since we consider a massless coherent state in the partial wave basis, one can perform the action of $\mathds{K}^\mu$ on the coherent state following the same procedure that was outlined in \cref{sec:ScattSetupEl}, projecting the operators onto a plane-wave basis. Applying now \cref{eq:SmatrixExpansion,eq:SmatrixSph} --- this time for the operators appearing in \cref{eq:ObservableKMOCMaster} --- the leading order result takes the form
\begin{align}
    &\braket{\Delta K^\mu}_\text{LO}  = \frac{i}{2} \int_{\substack{\psi(p_1),\gamma(\omega),Y(k)\\\psi^*(p_1'),\gamma^*(\omega'),Y^*(k')}}  \big( k'^\mu - k^\mu \big) \braket{p_1';k' |T + T^\dagger |p_1 ; k} \\ 
    & + \text{Re} \Bigg\{ \! \SumInt_X  |\braket{\gamma | \gamma'}|^2 \!\int_{\substack{\psi(p_1),\gamma(\omega),Y(k)\\\psi^*(p_1'),\gamma^*(\omega'),Y^*(k')}} \!\!\!\big(  k'^\mu \braket{p_1' | T^\dagger | X; k } \braket{X;k'|T| p_1} - k^\mu \braket{p_1'; k' | T^\dagger | X } \braket{X|T| p_1;k}   \big)\! \Bigg\}  . \nn
\label{eq:ImpulseFormulaMaster}
\end{align}

One can identify the Compton amplitude (and its conjugate) appearing in the first line, while the second line is almost identical to the absorption and emission probabilities in \cref{eq:AbsEmProb} weighted by the momenta $k^\mu$, $k'^\mu$. In the following we will neglect the overall prefactor in the limit where the classical wave changes very little during the classical scattering, $\braket{\gamma | \gamma'} \approx 1$, as was explained in detail in \cref{sec:Absorption}. 

We can perform the remaining integrations directly at this point. For a partial-wave coherent incoming state the spatial part of $\braket{\Delta K^\mu}_\text{LO}$ will also contain some angular integrations, which can be performed given the results of \cite{Aoude:2023fdm} for the integrals over spherical harmonics. For this paper, we will focus on just the energy component in the rest frame of the incoming particle. This is simply 
\begin{align}
     &u_{1\mu} \cdot \braket{\Delta K_\text{abs}^\mu}_\text{LO}  = \braket{\Delta K_\text{abs}^0}_\text{LO}   = \frac{i}{2} \smash{\int_{\substack{\psi(p_1),\gamma(\omega),Y(k)\\\psi^*(p_1'),\gamma^*(\omega'),Y^*(k')}}}\!\!\big( \omega' - \omega \big) \braket{p_1';k' |T + T^\dagger |p_1;k} \phantom{\bigg|} \\
    &\quad  + \text{Re} \Bigg\{ \! \SumInt_X \!\int_{\substack{\psi(p_1),\gamma(\omega),Y(k)\\\psi^*(p_1'),\gamma^*(\omega'),Y^*(k')}} \!\!\!\big(  \omega' \braket{p_1' | T^\dagger | X; k } \braket{X;k'|T| p_1} - \omega \braket{p_1'; k' | T^\dagger | X } \braket{X|T| p_1;k}   \big)\! \Bigg\}  . \nn
\end{align}

One can perform the same manipulations as in \cref{sec:Absorption} in order to set $\omega ' \simeq \omega \to \omega_\text{cl}$. This sets the  first term to vanish identically without any knowledge of the Compton amplitude. The second term can be written in the classical limit as
\be
    \braket{\Delta K_\text{abs}^0}_\text{LO} = \omega_\text{cl} ( P^\text{LO}_\text{em} - P^\text{LO}_\text{abs}) .
\ee
We can see from this equation directly that in the superradiant regime, emission wins over absorption, so this quantity is positive, reflecting the fact that the wave extracts energy from the massive compact object.

Now, the change in mass of the classical massive body (which we later identify as a BH) at leading order can be easily computed in the rest frame of the incoming particle.
By momentum conservation, $\braket{\Delta p^\mu}_\text{LO} = - \braket{\Delta K^\mu}_\text{LO}$, which means that for the final momentum after the scattering we have
\be
    \braket{\Delta p^0}= \Big
    \langle \sqrt{M_{\rm f}^2 + |\Delta {\bm p}|^2} - M_1 \Big\rangle= \braket{\Delta M} + \bigg\langle \frac{|\Delta {\bm p}|^2}{2M_{\rm f}  }\bigg\rangle + \O \bigg( \bigg\langle   \frac{|\Delta {\bm p}|^4}{M_{\rm f}^3  } \bigg\rangle \bigg) \simeq \braket{\Delta M},
\ee
where we neglect higher-order terms in the recoil, since we consider low frequency scattering such that$|\braket{\Delta {\bm p}}| \sim \hbar \omega_\text{cl} \ll M_{\{1,{\rm f}\}}$. Then, the leading order results reads
\be
   \braket{\Delta M} \simeq \omega_\text{cl}  ( P^\text{LO}_\text{abs} - P^\text{LO}_\text{em}) .
\ee

\paragraph{Charge.}
Furthermore, one can straightforwardly compute the change in the charge of the massless wave, by picking $O \eqqcolon Q_{\rm rad}$, where the subscript $(\rm rad)$ denotes that this operator only measures the charge of massless states. Following exactly the same steps as the impulse case, when the incoming particle has charge $\q$ one can derive\footnote{As usual throughout this paper, we focus on charge preserving processes.
}
\be
    \braket{\Delta Q_{\rm rad}}_\text{LO} = \text{Re} \Bigg\{ \! \SumInt_X  \!\int_{\substack{\psi(p_1),\gamma(\omega),Y(k)\\\psi^*(p_1'),\gamma^*(\omega'),Y^*(k')}} \!\!\!\q \big(  \braket{p_1' | T^\dagger | X; k } \braket{X;k'|T| p_1} - \braket{p_1'; k' | T^\dagger | X } \braket{X|T| p_1;k}   \big)\! \Bigg\}.
\ee
In the classical limit, this simplifies to
\be
    \braket{\Delta Q_{\rm rad}}_{\rm LO} = \q ( P^{\rm LO}_{\rm em} - P^{\rm LO}_{\rm abs}) .
\ee

From charge conservation, we trivially get the change in the charge of the massive compact object, denoted $ \braket{\Delta Q}$ here
\be
     \braket{\Delta Q}_{\rm LO} =-\braket{\Delta Q_{\rm rad}}_{\rm LO} = \q (P_{\rm abs}  -P_{\rm em}) .
\ee

\paragraph{Angular momentum.}
Finally we move on to the angular momentum operator, taking the operator to be $J_z^{\rm rad}$, which acts on the Fock space of the massless particles.
In this case, one can follow exactly the same steps to find 
\be
    \braket{\Delta J_z^{\rm rad}}_\text{LO} = \text{Re} \Bigg\{ \! \SumInt_X  \!\int_{\substack{\psi(p_1),\gamma(\omega),Y(k)\\\psi^*(p_1'),\gamma^*(\omega'),Y^*(k')}} \!\!\! m \big(  \braket{p_1' | T^\dagger | X; k } \braket{X;k'|T| p_1} - \braket{p_1'; k' | T^\dagger | X } \braket{X|T| p_1;k}   \big)\! \Bigg\}  ,
\ee
where we have already used orthogality in the partial-wave quantum numbers to set $m'\to m$. In the classical limit
\be
     \braket{\Delta J_z^{\rm rad}} \simeq m \left[ P^\text{LO}_\text{em}(\omega_{\rm cl.}) - P^\text{LO}_\text{abs}(\omega_{\rm cl.})\right]_{j,m} .
\ee
Again, from conservation between the massless and the massive particles, \ie from angular momentum conservation along the $z$-axis during this scattering process, one gets for the angular momentum of the massive body
\be
     \braket{\Delta J_z}_{\rm LO} =-\braket{\Delta J_{z}^{\rm rad}}_{\rm LO}  = m \left[ P^\text{LO}_\text{abs}(\omega_{\rm cl.}) - P^\text{LO}_\text{em}(\omega_{\rm cl.})\right]_{j,m} .
\ee

\subsection{Consistency with Hawking's area law}

To validate our results in the classical limit, we want to check them against the area law theorem for the BHs considered in this paper. According to Hawking's area theorem (the second law of BH mechanics), the area of a BH event horizon cannot decrease in any classical process satisfying the null energy condition, under the usual global predictability assumptions~\cite{Hawking:1971tu,Hawking:1971vc,Bardeen:1973gs,1983mtbh.book.....C,Wald:1999vt}. Combining this statement with the first law of BH mechanics~\cite{Brito:2015oca}, we can check the consistency of our leading-order classical observables with the inequality~\cite{Brito:2015oca}
\begin{align}
    \frac{\kappa_{\rm H}}{8\pi G}
    \braket{\Delta A}_{\rm LO}
    &=
    \braket{\Delta M}_{\rm LO}
    - \Phi_{\rm H} \braket{\Delta Q}_{\rm LO}
    - \Omega_{\rm H} \braket{\Delta J_z}_{\rm LO}
    \geq 0 .
    \label{eq:BHThermo}
\end{align}
where $\kappa_{\rm H} = 2 \pi T_{\rm H}>0$ is the surface gravity of the (non-extremal) BH and $\Phi_{\rm H}$ is the electrostatic potential difference between the outer horizon and infinity, which was matched in~\cref{sec:RotationalSuperr} for a Reissner--Nordstr\"om BH to $\Phi_{\rm H} \to   V =  \frac{Q}{r_+}$ in our conventions. The same was done for the angular velocity of the outer horizon in the case of a Kerr BH, $\Omega_{\rm H} \to \Omega = \frac{\mathfrak{a}}{\mathfrak{a}^2 + r_+^2}$. Of course \cref{eq:BHThermo} refers to a general Kerr--Newman BH if both $\Phi_{\rm H} \neq 0$ and $\Omega_{\rm H} \neq 0$, so we will specialize this relation to the two separate cases considered in this paper, for which we have explicitly performed the matching. Substituting our leading-order results into \cref{eq:BHThermo} and plugging in the probabilities we have already computed, we get --- first for a Reissner--Nordstr\"om BH ($\Omega_\text{H}=0$, $\Phi_H=V$)
\begin{align}
    \frac{\kappa_{\rm H}}{8\pi G}
    \braket{\Delta A_{\rm RN}}_\text{LO}
    \simeq (\omega_\text{cl}-\q V)
    \big(P_{\rm abs,cl}^{\rm LO}-P_{\rm em,cl}^{\rm LO}\big)_{\rm RN}
    &= M_1|g_0|^2\gamma_{\rm RN}
    \omega_\text{cl}(\omega_\text{cl}-\q V)^2
    \nnl
    &= \frac{A_{\rm RN}}{\pi}\omega_\text{cl}
    \Big(\omega_\text{cl}-\frac{\q Q}{r_+}\Big)^2
    \geq 0 ,
\end{align}
and for a Kerr BH ($\Phi_{\rm H}=0, \Omega_\text{H} = \Omega$),
\begin{align}
    \frac{\kappa_{\rm H}}{8\pi G}
    \braket{\Delta A_{\rm Kerr}}_\text{LO}
    \simeq (\omega_\text{cl}-m\Omega)
    \big(P_{\rm abs,cl}^{\rm LO}-P_{\rm em,cl}^{\rm LO}\big)_{\rm Kerr}
    &= (32\pi G)|g_0^\text{GR}|^2
    \frac{\gamma_{\rm Kerr}\omega_\text{cl}^5}{20 M_1}
    (\omega_\text{cl}-m\Omega)^2 \\
    &\simeq \frac{16}{225\pi}
    A_{\rm H}(GM_1)^4\omega_\text{cl}^5
    (\omega_\text{cl}-m\Omega_{\rm H})^2
    \geq 0 , \nn
\end{align}
where in the last line of each expression we have used \cref{eq:MatchingSuperrRN,eq:MatchingSuperrKerr}, respectively. It is clear that in both cases we get that the area of the BH cannot decrease during the scattering process, despite the appearance of superradiant contributions in the probabilities that may force $\braket{\Delta M}_{\rm LO} < 0 $. Therefore, we verify consistency of our results with our general expectation from GR.

%%%%%%%%%%%%%%%%%%%%%%%%%%%%%%%%%%%%%%%%%%%%%%%%%%
\section{Conclusion}
\label{sec:Outro}
%%%%%%%%%%%%%%%%%%%%%%%%%%%%%%%%%%%%%%%%%%%%%%%%%%

Extracting rotational energy and angular momentum from a spinning BH is the hallmark of superradiance. This goes hand in hand with wave amplification when the \emph{superradiance condition} is satisfied. In this work, we have included this effect in the toolbox of the QFT-rooted scattering amplitude methods for gravitational waves. This was achieved by incorporating the change of frame between the lab and the corotating frame in the EFT operators of the theory. The effective consequence of such consideration is the shift in the argument of the spectral density function of the rotating compact object. Our guiding case for the rotational superradiance was the charge counterpart.

In particular and to this end, we have modeled a compact body with internal
DOFs that follow different time evolution with respect to infinity, drawing inspiration from the cavity models of \cref{app:QFTElRot}. The key ingredient in our construction is the difference
between this time evolution of the massive compact object's DOFs and that of the incident wave. In the electrostatic and rotating examples considered here, this
amounts to the inclusion of the charge operator $Q$ and the angular
momentum operator $J_z$, respectively, in the Hamiltonian of the confined
fields. This modification appears by imposing that the compact object has an electrostatic potential difference $V$ with respect to infinity, or that it has some constant angular velocity around some axis. The combinations $(\omega-\q V)$ and $(\omega-m\Omega)$ then arise
naturally in the computation of the scattering matrix elements and observables.

Importantly, in the classical limit, these shifts enter the arguments of the spectral functions of the operators mediating the transitions between massive states. The inclusive sum over the final states of the body thus allows us to express both the absorption and emission probabilities in terms of the same effective data. In particular, in the regime where the relevant spectral function admits a linear expansion about $M_1^2$, the net absorbed flux probes its first derivative rather than its value at $M_1^2$. For a positive derivative, emission dominates over absorption precisely in the superradiant regime. We have illustrated this mechanism by matching to the low frequency absorption cross section of a Reissner--Nordstr\"om and Kerr BH. In the former case, the potential $V$ is identified with the charge in the outer horizon, while for the later one, $\Omega$ matches the outer horizon's angular velocity of a rotating BH. For graviton absorption off a rotating body, comparison with the Kerr response identifies the angular velocity~$\Omega$ with that of the outer horizon and provides a matching condition for the product of the effective coupling squared and the slope of the spectral function. 

Our construction of rotational superradiance can also be motivated from the perspective of BH perturbation theory (BHPT). At linear order in the slow-rotation approximation, the Kerr metric differs from the Schwarzschild metric only through its off-diagonal $g_{t \varphi}$ component, which accounts for the dragging of inertial frames~\cite{Pani:2013pma}. Although the corresponding angular velocity entering in this component is in general position dependent, it approaches a constant value at the outer horizon, namely $\Omega_{\rm H}$. It is precisely this value that enters the combination $\omega-m\Omega_{\rm H}$ appearing in the near-horizon boundary conditions of BH perturbations. In this sense, our construction can be viewed as an effective description of this aspect of the Kerr geometry: in the point-particle approximation, we do not resolve the spatial dependence of the background geometry, but retain the relative rotation between the horizon and infinity through a constant $\Omega$ entering the Hamiltonian of the internal DOFs. The remaining information about the geometry and the dynamics responsible for absorption and emission is then encoded in the spectral functions and effective couplings of our theory, whose matching to BHPT completes the description at the order considered.

The formulation in terms of amplitudes also lends itself to the computation of classical observables in the KMOC framework~\cite{Kosower:2018adc}. In \cref{sec:Observables}, we have related the changes in the energy, charge and angular momentum of the scattered wave to the same difference of probabilities that enters the superradiant flux. By conservation of energy, charge and angular momentum, these results translate into the corresponding changes for the BH. Although the mass of a generic BH in GR may decrease in a scattering event, the change in its horizon area is nonnegative - a consequence of the second law of BH mechanics~\cite{Hawking:1971tu,Hawking:1971vc,Bardeen:1973gs,1983mtbh.book.....C,Wald:1999vt}. We have verified this expectation within our framework, assuming the BH thermodynamics relation in \cref{eq:BHThermo}. 

There are several natural extensions of the present work. One is to systematically improve the scattering amplitudes that enter the computation of the absorption and emission probabilities. As discussed in \cref{sec:Higher_Order_Contributions}, already at the next order in the gravitational coupling one should account for both the loop corrections to the mass changing three-point amplitudes and the additional radiative channels described by mass-changing Compton amplitudes. The former include the familiar tail effects~\cite{Saketh:2023bul}, whereas the latter require a more detailed understanding of the inelastic Compton amplitudes. Such amplitudes would also be useful in extending the present framework to the scattering of two massive compact bodies and in computing the corresponding contributions to the gravitational waveform.

Another interesting question is up to what extent the spectral functions of our EFT can be generalized to capture properties of the UV theory, before performing the matching. One application would be to try to generalize our procedure to naturally account for $\O(m^2 \chi^2)$ terms in the matching computation done in \cref{sec:LOgravSuperRad}. On the other hand, BMS transformations were recently understood with a soft dressing~\cite{Elkhidir:2024izo,Elkhidir:2026ahd} (this was also generalized for the Kerr case in~\cite{Menezes:2026fmj,Menezes:2026edi}). It would be interesting to understand  whether similar type of transformations/dressings could also account for the rotations and charge we have performed here to obtain superradiance.

%%%%%%%%%%%%%%%%%%%%%%%%%%%%%%%%%%%%%%%%%%%%%%%%%%
\begin{acknowledgments}
We are grateful to Asaad Elkhidir, R\'emy Larue, Donal O'Connell, Riccardo Penco, Ira Rothstein and Davide Usseglio for valuable conversations.
RA was partly supported by UK Research and Innovation (UKRI) under the UK government’s Horizon Europe Marie Sk\l{}odowska Curie funding guarantee grant [EP/Z000947/1].
RA is funded by the Deutsche Forschungsgemeinschaft (DFG, German Research Foundation) under Germany’s Excellence Strategy – EXC 2121 ``Quantum Universe'' – 390833306.
PM acknowledges financial support from National Natural Science Foundation of China (NSFC) under the Research Fund for International Young Scientists (RFIS-I) grant No. W2633022 and from the Shanghai Postdoctoral Excellence Program (No. 2025830).
PM and AO were partly supported by the Science and Technology Commission of the Shanghai Municipality via STCSM grant No. 24ZR1450600.
All scientific ideas, derivations, calculations and results were developed and derived by the authors.
AI tools were used solely to flag typos/grammar and suggest possible references, all of which were independently checked; no AI-generated prose was used except for this sentence.
\end{acknowledgments}
%%%%%%%%%%%%%%%%%%%%%%%%%%%%%%%%%%%%%%%%%%%%%%%%%%

%\newpage
\appendix
%%%%%%%%%%%%%%%%%%%%%%%%%%%%%%%%%%%%%%%%%%%%%%%%%%
\section{Spectral function and the K\"all\'en--Lehmann representation}
\label{sec:Kallen_Lehmann_rep}
%%%%%%%%%%%%%%%%%%%%%%%%%%%%%%%%%%%%%%%%%%%%%%%%%%

Let us recap the relevant assumptions of a textbook derivation of the spectral density function for scalar operators $O(x)$~\cite{Peskin:1995ev,Weinberg:1995mt}. The first assumption is that $X$ states are eigenstates of momenta, uncharged and non-rotating. A translation is then given by $O(y) = e^{i P y} O(0) e^{-i P y}$ and then $\bra{X}O(y)\ket{0} =e^{ip_X \cdot y} \bra{X}O(0)\ket{0}$, where $\ket{0}$ is the laboratory's vacuum state, so that we can write
\be
    \bra{0}O(y)O^\dagger(x)\ket{0} = \int\!\hat\dd^4p\,e^{ip\cdot (x-y)}
    \bigg\{
    \smash{\SumInt_X}
    \hat\delta^{(4)}(p-p_X)
    \bra{0}O(0) \ket{X} \bra{X}O^\dagger(0)\ket{0}
    \bigg\} ,
\ee
where we have inserted a delta-function identity $1 = \int\! \hat\dd^4p\,\hat\delta^4(p-p_X)$.
The scalar quantity within the brackets can only depend on $p^2$.
The assumption that $p^0_X \geq 0$, implies that $p^0\geq0$.
Hence one typically defines the quantity in brackets as 
\be
\label{eq:Spectral_density_def}
\SumInt_X 
    \hat\delta^{(4)}(p-p_X)
    \bra{0}O(0) \ket{X} \bra{X}O^\dagger(0)\ket{0} \eqqcolon 2\pi\theta(p^0)\rho(p^2) = \int\!\dd\mu^2 \rho(\mu^2) \theta (p^0) \hat\delta(p^2 - \mu^2) ,
\ee
which gives the celebrated K\"all\'en--Lehmann spectral representation of the two-point function
\be
   \bra{0} O(y)O^\dagger(x)\ket{0} = \int\!\hat\dd^4p \int_0^\infty\!\!\dd\mu^2\,e^{ip\cdot (x-y)} \rho(\mu^2)\theta(p^0) \hat\delta(p^2{-}\mu^2) = \int_0^\infty\!\!\dd\mu^2 \rho(\mu^2) \Delta(x{-}y;\mu^2) , \label{eq:DefSpectralOperators}
\ee
where in the last step we have used the free Wightman function $\Delta$ of a scalar field with mass~$\mu$.
In this derivation, $X$ include the possible states with non-trivial overlap with $O$ but do \emph{not} include the massive initial one (\cf \cite{Weinberg:1995mt} Chap.\! 10 for an extended discussion).
This implies that $\int\!\dd\mu^2 \rho(\mu^2)<1$. 

Of course, the same holds for the conjugate operators, \ie we define
\be
   \bra{0} O^\dagger(y)O(x)\ket{0} = \int\!\hat\dd^4p \int_0^\infty\!\dd\mu^2\,e^{ip\cdot (x-y)} \bar\rho(\mu^2)\theta(p^0) \hat\delta(p^2{-}\mu^2) = \int_0^\infty\!\!\dd\mu^2 \bar\rho(\mu^2) \Delta(x{-}y;\mu^2) ,\label{eq:DefSpectralOperatorsConjugate}
\ee
where we instead write $\bar\rho(\mu^2)$ to remind us that the spectral functions in \cref{eq:DefSpectralOperators,eq:DefSpectralOperatorsConjugate} may not be the same.
However, by the CPT theorem there exists an anti-unitary operator $\Sigma$, which acts on $O(x)$ and asymptotic states~\cite{Karateev:2019ymz} as
\beal
   \Sigma\,O(x)\,\Sigma^\dagger = O^\dagger(-x) \qquad \Rightarrow \qquad
   \bra{0} O(y)O^\dagger(x)\ket{0} &
    = \bra{0} \Sigma^\dagger \Sigma O(y) \Sigma^\dagger \Sigma O^\dagger(x) \Sigma^\dagger \Sigma \ket{0} \\ & = \bra{0} O^\dagger(-x)O(-y)\ket{0} ,
\eeal
where we have assumed that the vacuum is CPT-invariant.
For flat-space operators, this property implies that the spectral functions defined as in \cref{eq:Spectral_density_def} are equal~\cite{Weinberg:1995mt}
\be
\rho(\mu^2) = \bar\rho(\mu^2) .
\ee

%%%%%%%%%%%%%%%%%%%%%%%%%%%%%%%%%%%%%%%%%%%%%%%%%%
\section{QFT in an electrostatic background and in a rotating frame}

In this appendix we review some aspects of QFT in the situations described in \cref{sec:ElectrostaticSuperr,sec:RotationalSuperr}. In both cases, our aim is to relate the reference Hamiltonian of the internal DOFs of the body to the Hamiltonian governing their evolution as expressed in the lab frame. The two constructions parallel one another, with the charge operator in the electrostatic case replaced by the angular momentum operator in the rotational case.

\label{app:QFTElRot}

%%%%%%%%%%%%%%%%%%%%%%%%%%%%%%%%%%%%%%%%%%%%%%%%%%
\subsection{QFT with a constant electrostatic background in a cubic cavity}
%%%%%%%%%%%%%%%%%%%%%%%%%%%%%%%%%%%%%%%%%%%%%%%%%%

\label{app:QFTEl}
We begin with the simple example of a QFT in a finite enclosed system with a constant electrostatic background. We take $A^\mu(x) = (V,0,0,0)$, with $V$ approximately constant in the enclosed region, and couple it to a charged massive scalar field $\tilde{\Psi}(x)$.\footnote{The setup in this section has a few similarities with what was considered \eg in~\cite{1988AnPhy.181..261M,Balakumar:2022yvx}, although in different contexts.
} Throughout this subsection, we work in the lab coordinates and choose the electrostatic potential outside the cavity to vanish, such that $V$ measures the potential difference between the cavity and the lab. For simplicity, we imagine a cubic box at $0 \le x,y,z \le L$ and impose Dirichlet boundary conditions on the six faces defined by $x=0$, $y=0$, $z=0$, and $x=L$, $y=L$, $z=L$.\footnote{However, a choice of Neumann boundary conditions seems to not change the basic ingredients needed for the purposes of our paper namely the form of the bulk Hamiltonian, see~\cite{Manogue:1987ea} for a related discussion in the context of rotation.
}

The action describing this system is that of scalar QED in the aforementioned background:
\begin{equation}
 S = \int\!\!\dd t \int_{(0,L)^3}\!\!\dd^3x (D_\mu \tilde{\Psi})^\dagger (D^\mu \tilde{\Psi}) - M^2 \tilde{\Psi}^\dagger \tilde{\Psi}
   = \int\!\!\dd t \int_{(0,L)^3}\!\!\dd^3x \Big[ |(\partial_t + i\q V) \tilde{\Psi}|^2 - |\nabla \tilde{\Psi}|^2 - M^2 \tilde{\Psi}^\dagger \tilde{\Psi} \Big] ,
\label{eq:ActionElectrostatic} 
\end{equation}
where we consider a particle of charge $\q$. We can study the mode solutions of the Klein-Gordon equation for the field $\tilde{\Psi}$ by varying the action with respect to $\tilde{\Psi}^\dagger$:
\begin{equation}
     [ (\partial_t + i\q  V)^2 - \nabla^2 +M^2] \tilde{\Psi}(x) = 0 .
\label{eq:KleinGordonElectr}
\end{equation}
As usual, assuming plane-wave solutions in all directions $\tilde{\Psi}(x) \sim e^{- i \mathcal{E} t} e^{i p_x x} e^{i p_y y} e^{i p_z z}$ we arrive at the following condition from \cref{eq:KleinGordonElectr}
\begin{equation}
    (\mathcal{E} - \q  V)^2 = \bm{p}^2 + M^2 \implies \mathcal{E} = \pm E_p + \q  V,
\end{equation}
with $\bm{p}^2 = p_x^2 + p_y^2 + p_z^2$ and $E_p = \sqrt{\bm{p}^2 + M^2}$. The full set of solutions for the field then reads $\tilde{\Psi}(x) = (A_p e^{-i (E_p +\q  V) t} + B_p e^{i(E_p - \q  V) t}) \prod\limits_{i=x,y,z} (C_i e^{i p_i x_i} + D_i e^{- i p_i x_i})$. One can further impose the Dirichlet boundary conditions on all six faces, $\tilde{\Psi}_{x_i=0} = \tilde{\Psi}_{x_i=L}=0 $, to get
\begin{align}
    D_i &= -C_i , \quad  \text{from} \quad x_i=0 \nnl
p_i L &= n_i \pi , \quad n_i=1,2,... \quad \text{from} \quad x_i=L .
\end{align}

In total the solution takes the form
\begin{align}
    \tilde{\Psi}(x) = \sum_{{\bm n}  \in (\mathbb{Z}^+)^3} (A_{{\bm n}} e^{-i (E_{{\bm n}} +\q  V) t} + B_{{\bm n}} e^{ i (E_{{\bm n}} -\q  V) t})  \prod\limits_{i=x,y,z} \sin \big( \frac{n_i \pi x_i }{L} \big),
\end{align}
with $E_{{\bm n}} = \sqrt{M^2 + \frac{\pi^2}{L^2}(n_x^2 + n_y^2 + n_z^2) } $ and $A_{{\bm n}}$, $B_{{\bm n}}$ being the ladder operators up to normalization to be fixed.

We can use the Klein-Gordon (KG) product to then impose orthogonality for the modes of each frequency~\cite{Birrell:1982ix,Crispino:2007eb,Friis:2013eva,Balakumar:2022yvx}
\begin{align}
    (f, g)_\text{KG} = i \int_{\Sigma} \dd\Sigma \  n^\mu [ f^* D_\mu g - (D_\mu f)^* g],
\end{align}
where $\Sigma$ is a constant time spacelike hypersurface and $n^\mu$ is a future-directed unit vector orthogonal to $\Sigma$. This procedure fixes the normalization of the field (up to a phase) such that
\begin{align}
    \tilde{\Psi}(x) &= \sum_{{\bm n} \in (\mathbb{Z}^+)^3} ( a_{{\bm n}} f_{{\bm n}}^+(x) + b_{{\bm n}}^\dagger f_{{\bm n}}^-(x) )  \nnl
    &=\sum_{{\bm n} \in (\mathbb{Z}^+)^3}  \frac{2}{\sqrt{E_{{\bm n}} L^3} }( a_{{\bm n}} e^{-i (E_{{\bm n}} +\q  V) t} + b_{{\bm n}}^\dagger e^{ i (E_{{\bm n}} -\q  V) t}) \prod\limits_{i=x,y,z} \sin \big( \frac{n_i \pi x_i }{L} \big), \label{eq:scalarfieldElExpansion}
\end{align}
and $a_{{\bm n}}$ ($b_{{\bm n}}^\dagger$) are identified as the annihilation (creation) operators for the particle (anti-particle). With this choice, the positive and negative KG-norm mode solutions, $f_{{\bm n}}^+$ and $f_{{\bm n}}^-$ respectively, obey
\begin{align}
    &(f_{{\bm n}}^+ , f_{\bm{k}}^+) = \delta_{{\bm n}, \bm{k}}, & & (f_{{\bm n}}^- , f_{\bm{k}}^-) = -\delta_{{\bm n}, \bm{k}}, & (f_{{\bm n}}^+ , f_{\bm{k}}^-) = (f_{{\bm n}}^- , f_{\bm{k}}^+) =0 , 
\end{align}
with $\delta_{{\bm n}, \bm{k}} = \delta_{n_x,k_x}\delta_{n_y,k_y}\delta_{n_z,k_z} $. From \cref{eq:scalarfieldElExpansion}, after imposing the canonical equal-time commutation relations, one can read off $\tilde{\Psi}^\dagger(x)$ and the commutation relations for the ladder operators, which are, as expected
\begin{align}
&[a_{{\bm n}},a_{\bm{k}}^\dagger] = \delta_{{\bm n}, \bm{k}},& & [b_{{\bm n}},b_{\bm{k}}^\dagger] = \delta_{{\bm n}, \bm{k}}, & [a_{{\bm n}},b_{\bm{k}}] = [a^\dagger_{\bm n},b_{\bm{k}}^\dagger] =0.
\end{align}

The conjugate momenta to the scalar fields can also be easily computed to be
\be
\pi_{\tilde{\Psi}} = \frac{\partial \mathcal{L}}{\partial (\partial_t \tilde{\Psi})} = (D_t \tilde{\Psi})^\dagger ,  \qquad \quad
\pi_{\tilde{\Psi}^\dagger} = \frac{\partial \mathcal{L}}{\partial (\partial_t \tilde{\Psi}^\dagger)} = D_t \tilde{\Psi} .
\ee
We also note that the Lagrangian in \cref{eq:ActionElectrostatic} has a \emph{global} $U(1)$ symmetry (under which $\tilde{\Psi} \to e^{-i\q \alpha} \tilde{\Psi}$) and by Noether's theorem this leads to a conserved current and charge. The Noether current is
\be
    j^\mu = i\q  [ \tilde{\Psi}^\dagger D^\mu \tilde{\Psi} -  (D^\mu \tilde{\Psi} )^\dagger \tilde{\Psi}  ] ,
\ee
and it is conserved on support of the EOM for the scalar field, $\partial_\mu j^\mu = 0|_\text{EOM}$. The associated conserved charge reads
\be
    Q = \int\!\dd^3x j^0  =  \q\!\sum_{{\bm n} \in (\mathbb{Z}^+)^3}\![ a_{\bm n}^\dagger a_{\bm n} - b_{{\bm n}} b_{\bm n}^\dagger ] .
\ee
Applying \emph{normal ordering} in this expression we get
\begin{align}
     :\!Q\!:\;\; = \;\; \int\!\dd^3x :\! j^0\!: \;\;  =  \q  \sum_{{\bm n} \in (\mathbb{Z}^+)^3} \left( a_{\bm n}^\dagger a_{\bm n} - b_{\bm n}^\dagger b_{{\bm n}} \right),  \qquad\text{such that}\qquad 
     [:\!Q\!:,\tilde{\Psi}(x)] =  -\q  \tilde{\Psi}(x). \label{eq:CommutatorChargeField}
\end{align}.
This is the well-known \emph{charge operator} that measures the charge of a given state~\cite{Srednicki:2007qs}.

We are now in a position to discuss the Hamiltonian. This is given by
\begin{align}
    H = \int_{V} \dd^3 x ( \pi_{\tilde{\Psi}} \dot{\tilde{\Psi}}  + \pi_{\tilde{\Psi}^\dagger} \dot{\tilde{\Psi}}^\dagger  - \mathcal{L} ) . 
\end{align}

After some manipulations we can arrive at the following
\begin{align}
    H = \int\!\dd^3 x \Big[ |D_t \tilde{\Psi}|^2 + |\nabla \tilde{\Psi}|^2 + M^2 \tilde{\Psi}^\dagger \tilde{\Psi}  \Big] + V Q, \label{eq:HamiltonianElectrostaticFields}
\end{align}
where we used the fact that $V$ is constant in the box to take it out of the integral. We can further rewrite the Hamiltonian in terms of creation and annihilation operators
\begin{align}
    H =  \sum_{{\bm n}  \in (\mathbb{Z}^+)^3} \Big\{ E_{\bm n} [ a^\dagger_{{\bm n}}  a_{{\bm n}} + b_{{\bm n}} b^\dagger_{{\bm n}}  ] + \q  V [ a_{\bm n}^\dagger a_{\bm n} - b_{{\bm n}} b_{\bm n}^\dagger ]  \Big\} , 
\end{align}
or, after normal ordering
\begin{align}
        :\!H\!:  \;\;=  \sum_{{\bm n}  \in (\mathbb{Z}^+)^3} \Big\{ E_{\bm n} [ a^\dagger_{{\bm n}}  a_{{\bm n}} +  b^\dagger_{{\bm n}} b_{{\bm n}} ] + \q  V [ a_{\bm n}^\dagger a_{\bm n} - b_{\bm n}^\dagger b_{{\bm n}}  ]  \Big\} .
\end{align}

The first term in this expression is the reference Hamiltonian $H_0$ of the confined DOFs in the absence of the electrostatic background. The second term accounts for the shift in their energies with respect to the electrostatic reference of the lab. Thus, their time evolution in the chosen gauge is not just the free-time evolution, but it is generated by an effective Hamiltonian$:\!\hat{H}_V\!: = :\!\hat{H}_0\!: + V : \!\hat{Q}\!:$, instead\footnote{We denote $\hat{H}$ here instead of $H$ to emphasize the operator nature of this object. However, for the purposes of this appendix we will freely go back and forth between these two notations.}. In the following we stop using the notation $:\!O\!:$ for normal ordered operators and we assume that we work only with them.

In operator language, for the scalar field in the Heisenberg picture we will have\footnote{In this modified notation $\Psi_V(x) \coloneqq \tilde{\Psi}(x)$ is the field defined in the gauge we have been discussing up until now, with $A_0 =  V \neq 0$. $\Psi_0(x)$ is the field with the electrostatic potential fully removed $A_\mu(x) = 0$, as will be also clear in the later discussion. }
\begin{align}
    \tilde{\Psi}(x) = e^{iV Q x^0 } \Psi_0(x) e^{-iV Q x^0 }.\label{eq:ScalarFieldElTransf}
\end{align}

 The fields $\tilde{\Psi}(x)$ and $\Psi_0(x)$ agree at $t=0$, with $[H_0,Q]=0$. To justify \cref{eq:ScalarFieldElTransf} we explicitly calculate that expression
\begin{align}
    \tilde{\Psi}(x) =  \Psi_0(x) + i V x^0 [Q, \Psi_0]  + \frac{(i V x^0)^2}{2} [Q,[Q,\Psi_0]] + ... . 
\end{align}

Using \cref{eq:CommutatorChargeField} for the field $\Psi_0$ we calculate the $n$-commutator $[Q,[Q,... [Q,\Psi_0]]] = (-\q) ^n \Psi_0$ 
and using the Campbell identity as a special case of the Baker–Campbell–Hausdorff formula, we obtain
\begin{align}
    \tilde{\Psi}(x) = \sum_{n=0}^\infty \frac{(-i\q  V x^0)^n}{n!} \Psi_0(x) = e^{-i\q  V x^0} \Psi_0(x)  . 
\end{align}

The phase transformation above can be understood as the matter-field part of a local $U(1)$ gauge transformation $e^{-i\q  \Lambda(x) }$ of scalar QED . Under this particular transformation with $\Lambda(x) =  V x^0 $, the gauge field is shifted by $A_\mu(x) \to A_\mu(x) + \partial_\mu \Lambda(x)$.
Thus we see that the constant electrostatic potential we have considered $A^\mu(x) = (V, 0,0,0)$ is nothing but a different choice of gauge inside the cavity.\footnote{This makes it clear that this constant background in isolation has no physical effect on gauge-invariant quantities, since it is pure gauge ($F_{\mu\nu} = 0$). However, if the cavity exchanges charge with an external system a physical voltage difference $\Delta V \neq 0$ can affect the coupled dynamics. Setting the potential to zero inside the cavity does not eliminate this bias, since the external background and the interaction must also be transformed consistently.
}
This also justifies the notation for $\Psi_0(x)$, as the free scalar field in the absence of any electrostatic potential, $A_\mu(x) =0$.

To further confirm our interpretation we can also compute what happens to ordinary derivatives acting on the free field $\Psi_0(x)$ under this transformation
\begin{align}
    e^{iV Q x^0 } \partial_\mu \Psi_0(x) e^{-iV Q x^0 } &= \partial_\mu \tilde{\Psi}(x) - (\partial_\mu e^{i V Qx^0} ) \Psi_0(x) e^{-i V Q x^0}  -  e^{i V Q x^0}  \Psi_0(x) (\partial_\mu e^{-i V Qx^0} ) \\
    &= \partial_\mu \tilde{\Psi}(x)- i V \delta_\mu^0  e^{i V Q x^0}  [Q,\Psi_0(x)]  e^{-i V Q x^0} = (\partial_\mu + i\q  V \delta_\mu^0 ) \tilde{\Psi}(x) = D_\mu \tilde{\Psi}(x), \nn
\end{align}
Therefore, the transformed ordinary derivative of the free field
equals the covariant derivative of the transformed field
in the gauge $A_\mu=V \delta_\mu^0 \neq 0 $, as expected.

We can summarize our findings as follows: let $O_S(\mathbf x)$ be an operator with no explicit time dependence. We denote its Heisenberg evolutions under $H_0$ and $H_V=H_0+V Q$ by $O_0(x)$ and $O_V(x)$, respectively, identifying their initial values at $x^0=0$. Since charge conservation implies $[H_0,Q]=0$, we obtain
\beal
 \tilde{O}(x)
&=e^{i(H_0+V Q)x^0}O_S( \mathbf x)e^{-i(H_0+V Q)x^0}\\
&=e^{iV Qx^0}
\left[e^{iH_0x^0}O_S(\mathbf x)e^{-iH_0x^0}\right]
e^{-iV Qx^0}\\
&=e^{iV Qx^0}O_0(x)e^{-iV Qx^0},
\label{eq:OpElTransf}
\eeal
and the generators are always understood in normal-ordered form. In particular, taking $O_0=\Psi_0$ gives the relation between the field at vanishing potential and the field $\tilde\Psi$ in the electrostatic background. Because the conjugating unitary depends explicitly on time, derivatives of the transformed operators must be evaluated using the product rule; they are not obtained by simply conjugating the derivatives of $O_0$. Higher-spin operators follow a similar analysis, which leads eventually to the same form for the Hamiltonian, $H = H_0 + V Q$.

In the main text we denote all operators as $O_{V}(x) \eqqcolon \tilde{O}(x)$ and $O_0(x) \eqqcolon O(x)$.

%%%%%%%%%%%%%%%%%%%%%%%%%%%%%%%%%%%%%%%%%%%%%%%%%%
\subsection{QFT in a rotating frame in a cylindrical cavity}
\label{app:QFTRot}
%%%%%%%%%%%%%%%%%%%%%%%%%%%%%%%%%%%%%%%%%%%%%%%%%%
We are now ready to discuss the case of Minkowski spacetime in rotating coordinates. Specifically, we investigate how an observer in a lab frame describes the time evolution of the fields confined to a rotating cylinder. The logic follows straightforwardly from the previous example so we can skip most of the steps in the derivation of the Hamiltonian. We enclose our QFT inside a system that respects the axial symmetry around the axis of rotation, say $z$, as is a cylinder of radius $L$. We assume that the cylinder is infinite along the $z$-direction for simplicity. Using cylindrical coordinates $x= r \cos \varphi$, $y= r \sin \varphi$ we can start with the Minkowski metric
\be
    \dd s^2 = \dd t^2 - \dd r^2 - \dd z^2 - r^2 \dd\varphi^2,
\ee
and adapt rotating coordinates to describe the fields inside our enclosed system by performing the transformation $\varphi \to \varphi - \Omega t$, such that $L<\frac{1}{\Omega}$, assuming $\Omega>0$ for the angular velocity of the cylinder. Then, the metric reads
\be
    \dd s^2 = (1 - \Omega^2 r^2) \dd t^2 - \dd r^2 - \dd z^2 + 2 \Omega r^2 \dd t \dd\varphi - r^2 \dd\varphi^2.
\ee

The consequences of such a transformation have been extensively studied in the past~\cite{Denardo:1978dj,Letaw:1979wy,Letaw:1980ik,Vilenkin:1980zv,Iyer:1982ah,Manogue:1987ea,Davies:1996ks,Duffy:2002ss}, although the implications of rotating non-inertial frames at the classical level were known even before that~\cite{LandauLifshitzMechanics}. Explicitly the metric reads
\begin{align}
g_{\mu\nu} = \begin{pmatrix}
1- \Omega^2 r^2 & 0 & 0 & \Omega r^2 \\
0 & -1 & 0 & 0 \\
0 & 0 & -1 & 0 \\
\Omega r^2 & 0 & 0 & -r^2 
\end{pmatrix} , & & g^{\mu\nu} = \begin{pmatrix}
1 & 0 & 0 & \Omega \\
0 & -1 & 0 & 0 \\
0 & 0 & -1 & 0 \\
\Omega  & 0 & 0 & \frac{\Omega^2 r^2- 1}{r^2}
\end{pmatrix} \label{eq:MetricRotating}
\end{align}

This is an effective metric in the \emph{lab coordinates}, which allows us to describe fields inside the cylinder. Since the metric is independent of $t$ and $\varphi$, the vector fields $\partial_t$ and $\partial_\varphi$ are Killing vectors. However, the Killing vector $\partial_t$, which generates time translations at fixed rotating spatial coordinates, has norm
\be
    \sqrt{g_{\mu\nu} (\partial_t)^\mu (\partial_t)^\nu} = \sqrt{1-\Omega^2r^2} .
\ee

Thus, $\partial_t$ ceases to be timelike for distances larger than a critical radius $R=\frac{1}{\Omega}$. We call this the ``light cylinder'' boundary. This is a consequence of the fact that no physical observer can remain at fixed rotating spatial coordinates with $r_\text{o}>R$, since that would imply that their trajectory is a circular motion with velocity larger than the speed of light, $\Omega r_\text{o} >1$, relative to the inertial frame. By contrast, inertial Minkowski time translations are generated by the Killing vector $N = \partial_t + \Omega \partial_\varphi$ which is timelike everywhere in these coordinates, $N^2 = 1$.

We now consider a real scalar field of mass $M$ inside the rotating cylinder and expressed in the lab coordinates. We denote such field by $\phi_\Omega(x) \eqqcolon \tilde{\phi}(x)$.
Its action is
\begin{align}
    S= \int\! \dd^4x \sqrt{-g} \frac{1}{2}[ g^{\mu\nu} \partial_\mu \tilde\phi\partial_\nu \tilde\phi- M^2 \tilde{\phi}^2] ,
\end{align}
which, after replacing the metric explicitly becomes
\begin{align}
    S = \int\!\dd t\int_V\!\dd z \dd\varphi \dd r \ \frac{r}{2}
    \Big[
        \bigl((\partial_t+\Omega\partial_\varphi)\tilde{\phi}\bigr)^2
        -(\nabla \tilde{\phi})^2-M^2\tilde{\phi}^2  \Big] = \int\!\dd t\int_V\!\dd z \dd\varphi \dd r \ \frac{r}{2}
    \Big[
        (D_\mu \tilde{\phi})^2 -M^2\tilde{\phi}^2  \Big] , \label{eq:ActionScalarRotExplicit}
\end{align}
where the contractions in the last step are implicitly done with respect to the flat Minkowski metric $\eta_{\mu\nu}  $ and we have defined a ``covariant derivative'' as $D_\mu = (\partial_t+\Omega\partial_\varphi, \nabla) $ in analogy with the electromagnetic example we examined in \cref{app:QFTEl}. The associated KG equation reads
\begin{align}
    \Big[ (\partial_t+ \Omega \partial_\varphi)^2 - \partial_r^2- \frac{1}{r}\partial_r -\frac{1}{r^2}\partial_\varphi^2 - \partial_z^2 + M^2 \Big] \tilde{\phi}(x) =0 . 
\end{align}

Assuming solutions of the form $\tilde\phi\sim e^{- i \mathcal{E}t} e^{ikz} e^{i m \varphi}  R(r)$ (and imposing regularity at $r=0$) we can solve the above equation and, in cylindrical coordinates, the solutions are
\begin{align}
    \tilde{\phi}(x) =\SumInt_{\bm{p}} (A_{\bm{p}} e^{-i (E+m\Omega)t}  e^{ikz} e^{i m \varphi} J_{|m|}(qr) +  A^\dagger_{\bm{p}} e^{i (E+m\Omega)t} e^{-ikz} e^{-i m \varphi}  J_{|m|}(qr)),
\end{align}
where $E^2 = k^2 + q^2 +M^2$, $k\in\mathbb{R}$, $q\in\mathbb{R^+}$, $m \in \mathbb{Z}$ and $J_{|m|} (qr)$ are the Bessel functions of the first kind.
Similarly to before, we impose Dirichlet boundary conditions again at $r=L$ to get
\begin{align}
    J_{|m|} (qL) = 0 \implies qL = x_{m,n}, \label{eq:DirichletBesselCond}
\end{align}
where $x_{m,n}$ is the $n$-th positive root of the Bessel function of the first kind and of order $|m|$, with $n \in \mathbb{Z}^+$. These Bessel functions also obey the following orthogonality property
\begin{align}
    \int_0^L \dd r \ r J_{|m|}\big( \frac{x_{m,n} r }{ L} \big) J_{|m|}\big( \frac{x_{m,n'} r }{ L} \big)  = \frac{L^2}{2} J^2_{|m|+1}( x_{m,n}  ) \delta_{n,n'}.
\end{align}

Notice that \cref{eq:DirichletBesselCond} implies that~\cite{Manogue:1987ea}
\begin{align}
    E^2 = M^2 + k^2 + \frac{x_{m,n}^2}{L^2} \geq \frac{x_{m,n}^2}{L^2}  >\frac{m^2}{L^2} \geq m^2 \Omega^2 ,
\end{align}
where we used the fact that the roots of the Bessel functions obey $x_{m,n} >|m|$ and that $L<\Omega^{-1}$, while the dependence of the energy on $\{k,m,n\}$ will be implicit in this section. Thus, the shift in the energy for this system does not allow positive frequency modes to become negative frequency ones and vice versa. In the rest of the section we will assume that $E = + \sqrt{M^2 + k^2 + \frac{x_{m,n}^2}{L^2}}$ and the negative frequency solutions will be represented by complex conjugation of the mode solution. With this convention we have that $E > |m \Omega|$.

To fix the normalization, we use again the KG product for mode solutions of different frequencies as generally defined in curved spacetime~\cite{Birrell:1982ix}
\begin{align}
    (f, g)_\text{KG} = i \int_{\Sigma} \dd\Sigma \  n^\mu [ f^* \partial_\mu g - (\partial_\mu f)^* g] = i \int_{r \leq L} \dd\varphi \dd z \dd r r [f^* ( \partial_t + \Omega \partial _\varphi) g -  [( \partial_t + \Omega \partial _\varphi) f^*] g ],
\end{align}
since $n_\mu = (g^{00})^{-1/2} (1, \bm{0})$ by definition. The normalized field is written as
\begin{align}
    &\tilde{\phi}(x) = \sum_{m\in \mathbb{Z}}\sum_{n\in \mathbb{Z}^+} \int\!\dd k   [ a_{kmn} f_{kmn}(x) + a_{kmn}^\dagger f^*_{kmn}(x)  ]  \nnl
    &= \sum_{m\in \mathbb{Z}}\sum_{n\in \mathbb{Z}^+} \int\!\hat\dd k  \frac{[ a_{kmn} e^{-i (E+m\Omega)t} e^{ikz} e^{i m \varphi} J_{|m|}(qr) +  a^\dagger_{kmn} e^{i (E+m\Omega)t} e^{-ikz} e^{-i m \varphi}  J_{|m|}(qr)]}{ |J_{|m|+1} (x_{m,n})| L \sqrt{E}}
    , \label{eq:phiRotExpl}
\end{align}
with the mode functions obeying
\begin{align}
    &(f_{kmn} , f_{k',m',n'}) = \delta(k{-}k') \delta_{m,m'} \delta_{n,n'} & & (f_{kmn},f^*_{k',m',n'}) = 0 , & (f^*_{kmn},f^*_{k',m',n'}) =- \delta(k{-}k') \delta_{m,m'} \delta_{n,n'} ,
\end{align}
and $a^\dagger_{kmn}$ and $a_{kmn}$ are the creation and annihilation operators, respectively. Their commutators are as expected
\begin{align}
&[a_{kmn},a^\dagger_{k'm'n'}] = \delta(k-k') \delta_{m,m'} \delta_{n,n'},& & [a_{kmn},a_{k'm'n'}] = [a^\dagger_{kmn},a^\dagger_{k'm'n'}] =0.
\end{align}
after imposing the usual equal-time field algebra for the field defined in \cref{eq:phiRotExpl}. The conjugate momentum to $\tilde{\phi}$ is
\begin{align}
    \pi_{\tilde{\phi}} = (\partial_t + \Omega \partial_\varphi) \tilde\phi. \label{eq:ConjugateMomentumRot}
\end{align}

With this one can easily compute the Hamiltonian defined by 
\begin{align}
    H_\text{rot} = \int_{V} \dd^3x \sqrt{-g} ( \pi_{\tilde{\phi}} \dot{\tilde{\phi}}     - \mathcal{L} ) = \int_0^{2\pi} \dd\varphi \int_0^L r \ \dd r \int_{-\infty}^\infty \frac{\dd z}{2}  \Big[  (\partial_t \tilde{\phi})^2 + (\nabla \tilde{\phi})^2 + M^2 \tilde{\phi}^2 - \Omega^2 (\partial_\varphi \tilde{\phi})^2 \Big] . 
\end{align}

Inserting the expansion of the field in \cref{eq:phiRotExpl} and using the orthogonality properties of the mode functions along with the Bessel equation one arrives - after some computation - at
\begin{align}
     H_\text{rot} = \sum_{m\in \mathbb{Z}}\sum_{n\in \mathbb{Z}^+} 
\int\!\dd k  \frac{(E + m \Omega)}{2} ( a_{kmn}  a^\dagger _{kmn} + a^\dagger _{kmn}  a _{kmn} ),
\end{align}
or
\begin{align}
    :\!H_\text{rot}\!: \;\;= \sum_{m\in \mathbb{Z}}\sum_{n\in \mathbb{Z}^+} 
\int\!\dd k  (E + m \Omega)a^\dagger _{kmn}  a _{kmn} ,
\end{align}
after normal ordering. We can see that the energy associated with each mode is shifted by an amount of $+ m \Omega$, while $E + m \Omega >0 $ as we have shown before. 

We can also further interpret the additional term that is generated from the rotation. In standard unbounded QFT, global Lorentz invariance implies a globally conserved current given by~\cite{Srednicki:2007qs,Weinberg:1995mt}
\begin{align}
    M^{\mu \nu \rho} = x^\nu T^{\mu \rho}(x) -  x^\rho T^{\mu\nu}(x), \label{eq:LorentzCurrent}
\end{align}
where $T^{\mu\nu}(x)$ is the stress-energy tensor of the field in our Lagrangian. The conserved charges associated with this transformation are the generators of the Lorentz group
\begin{align}
    M^{\nu \rho} = \int\!\dd^3 x M^{0 \nu \rho}(x) . \label{eq:LorentzGenerators}
\end{align}

Of course, our cylindrical cavity does not preserve the full Lorentz symmetry, but it does preserve the currents associated with axial symmetry around the $z$-axis and this is what we will focus on now.
Given \cref{eq:LorentzGenerators}, one can define the three-dimensional angular momentum operator as follows
\begin{align}
    J_i \coloneqq \frac{1}{2} \varepsilon_{ijk} M^{jk} = \frac{1}{2} \int\!\dd^3 x \ \varepsilon_{ijk} [ x^j T^{0k} - x^k T^{0j}] .
\end{align}

Focusing on the $z$-component (which is the generator of the symmetry under rotations around the $z$-axis), one can rewrite it in rotating cylindrical coordinates as
\be
    J_z = \int\!\dd^3 x  [ x T^{0y} - y T^{0x}]  = \int_0^{2\pi} \dd\varphi \int_{-\infty}^\infty \dd z \int_0^L   \dd r \   r^3 (T^{0 \varphi}-\Omega T^{00} ) . 
\ee
The stress-energy tensor of a scalar fields in rotating cylindrical coordinates is
\be
    T^{\mu\nu} = \partial^\mu \tilde{\phi}\,\partial^\nu \tilde\phi- g^{\mu\nu} \mathcal{L}, 
\ee
where the metric is defined in \cref{eq:MetricRotating}.
Using the definition of the conjugate momentum in \cref{eq:ConjugateMomentumRot}, we can rewrite this
\begin{align}
    J_z &=  \int_0^{2\pi} \dd\varphi \int_{-\infty}^\infty \dd z\ \int_0^L   \dd r \   r^3 \Big[ - \Omega \pi_{\tilde{\phi}}^2+ \Omega \mathcal{L}+  \pi_{\tilde{\phi}} ( \Omega \pi_{\tilde{\phi}} - \frac{1}{r^2} \partial_\varphi \tilde{\phi}) - \Omega \mathcal{L} \Big]  \nnl
    &= - \int_0^{2\pi} \dd\varphi \int_{-\infty}^\infty \dd z\ \int_0^L   \dd r \   r \ \pi_{\tilde{\phi}}  \partial_\varphi \tilde\phi.
\end{align}

This expression can also be written in terms of the ladder operators
\begin{align}
    J_z = \sum_{m\in \mathbb{Z}}\sum_{n\in \mathbb{Z}^+} 
\int\!\dd k \frac{m}{2} \big( a_{kmn}  a^\dagger _{kmn} + a^\dagger _{kmn}  a _{kmn} \big)
\qquad \Rightarrow \qquad
    :\!J_z\!: \;\;= \sum_{m\in \mathbb{Z}}\sum_{n\in \mathbb{Z}^+} 
\int\!\dd k  \ m  \ a^\dagger_{kmn}  a _{kmn}  ,
\end{align}
after normal ordering. The final Hamiltonian, in operator notation, can be rewritten as
\begin{align}
    :\!\hat{H}_\text{rot}\!:\;\; =\;\; :\!\hat{H}_0\!: + \Omega :\!\hat{J}_z\!:.
\end{align}

We can examine how the field transforms given this Hamiltonian. Assuming again that all operator are normal-ordered, we define the fields in the Heisenberg picture where the free Hamiltonian is already absorbed in their definition
\be
   \tilde{\phi}(x) \coloneqq \phi_0( \tilde{x}) = e^{i \Omega J_z x^0} \phi_0(x) e^{-i \Omega J_z x^0}
    = \phi_0(x) + i \Omega x^0 [J_z, \phi_0]  + \frac{(i \Omega x^0)^2}{2} [J_z,[J_z,\phi_0]] + \dots ,
\label{eq:ScalarRotTransf}
\ee
where $\phi_0(x)$ is the reference field describing
the internal DOFs in the absence of the rotational
shift in the Hamiltonian. The fields $\tilde{\phi}(x)$ and $\phi_0(x)$ agree at $x^0=0$, with $[H_0,J_z]=0$.

The $n$-nested commutator can be easily computed given the results of this appendix:
\be
    \underbrace{[J_z,[J_z,\dots,[J_z,\phi_0]]]}_{n \text{commutators}} = i^n \partial_\varphi^n \phi_0 . 
\ee
Thus the Campbell identity gives
\be
     \tilde{\phi}(x)  = \sum_{n=0}^\infty \frac{ (-\Omega x^0)^n }{n!} \partial_\varphi^n \phi_0(x) = \phi_0 (x^0, r, z, \varphi - \Omega x^0 ).
\label{eq:ScalarRotTransform}
\ee
Therefore, we see how the field transformation in
\cref{eq:ScalarRotTransf} generates the coordinate transformation to go from corotating to lab coordinates. 

As an additional crosscheck, we also examine the transformation of the derivative, just as we did in \cref{app:QFTEl}
\begin{align}
    e^{i \Omega J_z x^0}  \partial_\mu \phi_0(x)  e^{-i \Omega J_z x^0} = \partial_\mu \tilde{\phi}(x) - i \Omega \delta_\mu^0 e^{i \Omega J_z x^0} [J_z, \phi_0 ]e^{-i \Omega J_z x^0} = D_\mu \tilde{\phi}(x),
\end{align}
reproducing the ``covariant derivative'' that we defined for the action for $\tilde{\phi}(x)$, see \cref{eq:ActionScalarRotExplicit}.

The corresponding operator transformation follows by the same reasoning as in the electrostatic case. For the axially symmetric cavity, $[H_0,J_z]=0$, and the rotating-frame Hamiltonian is $H_\text{rot}=H_0+\Omega J_z$. Replacing $V Q \to  \Omega J_z$ in \cref{eq:OpElTransf} therefore gives
\be
   \tilde{O}(x) = e^{i\Omega J_z x^0} O_0(x) e^{-i\Omega J_z x^0} ,
\label{eq:ScalarOpRotTransf}
\ee
where the two operators represent evolutions of the same initial operator under $H_\text{rot}$ and $H_0$, respectively.
Taking $O_0=\phi_0$ yields the transformation of the scalar field, whose explicit interpretation as a shift of the angular coordinate was just derived.

The transformation in
\cref{eq:ScalarOpRotTransf} extends to fields with spin.
Provided the theory and its boundary conditions admit
conserved generators $H_0$ and $J_z$, with $[H_0,J_z]=0$,
the rotating-frame Hamiltonian remains
$H_\text{rot}=H_0+\Omega J_z$, where $J_z$ is now the total
angular momentum, including the intrinsic-spin contribution.
For corresponding Heisenberg operators evolved from the
same initial operator, this gives
\begin{align}
    \tilde{O}_A(x)
    =e^{i\Omega J_zx^0}O_{0,A}(x)e^{-i\Omega J_zx^0},
\label{eq:SpinOperatorRotTransf}
\end{align}
where $A$ collectively denotes the field components.
Unlike the scalar case, the action of this transformation
includes both the change of spacetime argument and the
transformation of components in the appropriate tensor
or spinor representation. These component transformations
are generated by the total $J_z$ appearing in
\cref{eq:SpinOperatorRotTransf}, through the commutation relations $[J_z, O_A(x)]$. For nonscalar fields, the transformation acts both on the spacetime argument and on the field components through the appropriate tensor or spinor representation; \cref{eq:SpinOperatorRotTransf} uses the total angular momentum and therefore already includes this intrinsic-spin action. Furthermore, to express the total angular momentum through a current
of the form \cref{eq:LorentzCurrent}, one may use the
Belinfante stress-energy tensor~~\cite{BELINFANTE1939887,BELINFANTE1940449,Weinberg:1995mt,Leader:2013jra,Blaschke:2016ohs}. Its integrated angular-momentum
charge agrees with the canonical Noether generator,
including the spin contribution, provided the boundary
terms relating the two expressions vanish or are
explicitly retained~\cite{Leader:2013jra,Blaschke:2016ohs}.

In the main text we retain the following notation $O(\tilde{x}) \eqqcolon \tilde{O}(x)$ and $O_0(x) \eqqcolon O(x)$ for the operators evolving under $H_\text{rot}$ and $H_0$, respectively, with the former describing the evolution of the internal DOFs in the lab frame.

%%%%%%%%%%%%%%%%%%%%%%%%%%%%%%%%%%%%%%%%%%%%%%%%%%
\subsection{Corotating field operators with indices}
\label{app:VectorOperatorRotTime}

To establish the transformation properties~\eqref{eq:OperatorFrameChange} of operators carrying Lorentz indices, let us first consider a vector operator $O^\mu(x)$ and the unitary rotation matrix $U_\Omega(x^0) = e^{i \Omega x^0 J_z}$. Using the definition of the Heisenberg/interaction-picture operator, we have
\be
    \tilde O^\mu(x)
     = U_\Omega(x^0) e^{iH_0x^0}
    O^\mu(0,\bm{x})
    e^{-iH_0x^0} U_\Omega^\dagger(x^0)
     = e^{iH_0x^0}
    U_\Omega(x^0) O^\mu(0,\bm{x})
    U_\Omega^\dagger(x^0)
    e^{-iH_0x^0},
\label{eq:VectorOperatorRotTime}
\ee
where in the last equality we have used the axial symmetry of the system, $[H_0,J_z]=0$, implying that $[H_0,U_\Omega(x^0)]=0$.
We can now make use of the transformation properties of vector operators under spatial rotations. In particular, for a vector operator evaluated at the origin and for the spatial momentum operator, we have
\begin{subequations}
\begin{align}
    U_\Omega(x^0) O^\mu(0) U_\Omega^\dagger(x^0)
    &= R_\Omega{}^\mu{}_\nu(x^0) O^\nu(0),
    \label{eq:VectorOperatorOrigin}
    \\
    U_\Omega(x^0) P^i U_\Omega^\dagger(x^0)
    &= R_\Omega{}^i{}_j(x^0)P^j ,
    \label{eq:SpatialMomentumRotation}
\end{align}    
\end{subequations}
where $i,j=1,2,3$ denote spatial indices and $R_\Omega(x^0)$ represents the rotation around the $z$-axis by an angle $\Omega x^0$, as spelled out in \cref{eq:VariableRotation}.

Consequently, using \cref{eq:SpatialMomentumRotation}
and the invariance of the spatial scalar product under
rotations, we obtain, suppressing the argument $x^0$
for brevity,
\be
    U_\Omega\,(\bm{P}\cdot\bm{x})\,U_\Omega^\dagger
    = (R_\Omega\bm{P})\cdot\bm{x}
    = \bm{P}\cdot(R_\Omega^{-1}\bm{x}),
\ee
where $R_\Omega$ acting on three-vectors denotes the spatial part of the corresponding four-dimensional rotation matrix and we used that $R_{\Omega}^T = (R_\Omega)^{-1}$. It then follows that
\be
    U_\Omega e^{\pm i\bm{P}\cdot\bm{x}} U_\Omega^\dagger
    = \sum_{n=0}^{\infty}
    \frac{(\pm i)^n\!}{n!}
    U_\Omega\,(\bm{P}\cdot\bm{x})^n\,U_\Omega^\dagger
    = \sum_{n=0}^{\infty}
    \frac{(\pm i)^n}{n!}
    \Big[U_\Omega(\bm{P}\cdot\bm{x})
    U_\Omega^\dagger\Big]^n = e^{\pm i\bm{P}\cdot(R_\Omega^{-1}\bm{x})},
\label{eq:SpatialTranslationRotation}
\ee
where we have used the unitarity of $U_\Omega$.

Using spatial translational covariance of the reference operators and inserting the two identities $U_\Omega^\dagger U_\Omega=\identity$, we can now compute the operator appearing in \cref{eq:VectorOperatorRotTime},
\begin{align}
    U_\Omega O^\mu(0,\bm{x}) U_\Omega^\dagger
    &= U_\Omega e^{-i\bm{P}\cdot\bm{x}}
    O^\mu(0)e^{i\bm{P}\cdot\bm{x}} U_\Omega^\dagger
     = \big(U_\Omega e^{-i\bm{P}\cdot\bm{x}}
    U_\Omega^\dagger\big)
    \big(U_\Omega O^\mu(0) U_\Omega^\dagger\big)
    \big(U_\Omega e^{i\bm{P}\cdot\bm{x}}
    U_\Omega^\dagger\big) \nn \\ &
     = e^{-i\bm{P}\cdot(R_\Omega^{-1}\bm{x})}
    R_\Omega{}^\mu{}_\nu O^\nu(0)
    e^{i\bm{P}\cdot(R_\Omega^{-1}\bm{x})}
     = R_\Omega{}^\mu{}_\nu
    O^\nu(0,R_\Omega^{-1}\bm{x}),
\label{eq:VectorOperatorSpatialRotation}
\end{align}
where in the third equality we have used \cref{eq:VectorOperatorOrigin,eq:SpatialTranslationRotation}
and in the last equality spatial translational covariance once again.

Finally, substituting
\cref{eq:VectorOperatorSpatialRotation} into
\cref{eq:VectorOperatorRotTime} and restoring the
explicit time dependence of the rotation matrix,
we arrive at
\beal
\tilde O^\mu(x) &
  = e^{iH_0x^0} R_\Omega{}^\mu{}_\nu(x^0)\,O^\nu\big(0,R_\Omega^{-1}(x^0)\bm{x}\big)\,
    e^{-iH_0x^0} \\ &
 = R_\Omega{}^\mu{}_\nu(x^0)O^\nu(x^0,R_\Omega^{-1}(x^0)\bm{x})
 = R_\Omega{}^\mu{}_\nu(x^0)O^\nu\big(R_\Omega^{-1}(x^0)x\big).
\eeal
The generalization~\eqref{eq:OperatorFrameChange2} to tensor operators of arbitrary rank follows in a straightforward fashion, with one rotation matrix acting on each Lorentz index.

%%%%%%%%%%%%%%%%%%%%%%%%%%%%%%%%%%%%%%%%%%%%%%%%%%
\section{Orbital angular momentum of classical wavepackets}
\label{app:OrbitalAngularMomentum}

In this appendix we will show under which condition a classical scalar particle carries no orbital angular momentum. 

For a scalar particle the he orbital angular momentum operator coincides with the total angular momentum operator since there is no intrinsic spin contribution, $J_z = L_z$. For a real scalar field the normal ordered orbital angular momentum operator is~\cite{Greiner:1996zu}\footnote{The generalization to a complex scalar field is straightforward, one just adds the corresponding antiparticle ladder operator contribution, to the definition of the orbital angular momentum to account for the doubling of the DOFs.}
\begin{align}
    L_z  = -\!\int\!\dd^3 x \Big\{ \dot{\phi} \Big[ x \frac{\partial}{\partial y} -y \frac{\partial}{\partial x} \Big] \phi \Big\} =  i\!\int_p \Big\{ a_p^
    \dagger \Big[ p_y\frac{\partial}{\partial p_x}  -   p_x \frac{\partial}{\partial p_y} \Big] a_p \Big\} .
\end{align}

We want to see how does this operator acts on a localized classical wavepacket
\begin{align}
    |\psi \rangle \coloneqq \int_{p_1} e^{ib\cdot p_1} \psi_\xi(p_1) | p_1 \rangle ,  \qquad \quad \langle \psi |\psi \rangle =1.
\end{align}
This is the same wavepacket that we use in the main text, \cf \cref{eq:InitialState_CompactObject}, except for the $e^{b \cdot p_1}$ displacement from the center of our axis, and it is included here to keep the discussion as general as possible.
The wavefunction is $\psi_\xi (p_1) = \mathcal{N} e^{- \frac{p_1 \cdot u_1 }{\xi M_1}}$, with $\mathcal{N}$ a normalization factor~\cite{Kosower:2018adc}. With the convention
\begin{align}
    [a_p , a^\dagger_{p'}] = 2 E_p  \hat\delta(\bm{p} - \bm{p}') ,
\end{align}
the action of the angular-momentum operator is
\begin{align}
    L_z \ket{\psi} &= \mathcal{N} \int_{p_1 } \!\!  L_z e^{ib p_1 } e^{- \frac{p_1 \cdot u_1 }{\xi M_1}} \ket{p_1} \\
    &=  i \mathcal{N} \int_{p_1} \Bigg\{  \Big[ i \big( b_y p_{1x}-b_x p_{1y}  + \frac{p_{1 x}}{p_1^0} b^0 p_{1y}   -  \frac{p_{1 y}}{p_1^0} b^0 p_{1x}  \big)   \nnl
    & \qquad \qquad \qquad \qquad \qquad +  \frac{1}{\xi M_1}\big( u_{1x} p_{1y}  - u_{1y} p_{1x}  - \frac{p_{1x}}{p_1^0} u_1^0 p_{1y}  + \frac{p_{1y}}{p_1^0} u_1^0 p_{1x}  \big)  \Big] \Bigg\} e^{ib p_1 } e^{- \frac{p_1 \cdot u_1 }{\xi M_1}} \ket{p_1}\nnl
    &  =   \mathcal{N} \int_{p_1} \! \Bigg\{ b_x p_{1y}  - b_y p_{1x}  + i \frac{1}{\xi M_1} \big(u_{1x} p_{1y} - u_{1y} p_{1x} \big) \Bigg\}  e^{ib p_1 } e^{- \frac{p_1 \cdot u_1 }{\xi M_1}} \ket{p_1} .
\end{align}

The first two terms correspond to the initial orbital angular momentum in the classical limit. It is set to zero if we choose $b_x = b_y = 0$, as in the main text, where there is no delocalization of the classical wavepacket at all. The second term contributes only to the imaginary part of the angular momentum and therefore it does not contribute when we compute its expectation value $\langle L_z \rangle = \bra{\psi} L_z \ket{\psi}$. In any case, in the rest frame of the particle this term is also zero, since $u_1^\mu = (1,\bm{0})$.

One may worry that this analysis only holds for the state prepared at asymptotic infinity, when its time evolution is ignored. We can account for the time evolution of the state as well by evolving it with the free Hamiltonian, \ie
\be
    \ket{\psi(t)}_\text{free} = e^{-iH_0  t} \ket{\psi} = \int_{p_1} e^{i b \cdot p_1} e^{-i p_1^0  t} \psi_\xi (p_1) \ket{p_1} ,
\ee
where $t$ is the time as measured in the coordinate system we have chosen. This additional contribution influences the action of the angular momentum operator the following way
\begin{align}
    &L_z \ket{\psi(t)}_\text{free}  =  L_z \ket{\psi} + \mathcal{N} \int_{p_1} \Bigg\{ p_{1x} \frac{p_{1y}}{p_1^0} \tau - p_{1y} \frac{p_{1x}}{p_1^0} \tau \Bigg\} e^{ib p_1 } e^{- \frac{p_1 \cdot u_1 }{\xi M_1}} \ket{p_1}  \\
    & = \mathcal{N} \int_{p_1} \! \Bigg\{ \big( b_x +\frac{p_{1x} t}{ p_1^0} \big) p_{1y}     - \big(b_y + \frac{p_{1y} t}{ p_1^0} \big)  p_{1x}   + \frac{i}{\xi M_1} \big(u_{1x} p_{1y} - u_{1y} p_{1x} \big) \Bigg\}  e^{ib p_1 } e^{- \frac{p_1 \cdot u_1 }{\xi M_1}} e^{-i p_1^0  t} e^{-i p_1^0  t}\ket{p_1} . \nn
\end{align}

When taking the expectation value $ _\text{free}\bra{\psi(t)}L_z \ket{\psi(t)}_\text{free}$ we can safely take $p_1^\mu \simeq M_1 u_1^\mu$. Then $\frac{p_{1i} t}{ p_1^0} = \frac{u_{1i} t}{ u_1^0}$, for $i=x,y$, and we can now identify the proper time of the particle with respect to the coordinate time $\tau = \frac{t}{u_1^0}$. Thus one can see that the only thing that changes in our result from the free time evolution is that the orbital angular momentum contribution is now measured with respect to the position $b_i+ u_{1i} \tau$, $i=x,y$, which is the expected classical result for a particle moving along a straight line trajectory. Therefore, we have proved that, even including free time evolution, $ _\text{free}\bra{\psi(t)}L_z \ket{\psi(t)}_\text{free} = 0 $, as long as we center our particle to the center of our axis, $b^\mu =0$, and the particle is prepared at rest $u_1^\mu = (1,\bm{0})$ its orbital angular momentum is zero at all times. 

\bibliography{Superradiance.bib}
\bibliographystyle{JHEP}
\newpage
\end{document}